\documentclass[aps,prd,twocolumn,
               notitlepage,mathrsfs,
               amssymb,amsmath,amsfonts,
               superscriptaddress,
               longbibliography,
               nofootinbib,floatfix]{revtex4-2}

\usepackage{graphicx}
\usepackage{multirow,array}

\usepackage{aas_macros}
\usepackage{natbib}
\usepackage{color}
\usepackage{graphicx}
\usepackage{dcolumn}
\usepackage{bm}
\usepackage{pifont}
\usepackage{comment}
\usepackage{xurl}
\usepackage[linktocpage,breaklinks]{hyperref}
\usepackage[capitalize]{cleveref}
\usepackage[usenames,dvipsnames]{xcolor}
\usepackage[normalem]{ulem}

\begin{document}

\title{Long-term Effects of Fast Flavor Conversion in a Black Hole–Torus System}

\author{Kyohei Kawaguchi}
\affiliation{Max Planck Institute for Gravitational Physics (Albert Einstein Institute), Am M\"{u}hlenberg 1, Potsdam-Golm, 14476, Germany}
\affiliation{Center of Gravitational Physics and Quantum Information,
 Yukawa Institute for Theoretical Physics, 
Kyoto University, Kyoto, 606-8502, Japan}

\author{Hiroki Nagakura}
\affiliation{Theoretical Astrophysics, Department of Earth \& Space Science, Graduate School of Science, The University of Osaka, 1-1 Machikaneyama, Toyonaka, Osaka 560-0043, Japan}
\affiliation{Division of Science, National Astronomical Observatory of Japan, 2-21-1 Osawa, Mitaka, Tokyo 181-8588, Japan}

\author{Sho Fujibayashi}
\affiliation{Frontier Research Institute for Interdisciplinary Sciences, Tohoku University, Sendai 980-8578, Japan}
\affiliation{Astronomical Institute, Graduate School of Science, Tohoku University, Sendai 980-8578, Japan}
\affiliation{Max Planck Institute for Gravitational Physics (Albert Einstein Institute), Am M\"{u}hlenberg 1, Potsdam-Golm, 14476, Germany}

\author{Masaru Shibata}
\affiliation{Max Planck Institute for Gravitational Physics (Albert Einstein Institute), Am M\"{u}hlenberg 1, Potsdam-Golm, 14476, Germany}
\affiliation{Center of Gravitational Physics and Quantum Information,
 Yukawa Institute for Theoretical Physics, 
Kyoto University, Kyoto, 606-8502, Japan}

\newcommand{\angstrom}{\text{\normalfont\AA}}
\newcommand{\rednote}[1]{{\color{red} (#1)}}
\newcommand{\addkk}[1]{{\color{magenta} #1}}

\begin{abstract}
We investigate the long-term effects of fast flavor conversion (FFC) in a black hole--torus system using axisymmetric general-relativistic neutrino-radiation viscous-hydrodynamics simulations. We employ four-species Monte Carlo (MC) neutrino transport and incorporate FFC using a Bhatnagar--Gross--Krook model. The neutrino angular distributions are reconstructed using a filtered spherical-harmonic expansion, together with a prescription to approximately conserve the total difference between the electron lepton number (ELN) and the heavy-lepton neutrino number (XLN) during flavor conversion. We find that FFC occurs predominantly inside the torus during the early evolution ($t\lesssim300\,{\rm ms}$), enhancing neutrino cooling and the total neutrino luminosity while suppressing energy deposition by neutrino pair annihilation by up to a factor of 2. The enhanced cooling and reduced absorption of electron neutrinos lower the mass-averaged torus electron fraction ($Y_e$) by up to approximately $0.035$ relative to the model without FFC. As the regions where FFC is activated become smaller with time, the differences between the two models gradually diminish. We follow the evolution using MC neutrino transport up to $t=1\,{\rm s}$ and then switch to a simplified cooling scheme to continue the simulations to $t=10\,{\rm s}$. At this time, the mass-averaged ejecta $Y_e$ is lower by approximately $0.013$ in the model with FFC, while the velocity and entropy distributions remain nearly unchanged. Neither model produces a significant amount of ejecta with $Y_e\lesssim0.25$, suggesting that the production of heavy $r$-process elements is disfavored in the present setup. Overall, FFC modifies the early evolution of the torus but has only a modest impact on the final ejecta properties in the viscous model considered here.
\end{abstract}


\maketitle
\section{Introduction}\label{sec:intro}
The merger of neutron star (NS) binaries (NS-NS or black hole (BH)-NS binaries) is one of the most important targets of multi-messenger astrophysics. During the merger, a fraction of the neutron-rich matter is ejected by tidal disruption and shock heating. After the merger, a massive NS or a BH surrounded by a hot and dense accretion torus is typically formed. Further outflows can be launched from the remnant by magnetic fields, viscous heating associated with magnetohydrodynamic (MHD) turbulence, and neutrino irradiation~\citep[e.g.,][]{Price:2006fi,Kiuchi:2017zzg,Metzger:2014ila,Just:2014fka,Siegel:2017nub,Fujibayashi:2020qda,Fujibayashi:2020jfr,Shibata:2021bbj,Shibata:2021xmo,Kiuchi:2022nin}. These outflows are expected to power electromagnetic counterparts such as gamma-ray bursts and kilonovae, and can synthesize heavy elements through rapid neutron capture (the $r$-process)~\citep{Nakar:2007yr,Berger:2013jza,Metzger:2010sy,Kasen:2013xka,Tanaka:2013ana,Lattimer:1974slx,Eichler:1989ve,Cowan:2019pkx}. The composition and thermodynamic properties of the outflows are strongly affected by weak interactions and neutrino radiation. In particular, neutrino emission, absorption, and pair annihilation play important roles in determining the dynamics of the remnant system, the electron fraction of the matter, and the launching of relativistic outflows. A reliable treatment of neutrino radiation is therefore essential for predicting the dynamics and observable signals of NS mergers.

First-principles-based neutrino radiative transfer is, however, computationally challenging because the distribution functions depend on time, position, energy, and propagation direction. Many merger simulations employ moment schemes, in which a small number of angular moments are evolved together with an ad-hoc closure relation for higher moments~\citep{1980RvMP...52..299T,2011PThPh.125.1255S}. These schemes are computationally efficient and have enabled a wide range of simulations that include neutrino feedback, from the early post-merger phase to the long-term evolution of merger remnants and accretion disks~\citep[e.g.,][]{Galeazzi:2013mia,Neilsen:2014hha,Sekiguchi:2015dma,Radice:2016dwd,Shibata:2017xdx,Fujibayashi:2017puw,Radice:2021jtw,Shibata:2021bbj,Shibata:2021xmo,Fujibayashi:2020qda,Fujibayashi:2020jfr,Fujibayashi:2020dvr,Hayashi:2021oxy,Hayashi:2022cdq,Kiuchi:2022nin,Sun:2022vri,Werneck:2022exo,Just:2023wtj,Hayashi:2024jwt,Kiuchi:2026thl}. Nevertheless, the accuracy of the solution depends on the closure relation, and gray (energy-integrated) schemes do not retain the detailed neutrino energy distributions. Monte Carlo (MC) methods provide an alternative approach in which the energy and angular dependence of the radiation field can be treated in a first-principles-based approach~\citep{2012ApJ...755..111A,2015ApJS..217....9R,2015ApJ...807...31R,2018MNRAS.475.4186F,2019PhRvD.100b3008M,2019ApJS..241...30M,Foucart:2020qjb,2021ApJ...920...82F,2022ApJ...933..226R,Izquierdo:2023fub,Kawaguchi:2024naa,Kawaguchi:2025con}. Although MC methods are affected by statistical noise, they provide a useful means of studying the detailed angular distributions of neutrinos, which are particularly important for the flavor-conversion processes discussed in this paper.

Neutrinos can change flavor through coherent forward scattering among neutrinos. In dense astrophysical environments, the neutrino self-interaction can induce collective flavor conversion on a timescale that is much shorter than the hydrodynamical timescale. In particular, fast flavor conversion (FFC) is driven by the neutrino self-interaction potential and can develop on timescales as short as nanoseconds, without being set by the neutrino vacuum oscillation frequency~\citep{Richers:2022dqa,Kato:2021cjf}. The corresponding fast flavor instability (FFI) is commonly associated with a crossing in the angular distribution of the electron lepton number (ELN) and heavy-lepton number (XLN). Such crossings can arise from the different angular distributions of electron neutrinos and antineutrinos in the merger environment~\citep{Wu:2017qpc,Just:2022flt}. If the instability develops into the nonlinear regime, the resulting flavor conversion can significantly change the relative abundances of electron- and heavy-lepton neutrinos. This can modify the rates of charged-current reactions and neutrino pair processes, and consequently affect neutrino cooling, matter irradiation, the electron fraction, and the composition of the ejecta. The nonlinear evolution and saturation of FFC are still difficult to predict, however, because they require solving the quantum kinetic equations (QKEs) with sufficiently high resolution in both physical and momentum space~\cite{2025PhRvD.111d3028N}.

A number of studies have investigated the possible occurrence of FFI as well as other types of flavor instabilities in NS merger remnants by analyzing neutrino distributions constructed from analytic models or hydrodynamics (HD) simulation data. Early studies pointed out that FFC could occur widely throughout compact merger remnant systems and discussed its possible implications for the nucleosynthesis of the ejecta~\cite{Wu:2017qpc,Wu:2017drk}. Subsequent post-processing studies using detailed classical and QKE neutrino transport calculations have revealed the spatial and temporal distributions of unstable regions in merger remnants, including three-dimensional merger and BH-torus systems~\cite{Richers:2022dqa,Mukhopadhyay:2024zzl,Urquilla:2026bff}. Reference~\cite{Grohs:2022fyq} developed a moment-based approach to follow the nonlinear evolution of FFC and compared the results with QKE calculations to show that the moment method can capture the semi-qualitative behavior.
In a related study, Ref.~\cite{Froustey:2026vhm} applied a moment-based linear stability analysis to a post-merger system with a massive NS remnant and investigated the interplay between fast, slow, and collisional flavor instabilities (CFI). More recently, grid-based three-flavor GR Boltzmann transport has been used to study FFI and CFI in long-lived merger remnants, demonstrating the importance of accounting for all three neutrino flavors~\cite{Ng:2026zrd}. These studies have substantially improved our understanding of where FFI may develop and how the flavor field can evolve locally. However, analyses based on a fixed hydrodynamical background cannot fully capture the feedback of flavor conversion on neutrino transport and matter evolution.

To investigate this feedback, several studies have incorporated approximate treatments of FFC into dynamical simulations. Reference~\citep{Li:2021vqj} performed long-term GRMHD simulations of a BH-torus system with multi-energy moment neutrino transport, including the effects of FFC through an approximate flavor-conversion prescription. Reference~\citep{Just:2022flt} subsequently studied BH accretion tori using HD simulations and a parametrized treatment of FFC. They showed that FFC can enhance neutrino cooling and reduce the electron fraction of the torus and ejecta, while also demonstrating that the predicted effects depend on the assumed flavor-mixing prescription. Reference~\citep{Fernandez:2022yyv} investigated viscous accretion tori around hypermassive NS remnants with different remnant lifetimes, employing a leakage scheme and a parametrized prescription for flavor conversion. These dynamical studies demonstrate that flavor conversion can modify the neutrino emission and absorption properties and change the electron fraction of the torus and ejecta, typically by a few times $10^{-2}$. At the same time, the quantitative impact depends on the remnant structure, the neutrino transport treatment, and the prescription used to model flavor conversion.

One approach to incorporating FFC into classical neutrino transport is the Bhatnagar--Gross--Krook (BGK) subgrid model~\citep{1954PhRv...94..511B,Nagakura:2023jfi,2025PhRvD.112f3039W,2026PhRvL.136s1002A} (see also Ref.~\cite{2025PhRvL.134e1003X} for a similar approach). The underlying idea is to approximate the rapid nonlinear flavor evolution by a supposed relaxation of the neutrino distributions toward an approximate asymptotic state, instead of directly resolving the short spatial and temporal scales of the QKEs. References~\citep{Zaizen:2022cik,Nagakura:2023jfi} proposed a method to estimate the asymptotic flavor distributions from lepton-number conservation, total ELN--XLN conservation, and the disappearance of ELN--XLN angular crossings. The BGK model therefore provides a practical way to incorporate the effects of nonlinear FFC into radiation-HD simulations while retaining the coupling between neutrino transport and matter evolution. Indeed, recently, Reference~\citep{Lund:2025jjo} incorporated angle-dependent FFC into three-dimensional GRMHD simulations with MC neutrino transport by using a BGK model. Reference~\citep{Qiu:2025ybw} also performed numerical-relativity simulations of binary NS mergers using gray M1 neutrino transport and a BGK operator with parametrized flavor-conversion prescriptions. The application of the BGK model to global simulations nevertheless requires a reliable determination of the local angular distributions and careful treatment of the conservation laws.

In this work, we investigate the effects of FFC on the long-term evolution of a BH-torus system by performing axisymmetric GR neutrino-radiation viscous-HD simulations. We extend our MC neutrino transport code to evolve four neutrino species and incorporate FFC using the BGK model. Our simulations follow the neutrino transport up to $t=1\,\mathrm{s}$, after which a simplified cooling scheme is employed to follow the ejecta formation up to $t=10\,\mathrm{s}$. We find that FFC occurs mainly inside the torus during the early evolution ($t\lesssim300\,\mathrm{ms}$), enhancing neutrino cooling and reducing the electron fraction in the torus by up to approximately $0.035$. Although its impact on the torus weakens with time, FFC reduces the mass-averaged electron fraction of the ejecta by approximately $0.013$ at $t=10\,\mathrm{s}$, with only a minor impact on the total ejecta mass, velocity, and entropy distributions. Neither model produces a significant amount of ejecta with $Y_e\lesssim0.25$. Overall, our results indicate that FFC has a moderate impact on the final ejecta properties in the viscous-fluid model considered here.

This paper is organized as follows. In Sec.~\ref{sec:method}, we describe the numerical methods employed in our code. In Sec.~\ref{sec:model}, we present the model setup of the BH-torus system studied in this paper. In Sec.~\ref{sec:diag}, we describe the definitions of several key quantities used in the analysis. In Sec.~\ref{sec:res}, we present the simulation results. In Sec.~\ref{sec:dis}, we discuss their implications. Finally, Sec.~\ref{sec:sum} is devoted to a summary. Throughout this paper, $c$ and $G$ denote the speed of light and gravitational constant, respectively, and we employ geometrical units with $c=G=1$ unless otherwise stated.

\section{Method}\label{sec:method}

\subsection{Overview}

We investigate the effect of FFC in a BH-torus system by performing axisymmetric GR neutrino-radiation viscous-HD simulations. We employ the numerical code developed in Refs.~\cite{Kawaguchi:2022tae,Kawaguchi:2024naa}. In this code, a fixed background metric of a spinning BH described in Kerr-Schild coordinates is employed~\citep{Visser:2007fj,1998ApJ...507L..67F}, and equatorial plane symmetry as well as axisymmetry are imposed when evolving the matter and neutrino radiation fields.

The matter field is treated as a viscous fluid following the formulation of GR viscous HD~\cite{Shibata:2017jyf}, approximately taking into account the angular momentum transport and heating effects induced by MHD turbulence~\cite{Balbus:1998ja}.
We employ the DD2 equation of state (EoS)~\citep{Banik:2014qja}, supplemented with the Timmes EoS for the low-density and low-temperature regimes~\citep{2000ApJS..126..501T}, as constructed in Ref.~\cite{Fujibayashi:2017xsz}. The viscous coefficient $\nu_{\rm vis}$ is modeled as $\nu_{\rm vis}=\alpha_{\rm vis} c_{\rm s} H_{\rm vis}$ following the so-called $\alpha$-viscosity prescription~\cite{1973A&A....24..337S}, where $\alpha_{\rm vis}$, $H_{\rm vis}$, and $c_{\rm s}$ are the dimensionless $\alpha$-viscosity parameter, the scale height, and the sound speed, respectively.

Up to $1\,{\rm s}$ of evolution, neutrino radiative transfer is solved using an MC method, which allows accurate modeling of non-thermal effects in neutrino spectra. The resulting radiative force feedback and changes in the electron number are fully coupled with the HD evolution. In this work, we employ an operator-splitting method for matter-radiation coupling to reduce the computational cost. We find that employing the higher-order time-integration coupling scheme~\citep{Kawaguchi:2022tae} has only a minor effect on the results for the model presented here.

In the presence of flavor conversion, neutrinos and antineutrinos of heavy-lepton types can evolve differently even when the same emissivity and absorption rates are applied to them. To account for this, we extended our code to solve the neutrino radiation fields with four species in this study: electron neutrinos ($\nu_e$), electron antineutrinos (${\bar \nu}_e$), heavy-lepton neutrinos ($\nu_x$), and heavy-lepton antineutrinos (${\bar \nu}_x$), where $\nu_x$ (${\bar \nu}_x$) represents both $\mu$ and $\tau$ neutrinos (antineutrinos) ($\nu_\mu$, ${\bar \nu}_\mu$, $\nu_\tau$, and ${\bar \nu}_\tau$).

For neutrino weak interaction processes, we consider electron and positron captures by free protons and neutrons, respectively, and electron-positron pair annihilation as neutrino emission processes. For absorption processes, we consider electron neutrino and antineutrino absorption by free neutrons and protons, respectively, and neutrino-antineutrino pair annihilation. In particular, pair annihilation is treated taking into account the effects of non-thermal distributions~\citep{Kawaguchi:2024naa}. We also updated the code to account for the effects of the finite electron mass in the neutrino weak interaction processes (see Ref.~\cite{Bruenn:1985en} for electron and positron captures by nucleons and Appendix~\ref{app:masscrr-pair} for the approximate treatment of pair processes). For scattering processes, isoenergetic scattering by free protons and neutrons is considered. The expressions for the interaction rates are taken from Refs.~\cite{Bruenn:1985en,2004StellarCollapse,Horowitz:2001xf}.

After $t=1\,{\rm s}$, the entire system becomes optically thin in our setup. By this stage, FFC has already become largely inactive (see Fig.~\ref{fig:nu}). To follow ejecta formation while reducing the computational cost, we turn off FFC and switch the treatment of neutrino radiation to a simplified cooling method~\citep{Sekiguchi:2012uc}. In this method, we evaluate the optical depth at each hydrodynamics cell for each neutrino species ($\nu_i$) during the evolution by calculating the minimum of ${\tilde \tau_{\nu_i}}=\int \rho\kappa_{\nu_i,{\rm tot}}/T^2 \, dl$ along the cylindrical and vertical directions. Here, $\rho$ denotes the baryon mass density, $\kappa_{\nu_i,{\rm tot}}$ denotes the total Fermi-Dirac mean opacity of neutrinos calculated using the local temperature ($T$), and $dl$ denotes the coordinate line element. We then compute the optical depth of neutrinos at each location by $\tau_{\nu_i}=T^2 {\tilde \tau_{\nu_i}}$, assuming that the neutrino-energy dependence of the opacity can be approximated by a $T^2$ dependence~\citep{Bruenn:1985en}. We assume that a fraction ${\rm exp}(-\tau_{\nu_i})$ of the emitted neutrinos escapes from each cell without interacting with the matter field. For simplicity, we neglect the contribution of trapped neutrinos to the local pressure and internal energy during the hydrodynamics evolution, as the optical depth remains below $0.006$ after the simplified cooling scheme is applied ($t\ge1\,{\rm s}$). We confirm that the rates of change in the mass-averaged $Y_e$ before and after switching to the simplified cooling method agree within $5\%$ over the subsequent $17\,{\rm ms}$ evolution. Given that the total change in the mass-averaged $Y_e$ from $t=1\,{\rm s}$ to $10\,{\rm s}$ is less than $0.03$, the resulting error in $Y_e$ at the end of simulation is broadly estimated to be within $2\times 10^{-3}$, which is much smaller than the difference induced by FFC (see Fig.~\ref{fig:ejecta}).

\subsection{Fast flavor conversion}\label{sec:method:ffc}

To take FFC into account in the dynamical simulation, we employ a BGK model proposed in Refs.~\cite{Zaizen:2022cik,Nagakura:2023jfi}. The ELN--XLN crossing is given by
\begin{align}
    &G_v\left(\Omega\right)\nonumber\\
    &=\sqrt{2} G_{\rm F}\int \frac{\omega^2 d\omega}{2\pi^2}(2\pi)^3\left(f_{\nu_e}-f_{{\bar \nu}_e}-\frac{1}{2}f_{\nu_x}+\frac{1}{2}f_{{\bar \nu}_x}\right)\nonumber\\
    &=4\sqrt{2} \pi G_{\rm F}\left(\frac{\partial n_{\nu_e}}{\partial \Omega}-\frac{\partial n_{{\bar \nu}_e}}{\partial \Omega}-\frac{1}{2}\frac{\partial n_{\nu_x}}{\partial \Omega}+\frac{1}{2}\frac{\partial n_{{\bar\nu}_x}}{\partial \Omega}\right),
\end{align}
where $\Omega$ denotes the angle in the momentum space, $G_{\rm F}$ denotes the Fermi constant (which has units of energy$\times$length$^3$), $\omega$ denotes the neutrino energy. $f_{\nu_i}$, and $\displaystyle\frac{\partial n_{\nu_i}}{\partial \Omega}~(\nu_i=\nu_e,{\bar \nu}_e,\nu_x,{\bar \nu}_x)$ denote the phase-space distribution function and neutrino angular distribution function, respectively. Note that $f_{\nu_x}$ ($f_{\bar{\nu}_x}$) refers to the sum of $\nu_\mu$ and $\nu_\tau$ ($\bar{\nu}_\mu$ and $\bar{\nu}_\tau$) distribution functions.

In the BGK model, the characteristic growth timescale of the FFI is given by
\begin{align}
    \tau_a=\frac{2\pi \hbar}{\sqrt{AB}}\label{eq:tau_a}
\end{align}
where $A$ and $B$ are defined as
\begin{align}\label{eq:AB}
    A&=\left|\int_{G_v<0} G_v \frac{d\Omega}{4\pi}\right|,\nonumber\\
    B&=\int_{G_v>0} G_v \frac{d\Omega}{4\pi}.
\end{align}

The local survival probability of electron neutrinos (antineutrinos), $p_{\rm suv}$ in the momentum space, is given by $p_{\rm suv}=\eta$, where
\begin{align}
    \eta\left(\Omega\right)=\left\{
    \begin{tabular}{cc}
         $\displaystyle\frac{1}{3}$        &  $(G_v<0)$\\
         $1-\displaystyle\frac{2 A}{3 B}$  &  $(G_v>0)$
    \end{tabular}
    \right.
\end{align}
for $B>A$, and
\begin{align}
    \eta\left(\Omega\right)=\left\{
    \begin{tabular}{cc}
         $\displaystyle\frac{1}{3}$        &  $(G_v>0)$\\
         $1-\displaystyle\frac{2 B}{3 A}$  &  $(G_v<0)$
    \end{tabular}
    \right.
\end{align}
for $A>B$. The survival probability of heavy-lepton neutrinos (antineutrinos) is given by $\displaystyle p_{\rm suv}=\frac{1}{2}(1+\eta)$. 

In the MC method, the distribution functions of neutrinos are described by a set of Dirac delta functions. Therefore, to evaluate $G_v$, we need to reconstruct a smooth function for $\displaystyle\frac{\partial n_{\nu_i}}{\partial \Omega}$. In this work, at the end of each evolution step, we reconstruct $\displaystyle\frac{\partial n_{\nu_i}}{\partial \Omega}$ by employing a spherical-harmonic expansion of the neutrino angular distribution function. We consider the $l$-modes of the spherical harmonics up to $l=l_{\rm max,0}=7$ in the present simulations. Note that a naive truncation of the spherical-harmonic expansion at a finite value of $l$ causes unphysical oscillations in the reconstructed angular distribution function due to the Gibbs phenomenon. To avoid this, we apply a Jackson-type filter to ensure the positivity and approximate monotonicity of the reconstructed distribution function (see Appendix~\ref{app:meth-detail} for details).

At the end of each time evolution step, $A$, $B$, and $\tau_a$ are evaluated from the reconstructed $G_v$. Then, the flavor of each MC packet is converted probabilistically according to the values of $G_v$, $\tau_a$, $\eta$, and the evolution time interval $\Delta t$, as well as the estimated statistical error of $G_v$ ($\Delta G_v$; see Appendix~\ref{app:meth-detail}). More specifically, we convert the flavor of each MC packet if
\begin{align}\label{eq:probFFC}
    (1-p_{\rm suv})(1-e^{-\Delta t/\tau_a}){\rm max}\left[1-\rho^G_{\rm thr}\frac{\Delta G_v}{|G_v|},0\right]>s,
\end{align}
where $s$ is a random variable uniformly sampled from $[0,1]$ for each packet, and $\rho^G_{\rm thr}$ denotes the dimensionless threshold signal-to-noise ratio. This threshold is introduced to suppress unphysical ELN--XLN crossings caused by MC shot noise due to insufficient MC packet numbers. Specifically, we estimate the statistical error $\Delta G_v$ and use it to suppress flavor conversion in regions where the magnitude of $G_v$ is below the threshold $\rho^G_{\rm thr}\Delta G_v$ (i.e., where $G_v$ is statistically indistinguishable from zero). We also apply a filter to $G_v$ using the same threshold, $\rho^G_{\rm thr} G_v$, when evaluating $A$ and $B$ with Eq.~\eqref{eq:AB} (see Appendix~\ref{app:meth-detail} for details and Ref.~\cite{Lund:2025jjo} for a similar approach). To safely suppress artificial FFC, we employ $\rho^G_{\rm thr}=1$ in the present simulations. The dependence of the results on the choice of $\rho^G_{\rm thr}$ is discussed in Appendices~\ref{app:naga} and~\ref{app:syserr}.

We also adaptively adjust the angular resolution used to reconstruct $G_v$ (i.e., the maximum spherical harmonic mode) based on the statistical significance of the spherical harmonic modes. Not all spherical harmonic modes reconstructed from the set of MC packets are statistically significant; some modes may be dominated by MC shot noise. This is frequently observed, particularly for modes with high values of $l$. Including these noise-dominated components does not contribute to a meaningful reconstruction of the distribution function; instead, it amplifies MC shot noise and, in some cases, can induce numerical artifacts in the ELN--XLN crossings. To avoid this, we adaptively adjust the maximum value of $l$ ($l_{\rm max}$) used for the reconstruction based on the minimization of the estimated total squared error, with $l_{\rm max}$ not exceeding $l_{\rm max,0}$ (see Appendix~\ref{app:adplmax} for details, and Appendices~\ref{app:naga} and~\ref{app:syserr} for the dependence of the results on the choice of $l_{\rm max,0}$).

Finally, to further reduce the statistical errors in determining the distribution functions, we employ supercells formed by combining neighboring $4^2$ hydrodynamics cells in both the cylindrical radial and vertical directions. This effectively increases the number of MC packets in each supercell by a factor of $16$, typically resulting in more than $10^4$ MC packets per neutrino species in each supercell 
(see Appendix~\ref{app:syserr} for the dependence of the results on the choice of the binning number of the supercells). Note that, even after applying the supercell treatment, some regions still contain fewer than $10^3$ MC packets per neutrino species. In such regions, we turn off FFC to avoid capturing artificial FFC triggered by MC shot noise (see Appendix~\ref{app:naga}). This can occur in regions with $\theta<0.15$ rad and a radial distance of more than $200\,{\rm km}$, where $\theta$ is the angle measured from the $z$-axis. However, these regions become smaller in simulations with a larger number of MC packets and are almost entirely absent, except very close to the polar axis, in simulations without the residual-packet prescription described below. Since the differences between these simulations and our fiducial setup are minor (see Appendix~\ref{app:syserr}), we consider the systematic effects introduced by this treatment to be minor.

\subsubsection{Packet number control}\label{sec:method:pckcntrl}

At the beginning of the radiation field evolution at each time step, packets are created in each cell in a manner similar to that in Ref.~\cite{2015ApJ...807...31R}. The number of packets created in each cell at each time step, $N_p$, is determined by
\begin{align}
	N_p=N_{\rm trg}~{\rm min}\left[f_{\rm crr}\kappa_{\rm abs}\rho\Delta t' ,1\right],
\end{align}
where $N_{\rm trg}$ is the reference target number of MC packets at each hydrodynamics cell ($120$ for the default setup; see below and~\cite{Kawaguchi:2022tae} for details), $\kappa_{\rm abs}$ is the Fermi-Dirac mean opacity for absorption interactions (proton/neutron captures by free nucleons and pair annihilation), and $\Delta t'$ is the proper time interval of the evolution step. $f_{\rm crr}$ is a dimensionless factor introduced to maintain the number of packets after the system becomes optically thin, which we define as
\begin{align}
    f_{\rm crr}=\frac{1}{{\rm min}\left[f_{\rm thin}^{-1}~{\rm min}\left(\Delta\tau_{\rm abs, max},1\right),\Delta\tau_{\rm thin}\right]}.
\end{align}
Here, $\Delta\tau_{\rm abs, max}$ denotes the maximum value of $\kappa_{\rm abs}\rho \Delta t'$ among all hydrodynamics cells, and $f_{\rm thin}$ and $\Delta\tau_{\rm thin}$ are dimensionless parameters that control the behavior of $N_p$ in the optically thin region. More specifically, by introducing $f_{\rm crr}$ in this form, $N_p$ is always set to $N_{\rm trg}$ for $\kappa_{\rm abs}\rho \Delta t'\geq \Delta\tau_{\rm thin}$ and remains larger than $f_{\rm thin} N_{\rm trg}$ in the cell with the maximum value of $\kappa_{\rm abs}\rho \Delta t'$.

To suppress the number of MC packets that are energetically unimportant, we employ the numerical prescription of ``residual packets'' introduced in our previous paper~\cite{Kawaguchi:2022tae}. In this prescription, MC packets in cells with $N_p\leq 1$ are created with a flag indicating that they are residual packets. These residual packets are evolved in the same way as normal packets, but at the end of the radiation field evolution, they are removed from the computation, while their total laboratory-frame energy, momentum, and neutrino number are recorded in each cell where they are located. Then, at the beginning of the next radiation field evolution, 24 residual packets are recreated in each cell according to the recorded total laboratory-frame energy, momentum, and neutrino number. This allows us to suppress the accumulation of low-energy MC packets while ensuring the conservation of total energy-momentum and lepton number.

We note, however, that this prescription loses information about the detailed energy and angular distributions of the residual MC packets during their removal and recreation. Although the total energy carried by residual packets is less than $2\%$ for $t\leq0.4\,{\rm s}$ and never exceeds 5\% of the total neutrino energy budget up to $t=1\,{\rm s}$, their local contribution can be considerably larger because they preferentially accumulate in optically thin regions. This may affect the estimates of the growth timescale ($\tau_a$) and survival probability ($\eta$), as these quantities are sensitive to the local neutrino distribution functions.

To eliminate this potential source of systematic uncertainty in the region relevant for FFC, we activate the collection and recreation of residual packets only at radii of $r>r_{\rm res,c}=50\,M_\mathrm{BH}\approx 222\,{\rm km}$ with $r$ being the radius in spherical coordinates. $M_\mathrm{BH}$ denotes the BH mass which is set to be $3M_\odot$ in this paper (see Sec.~\ref{sec:model}). In fact, by performing simulations in which the residual packet prescription is switched off up to $100\,{\rm ms}$, as well as simulations using checkpoint data at $\approx 300$ and $750\,{\rm ms}$, we confirm that the neutrino luminosities and the evolution of the mass-averaged $Y_e$ are modified only within the MC shot noise. Therefore, we conclude that the residual packet prescription has only a minor impact on the results. We also neglect the contribution of these residual packets at $r\ge r_{\rm res,c}$ when estimating the interaction rates of pair processes. We confirm that neutrinos in the residual packets make a negligible contribution to the radiative feedback due to pair processes, as their energy density is always subdominant compared to the local energy density and they are important only for $r\leq r_{\rm res,c}$.

\section{Model and Setup}\label{sec:model}

We construct the initial conditions of BH-torus systems following the same procedures as described in Ref.~\cite{Kawaguchi:2024naa}. 
Specifically, the central BH mass and dimensionless spin are set to $3\,M_\odot$ and $0.8$, respectively. The initial torus mass around the BH is set to $0.1\,M_\odot$. The torus specific angular momentum, $l$, is related to the angular velocity, $\Omega_{\rm disk}$, by the scaling law $l \propto \Omega_{\rm disk}^{-1/7}$. For the viscous parameters, we employ $\alpha_{\rm vis}=0.05$ and $H_{\rm vis}=9\,{\rm km}\,\left(M_{\rm BH}/3\,M_\odot\right)\approx 2 M_{\rm BH}$, where $M_{\rm BH}$ is the BH mass.

We employ a cylindrical coordinate system to solve the viscous HD equations, with $x$ and $z$ denoting the cylindrical radius and vertical coordinate, respectively. The grid is non-uniform in both the $x$ and $z$ directions, with the grid spacing increasing outward at a constant rate $\eta$, which is set to $\eta=1.0125$ by default. The innermost (and hence the finest) grid spacing, $\Delta x_\mathrm{min}$, is determined such that the grid in each coordinate direction covers the range from $0$ to $\approx 3.75 \times 10^3\,{\rm km}$ with $320$ grid cells. To follow the ejecta matter out to large radii, we extend the computational domain after switching to the simplified cooling scheme ($t\geq1\,{\rm s}$) by adding grid cells in the outer region, such that the grid in each coordinate direction covers the range from $0$ to $\approx 1.23\times 10^4\,{\rm km}$ with $416$ grid cells.

For solving the radiation fields, we set $N_{\rm trg}=120$, $\Delta \tau_{\rm thin}=1/30$ and $f_{\rm thin}=3/5$ for ${\bar \nu}_e$, and $\Delta \tau_{\rm thin}=1/10$ and $f_{\rm thin}=1/5$ for the other species. To reduce MC shot noise (statistical errors), we employ the continuous absorption method with a threshold parameter of $r_{\rm abs}=0.1$ (see Ref.~\cite{Kawaguchi:2022tae} for details). Note that, with the continuous absorption method, the fluid-rest-frame radiation energy in optically thick cells is typically resolved by $N_{\rm trg}/r_{\rm abs}\approx 10^3$ MC packets. With this setup, $\approx 10^7$--$10^8$ MC packets are evolved in each time step. To reduce the computational cost, we limit the region in which the radiation fields are solved to $r\leq r_{\rm rad}\approx 450\,{\rm km}$ in this work. We justify this treatment by confirming that the absorption and emission timescales are always more than an order of magnitude longer than the simulation time.

To investigate the impact of FFC on the evolution of the system, it is necessary to compare simulations with and without the feedback from FFC. In addition, including the FFC feedback generally modifies the neutrino distribution functions in a way that tends to suppress ELN--XLN crossings. Consequently, the locations and physical origins of the crossings that trigger FFI can become less apparent in simulations with FFC feedback~\citep{2025PhRvD.112d3015A,Lund:2025jjo}. Therefore, examining the FFI growth timescale and the ELN--XLN crossing structure based on the neutrino distribution functions obtained without FFC feedback is also useful for understanding where and why FFI develops in the first place. In the following, we refer to the simulation without FFC feedback, in which the FFI growth timescale and ELN--XLN crossings are evaluated from the resulting neutrino distribution functions, as the model without FFC, and to the simulation that includes the FFC feedback as the model with FFC.

\section{Diagnostics}\label{sec:diag}

Here, we briefly summarize various quantities used to analyze the simulation results. In this work, the ejected matter is identified using the so-called Bernoulli criterion: matter in a hydrodynamics cell where $-h u_t$ is larger than $h_{\rm min}$ is considered gravitationally unbound and classified as ejecta. Here, $u_t$ denotes the lower time component of the fluid 4-velocity, and $h_{\rm min}\approx0.9986\,c^2$ denotes the minimum specific enthalpy in the employed tabulated EoS. Specifically, we define the ejecta component as the matter that escapes beyond the radius $r=r_{\rm ext}=4500\,{\rm km}$ and satisfies the Bernoulli condition:
\begin{align}
    M_{\rm eje}&=\int dt\int_{r=r_{\rm ext}} dS_i \rho_* v^i\Theta\left[-h u_t-h_{\rm min}\right],\label{eq:def-ejem}
\end{align}
where $dS_i$ is the coordinate surface element, $\rho_*=\rho \alpha u^t \sqrt{\gamma}=\rho w \sqrt{\gamma}$ is the conserved baryon mass density of the matter with $w(=\alpha u^t)$, $\alpha$, $u^t$, and $\gamma$ being the Lorentz factor, lapse function, (upper) time component of the four velocity, and determinant of the spatial metric, respectively. $v^i$ is the spatial coordinate velocity defined by $u^i/u^t$ with $u^\mu$ being the fluid four velocity. $\Theta$ denotes the Heaviside step function. We only consider matter that escapes after the simulations are switched to the simplified cooling scheme ($t\approx1\,{\rm s}$) to avoid accounting for ejecta artificially formed during the initial transition phase ($<2\times 10^{-3}\,M_{\odot}$).

The asymptotic kinetic energy of the ejecta, $E_{\rm kin,eje}$, is measured as
\begin{align}
    E_{\rm kin,eje}=\int dt\int_{r=r_{\rm ext}} dS_i &\rho_* \left(-h u_t-h_{\rm min}\right)v^i\nonumber\\
    &\times\Theta\left[-h u_t-h_{\rm min}\right].\label{eq:def-ejeke}
\end{align}

The asymptotic velocity of the ejecta is then estimated\footnote{The asymptotic velocity of the ejecta is estimated here under the assumption that the specific enthalpy of the matter reaches $h_{\rm min}$ without energy losses. In reality, the velocity will be lower than this estimate because not all nuclear binding energy may be released to reach $h_{\rm min}$, and some of the released energy is carried away by neutrinos emitted following r-process decay, as well as by non-thermalized electrons and photons. Therefore, this estimate has an uncertainty of order $0.01 c$.} as $v_{\rm eje}=\sqrt{2E_{\rm kin,eje}/M_{\rm eje}}$. The mass-averaged electron fraction, $Y_{e,{\rm eje}}$, and entropy per baryon, $s_{\rm eje}$, of the ejecta are also measured using quantities defined in the same manner as in Eq.~\eqref{eq:def-ejem}, but with $\rho_*$ replaced by $\rho_* Y_e$ and $\rho_* s_{\rm eje}$, respectively, and dividing the resulting quantities by the total ejecta mass $M_{\rm eje}$.

The neutrino luminosity and number emission rate for each neutrino species $\nu_i$ ($L_{\nu_i}$ and ${\dot N}_{\nu_i}$, respectively) are obtained from the MC packets escaping at $r=r_{\rm rad}\approx 450\,{\rm km}$:
\begin{align}
    L_{\nu_i}&=-\frac{1}{\Delta t}\sum_{k,{\rm escape}} w_k^{\nu_i} p_{(k),t},\\
    {\dot N}_{\nu_i}&=\frac{1}{\Delta t}\sum_{k,{\rm escape}} w_k^{\nu_i}.
\end{align}
Here, $w_k^{\nu_i}$ and $p_{(k),t}$ denote the weight and lower time component of the neutrino 4-momentum for the $k$-th escaped MC packet, respectively. The average energy of emitted neutrinos, $\left<\epsilon_{\nu_i}\right>_{\rm ems}$, is calculated as $\left<\epsilon_{\nu_i}\right>_{\rm ems}=L_{\nu_i}/{\dot N}_{\nu_i}$.

The total pair annihilation energy deposition rate is calculated as
\begin{align}
    L_{\rm pair}=\sum_{{\nu_i}}\int d^3x\sqrt{\gamma}\,{\rm max}\left(-G_{{\nu_i},t}^{{\rm pair}},0\right),
\end{align}
where $d^3x$ denotes the coordinate volume element and $G_{{\nu_i},t}^{{\rm pair}}$ denotes the lower time component of the radiation 4-force density contributed by neutrino pair processes ~\citep{Kawaguchi:2025con}.

\section{Result}\label{sec:res}

\subsection{Matter Profiles and FFI Diagnostics}

\begin{figure*}[t]
 	 \includegraphics[width=0.49\linewidth]{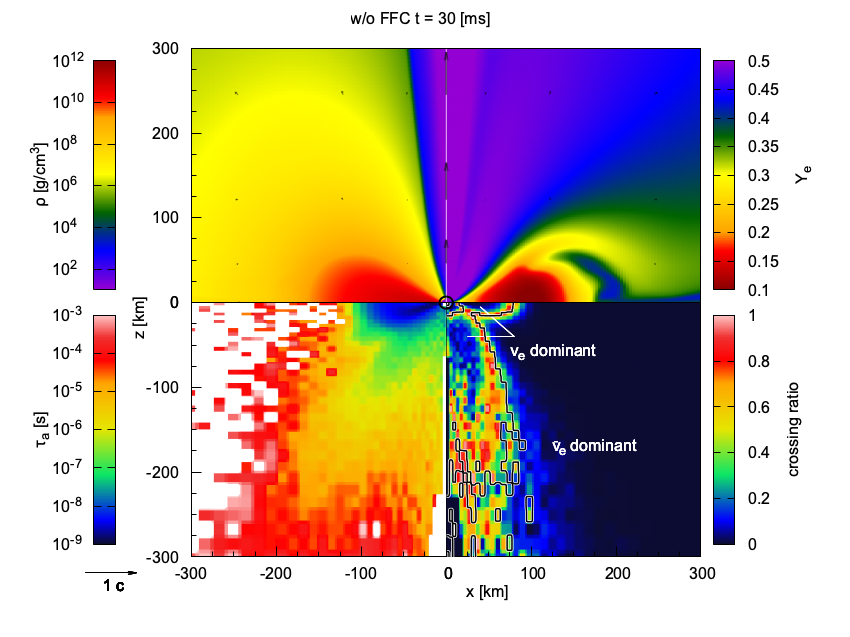}
 	 \includegraphics[width=0.49\linewidth]{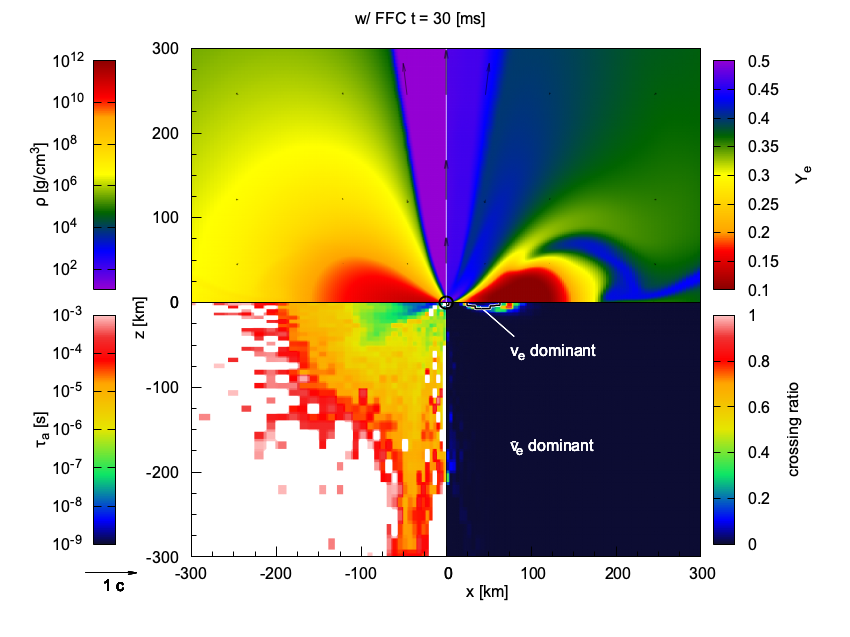}
 	 \includegraphics[width=0.49\linewidth]{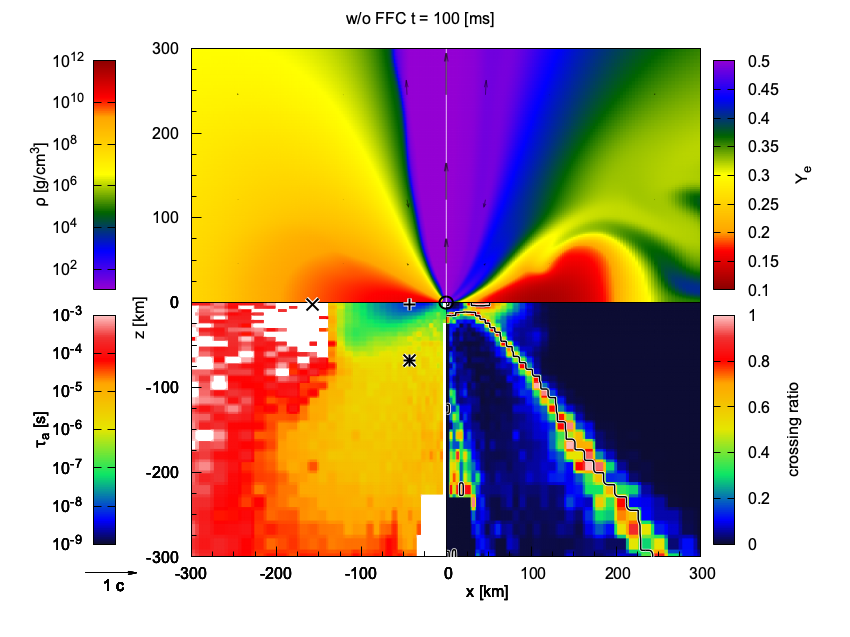}
 	 \includegraphics[width=0.49\linewidth]{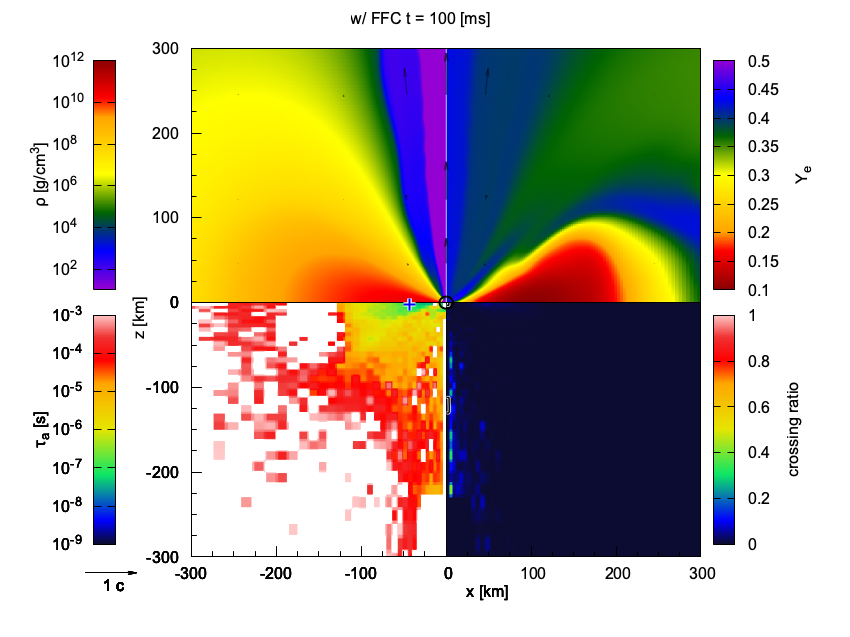}\\
 	 \includegraphics[width=0.49\linewidth]{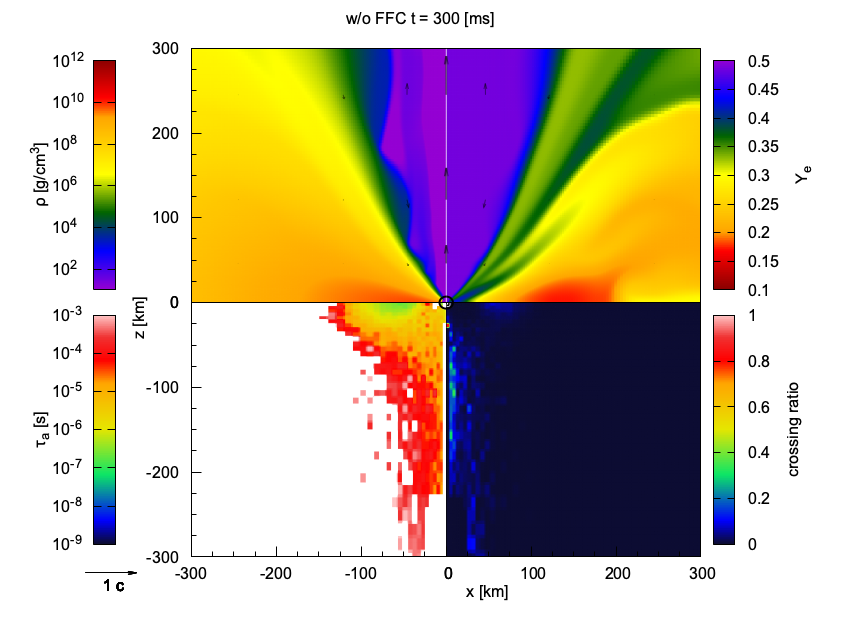}
 	 \includegraphics[width=0.49\linewidth]{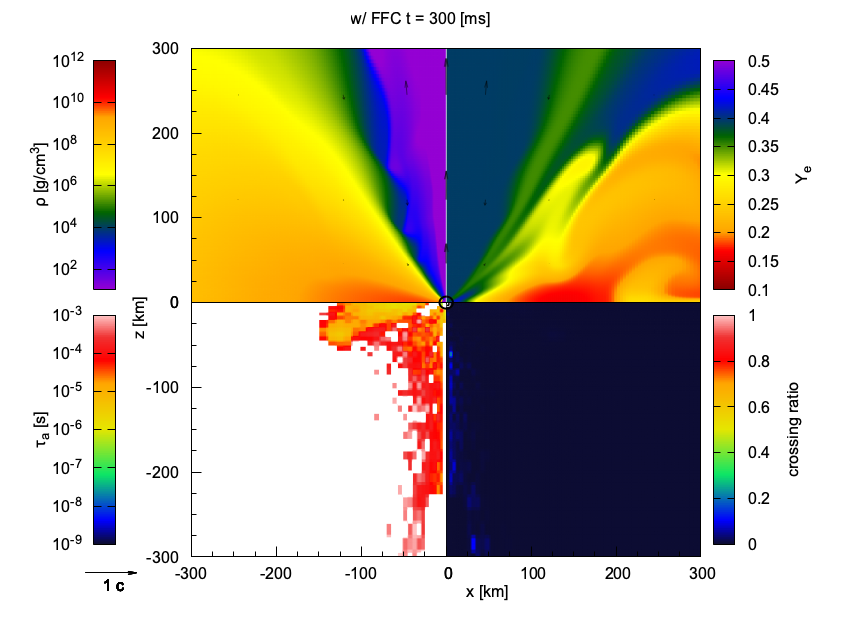}
 	 \caption{Snapshots for the baryon mass density ($\rho$), electron fraction ($Y_e$), FFI growth timescale ($\tau_{\rm a}$), and crossing ratio (${\rm min}\left(A/B,B/A\right)$) profiles for the models without FFC (Left panels) and with FFC (Right panels). The harmonic and arithmetic averaged values within $\pm10\,{\rm ms}$ are shown for FFI growth timescale and crossing ratio, respectively. The black solid curves denote the location where electron neutrino and electron antineutrino number density are identical. The top, middle, and bottom panels show the snapshots for $t=30$, $100$, and $300\,{\rm ms}$, respectively. The plus, cross, and star symbols indicate the locations where the angular distributions shown in Fig.~\ref{fig:dist_c} are evaluated.}
	 \label{fig:prof}
\end{figure*}

Figure~\ref{fig:prof} shows snapshots of the baryon mass density ($\rho$), electron fraction ($Y_e$), FFI growth timescale ($\tau_{\rm a}$), and crossing ratio (${\rm min}\left(A/B,B/A\right)$)~\citep{Richers:2015lma}, which indicates the depth of the ELN--XLN crossing, for the simulations without FFC (left panels) and with FFC (right panels). Both models evolve broadly in the same way. During the first few tens of milliseconds, the outer layer of the torus expands as the system relaxes from the initial conditions, and the system gradually settles into a quasi-steady evolving phase. Subsequently, the torus gradually expands due to angular momentum transport by viscosity, while $Y_e$ increases as the density decreases. Although viscosity heats the torus matter, the outflow initially remains suppressed as long as neutrino cooling is efficient. As the torus expands further, however, its temperature decreases and neutrino cooling becomes inefficient. Eventually, convective motions develop in the torus, and the outflow begins to emerge after $t\sim 1\,{\rm s}$.

First, we compare the mass density and electron fraction profiles between the two models. The mass density profiles at the same epochs are similar, although the torus in the model with FFC is slightly less extended than that in the model without FFC. A more noticeable difference is found in the electron fraction: the model with FFC exhibits systematically lower values of $Y_e$ than the model without FFC~\cite{Li:2021vqj,Just:2022flt}. As we discuss in more detail below, this difference is caused by enhanced neutrino cooling and reduced neutrino absorption resulting from FFC.

We then examine the profiles of the FFI growth timescale, $\tau_{\rm a}$, and the crossing ratio, focusing particularly on the model without FFC. This allows us to identify where and when FFC can be activated, without the influence of its feedback on the neutrino distributions. At $t=30\,{\rm ms}$, regions with $\tau_{\rm a}<10^{-3}\,{\rm s}$ are found almost everywhere for $\theta\lesssim \pi/4$, as well as at $x\lesssim 200\,{\rm km}$ for $\theta\gtrsim \pi/4$. The most unstable region, where $\tau_{\rm a}$ reaches $\approx 10^{-9}\,{\rm s}$, is located around the high-density region of the torus ($\rho\gtrsim 10^{10}\,{\rm g\,cm^{-3}}$), but is offset from the region of the highest mass density and rather surrounds it. This stems from the fact that $\nu_e$ and $\bar{\nu}_e$ approach thermal equilibrium and become more isotropic in the optically thick region, making ELN--XLN crossings less likely to develop~\citep{Just:2022flt} (see also Fig.~\ref{fig:yecomp} in Sec.~\ref{sec:mat}).

\begin{figure*}[t]
 	 \includegraphics[width=\linewidth]{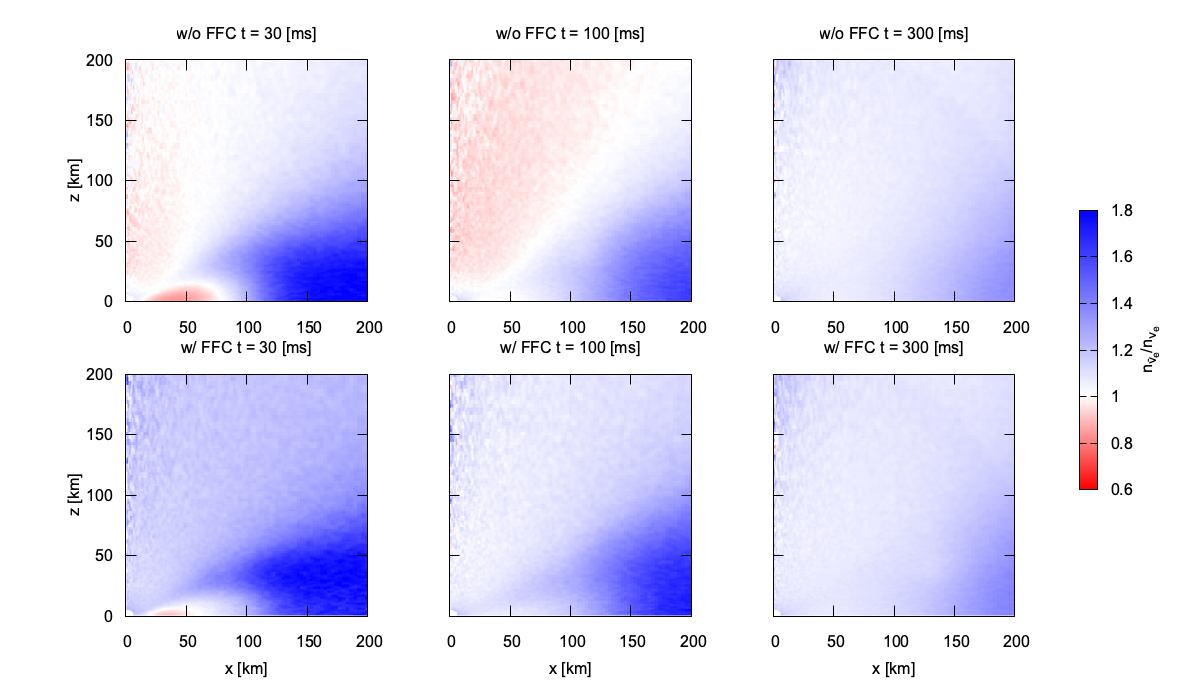}
 	 \caption{Snapshots of the neutrino asymmetry parameter, $n_{{\bar \nu}_e}/n_{\nu_e}$, for the models without FFC (Top panels) and with FFC (Bottom panels). The left, middle, and right panels show the snapshots at $t=30$, $100$, and $300\,{\rm ms}$, respectively. The values are computed from the neutrino number densities averaged over $\pm10\,{\rm ms}$. See Ref.~\citep{Just:2022flt} for a similar diagnostic.}
	 \label{fig:nu_ratio_prof}
\end{figure*}

The crossing ratio exceeds 0.5 in the funnel region and around the high-density region of the torus. This feature can be understood from the profile of the local neutrino number ratio. Figure~\ref{fig:nu_ratio_prof} shows the profiles of the neutrino asymmetry parameter, $n_{{\bar \nu}_e}/n_{\nu_e}$\footnote{The subtle discontinuous features seen at $r\approx 220\,{\rm km}$ in the right panel of Fig.~\ref{fig:nu_ratio_prof} ($t=300\,{\rm ms}$) are caused by an artifact of the residual packet prescription described in Sec.~\ref{sec:method:pckcntrl}. Although energy and momentum are conserved during the resampling of the residual packets, information about higher moments of the distribution function is lost, slightly modifying the subsequent neutrino radiation transport. The resulting changes in the neutrino number density are only a few percent, occurring mainly at large radii ($r\gtrsim 200\,{\rm km}$), where FFC is no longer significant, particularly at late times ($t\gtrsim 300\,{\rm ms}$). Tests with the prescription switched off confirm that its impact on the results is no larger than the MC shot noise (see Sec.~\ref{sec:method:pckcntrl}).} with $n_{\nu_e}$ and $n_{{\bar \nu}_e}$ being the neutrino number densities for $\nu_e$ and ${\bar \nu}_e$, respectively, as defined in Ref.~\citep{Just:2022flt}. In the funnel region, the dominant neutrino species changes from $\nu_e$ on the polar side to $\bar{\nu}_e$ on the equatorial side. This transition is associated with the different spatial distributions of the $\nu_e$ and $\bar{\nu}_e$ emission regions (see Sec.~\ref{sec:angdist}). In particular, the $\nu_e$ emission region extends to larger cylindrical radii than the ${\bar\nu}_e$ emission region. Consequently, the $\nu_e$ emission surface subtends a larger solid angle as seen from the polar region, leading to a higher $\nu_e$ number density there than that of ${\bar\nu}_e$ due to this geometrical effect~\citep{Wu:2017drk}. On the equatorial side, in contrast, ${\bar\nu}_e$ dominates because its emissivity is larger than that of $\nu_e$. Around the boundary between these two regions, where the number densities of $\nu_e$ and ${\bar\nu}_e$ become nearly identical, ELN--XLN crossings are more readily formed, resulting in the large crossing ratios observed there. A similar balance between the $\nu_e$ and ${\bar\nu}_e$ number densities is also found around the high-density region of the torus, where $\nu_e$ dominates owing to its higher emissivity compared to ${\bar\nu}_e$ (see Sec.~\ref{sec:angdist}).

It is interesting to note that resonance-like CFI may arise in these regions where the number densities of $\nu_e$ and $\bar{\nu}_e$ are nearly equal~\citep{2023PhRvD.108h3002X,2023PhRvD.107l3011L}. If such resonance-like CFI develops, flavor conversions could be more vigorous than those observed in the present study, since collisional flavor swaps appear to be a generic outcome in the nonlinear regime (see, e.g., Refs.~\cite{2024PhRvD.109j3009K,2026PhRvD.114d3059T}). A detailed investigation of this possibility, however, must await the development of a subgrid model for CFI (including normal non-resonance CFI), which should be established on the basis of quantum kinetic theory~\citep{2025PhRvD.112b3029F,2025PhRvD.111j3029Z,2026arXiv261111351L}.

At $t=100\,{\rm ms}$, the overall morphology of the $\tau_{\rm a}$ profile remains similar to that at $t=30\,{\rm ms}$, but its values increase by several orders of magnitude. The crossing-ratio profile also retains a similar overall morphology, although the region with large crossing ratios in the torus becomes smaller. This is associated with the inward movement of the $n_{\nu_e}=n_{{\bar\nu}_e}$ contour, reflecting the increasing dominance of ${\bar \nu}_e$ emission as electron degeneracy decreases. In contrast, the region with large crossing ratios in the funnel extends to larger opening angles. This change can be understood from the evolution of the $\nu_e$ emission region. At $t=30\,{\rm ms}$, the $\nu_e$ neutrinosphere is still present and has a somewhat geometrically thick structure. By $t=100\,{\rm ms}$, however, the neutrinosphere has nearly disappeared, leaving a geometrically thinner emission region. Consequently, the geometrical effect arising from the $\nu_e$ emission region extending to larger cylindrical radii than the $\bar{\nu}_e$ emission region becomes more pronounced.

By $t=300\,{\rm ms}$, the area of the region with $\tau_{\rm a}<10^{-3}\,{\rm s}$ has shrunk significantly, and $\tau_{\rm a}$ exceeds $10^{-7}\,{\rm s}$ everywhere. At this epoch and later, $\bar{\nu}_e$ dominates the neutrino number density almost everywhere. Consequently, the crossing ratio becomes smaller than 0.1 throughout almost the entire system. These results indicate that FFC is expected to play only a minor role for $t \gtrsim 300\,{\rm ms}$, as we confirm in the following sections.

Finally, we note that the gaps in the $\tau_{\rm a}$ and crossing-ratio profiles in the polar region above $z\approx 220\,{\rm km}$ are artifacts caused by the residual packet prescription employed in the simulations (see Sec.~\ref{sec:method}). Indeed, these gaps disappear when the prescription is turned off. In addition, the fluctuations in $\tau_{\rm a}$ around $10^{-4}\,{\rm s}$ in the equatorial region, found at $\theta\gtrsim\pi/3$ and $x\gtrsim 200\,{\rm km}$, may be due to MC shot noise resulting from an insufficient number of MC packets. Nevertheless, we confirmed that the main conclusions are not affected by these artifacts, since FFC in these regions is unimportant owing to the large values of $\tau_{\rm a}$ and the small values of the crossing ratio.

\subsection{Angular Distributions in the Model without FFC}\label{sec:angdist}

\begin{figure*}
 	 \includegraphics[width=0.3\linewidth]{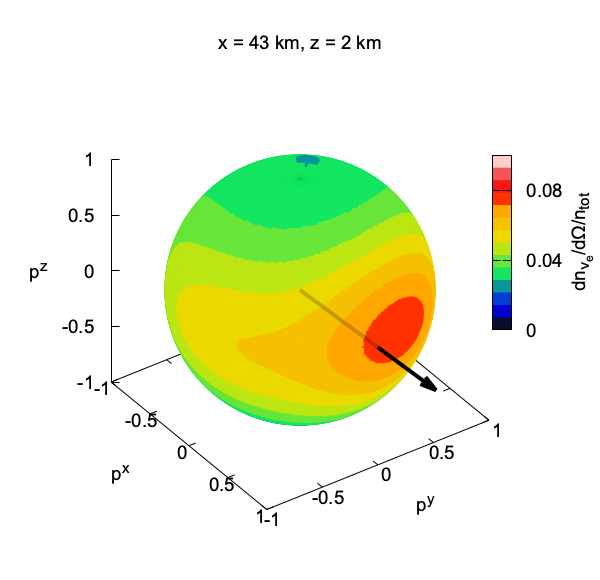}
 	 \includegraphics[width=0.3\linewidth]{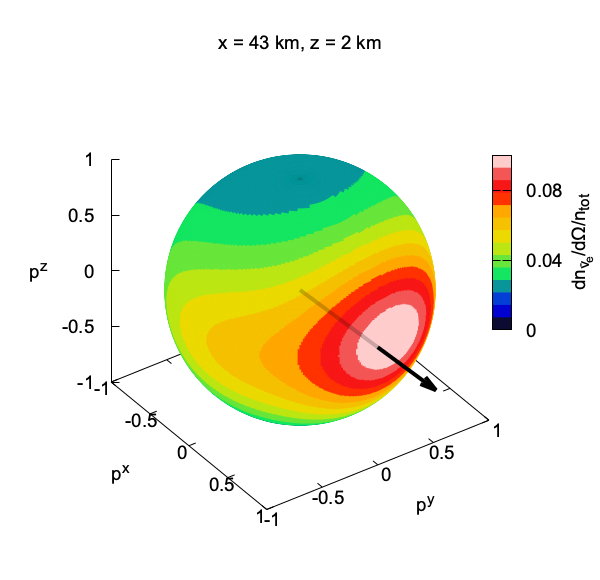}
 	 \includegraphics[width=0.3\linewidth]{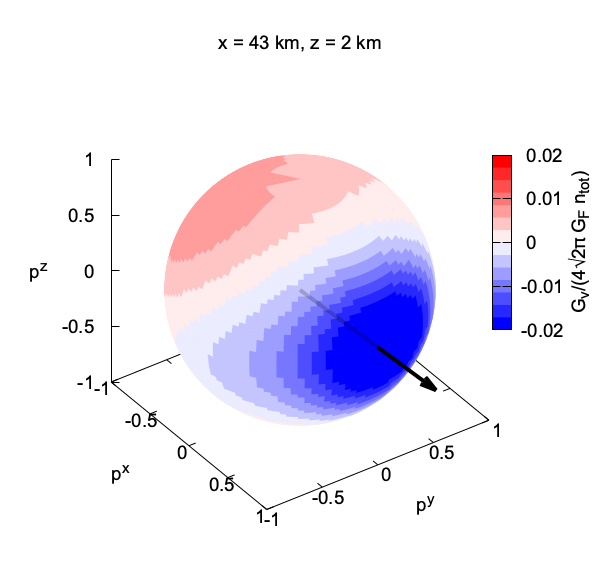}\\
 	 \includegraphics[width=0.3\linewidth]{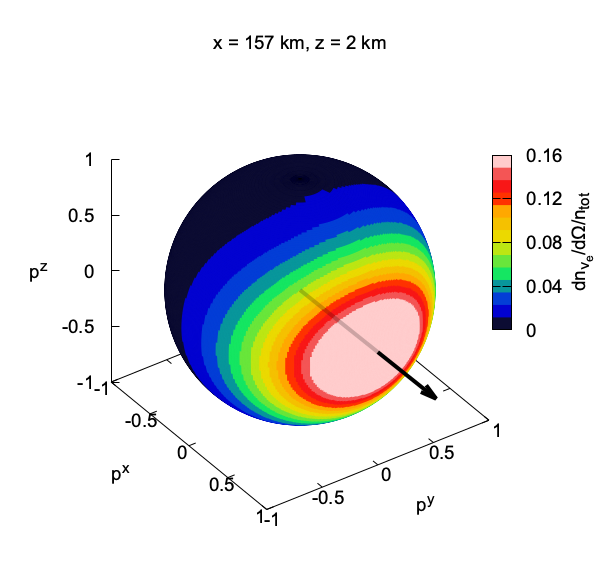}
 	 \includegraphics[width=0.3\linewidth]{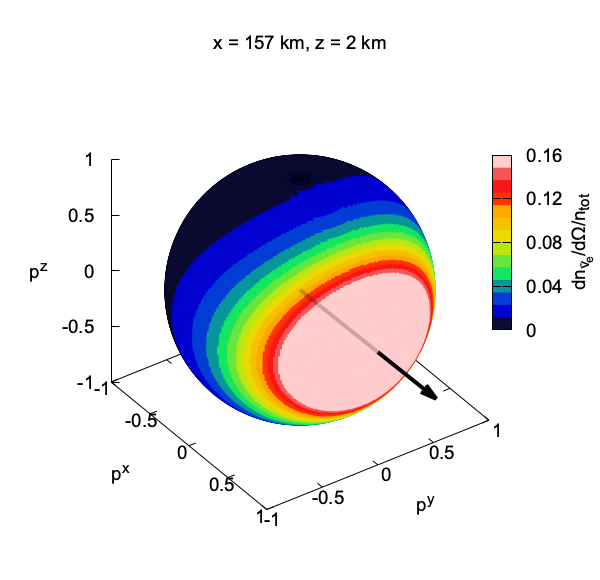}
 	 \includegraphics[width=0.3\linewidth]{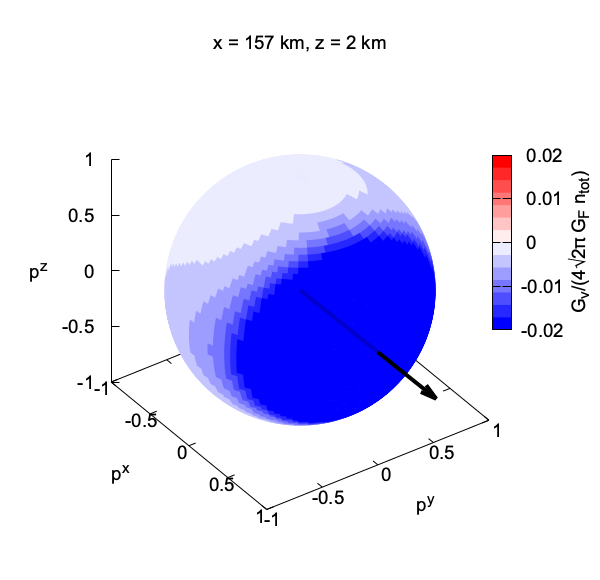}\\
 	 \includegraphics[width=0.3\linewidth]{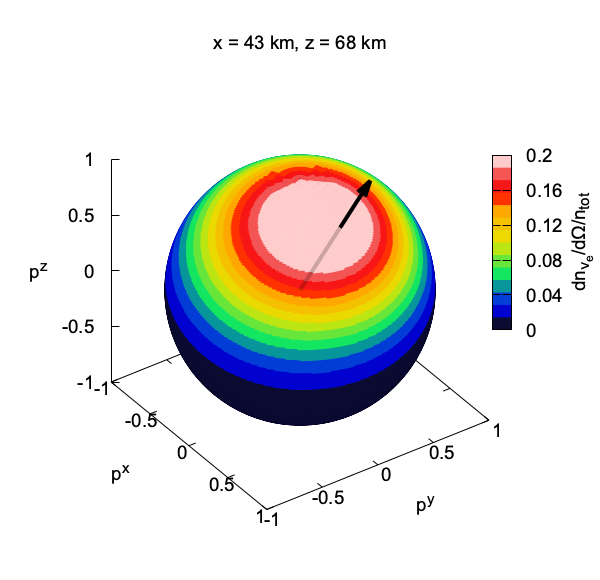}
 	 \includegraphics[width=0.3\linewidth]{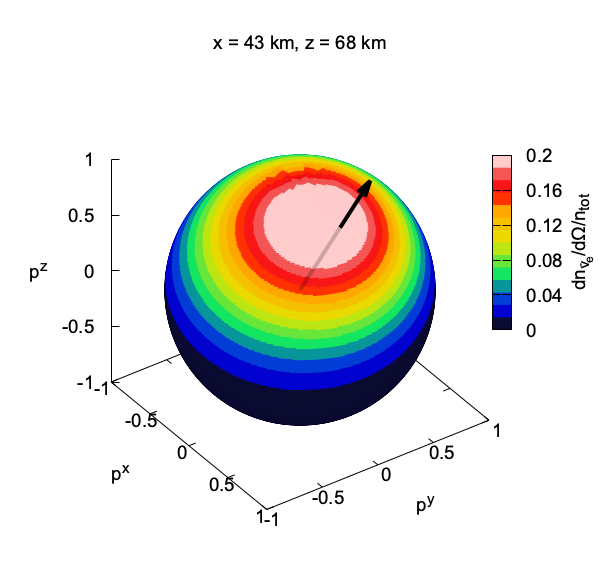}
 	 \includegraphics[width=0.3\linewidth]{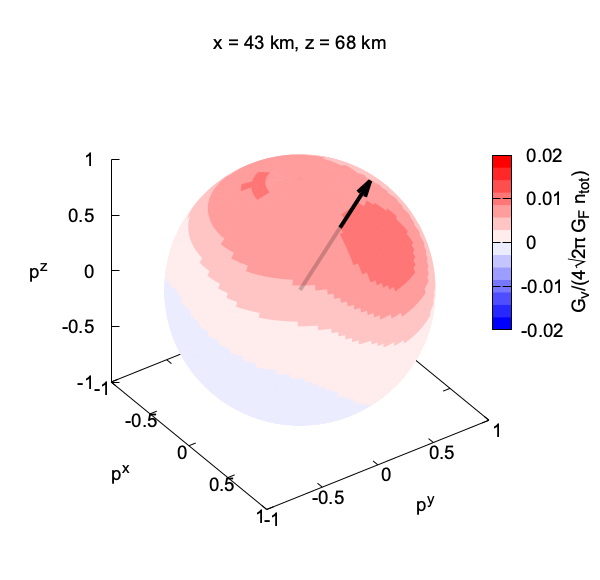}
 	 \caption{Angular distributions of $\nu_e$ (Left panels) and ${\bar \nu}_e$ (Middle panels), and $G_v/(\sqrt{2} G_{\rm F})$ (Right panels) for the simulations without FFC at $t\approx 100\,{\rm ms}$ reconstructed using the spherical-harmonic modes up to $l=7$. The top, middle, and bottom panels denote the distributions measured in the cell centered at $(x,z)=$ (43\,km, 2\,km), (157\,km, 2\,km), and (43\,km, 68\,km), respectively, which correspond to the black plus, cross, and star symbols in Fig.~\ref{fig:prof}. The black arrows denote the spatial radial direction. Note that the distribution functions are measured in a tetrad frame of the comoving observer to the matter motion and normalized by the total comoving neutrino number density ($n_{\rm tot}$).}
	 \label{fig:dist_c}
\end{figure*}

To investigate how the ELN--XLN crossing is produced, we plot the angular distributions of $\nu_e$ and $\bar{\nu}_e$, as well as $G_v$, for a few representative locations in the simulations without FFC at $t\approx 100\,{\rm ms}$. Here, we focus on the distributions measured in the cells centered at $(x,z)=(43\,{\rm km},2\,{\rm km})$, $(157\,{\rm km},2\,{\rm km})$, and $(43\,{\rm km},68\,{\rm km})$, which correspond to the black plus, cross, and star symbols in Fig.~\ref{fig:prof}, respectively.

\begin{figure}
 	 \includegraphics[width=\linewidth]{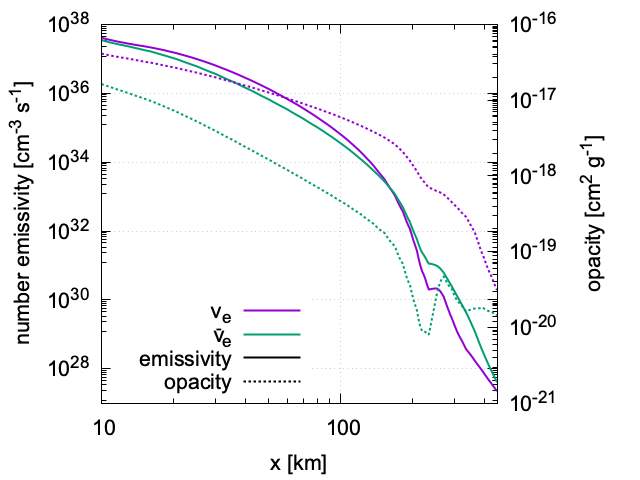}
 	 \caption{Number emissivity and Fermi-Dirac mean opacity profiles for $\nu_e$ and ${\bar \nu}_e$ in the equatorial plane at $t=100\,{\rm ms}$. The Fermi-Dirac mean opacity is defined as the energy-averaged total opacity weighted by the Fermi-Dirac distribution corresponding to $\beta$ equilibrium for the local values of $\rho$, $T$, and $Y_e$.} 
	 \label{fig:opc_nems_eq}
\end{figure}

First, we focus on the distributions in the cell centered at $(x,z)=(43\,{\rm km},2\,{\rm km})$, where a significant ELN--XLN crossing is present. In this region, $\bar{\nu}_e$ has a more forward-peaked angular distribution and is more abundant than $\nu_e$ along the radial direction. This is because $\bar{\nu}_e$ emitted in the high-emissivity region close to the BH is less attenuated during propagation owing to its lower opacity compared to $\nu_e$ (see Fig.~\ref{fig:opc_nems_eq}). On the other hand, $\nu_e$ has a larger isotropic component than $\bar{\nu}_e$. This reflects the fact that the local $\nu_e$ emissivity is larger than that of $\bar{\nu}_e$, contributing to the isotropic component of the distribution. As a result, the $G_v$ distribution exhibits negative values along the radial direction, surrounded by positive values, making the region highly unstable to FFC. Similar angular distributions and ELN--XLN profiles have been reported in Ref.~\cite{Urquilla:2026bff}.

The situation changes at larger cylindrical radii. The distributions in the cell centered at $(x,z)=(157\,{\rm km},2\,{\rm km})$ again show a more forward-peaked angular distribution for $\bar{\nu}_e$ than for $\nu_e$, but the isotropic component is also dominated by $\bar{\nu}_e$. This is because, at larger cylindrical radii, $\bar{\nu}_e$ also has a larger emissivity than $\nu_e$ owing to the lower electron degeneracy and the reduction in the abundance of free protons due to nuclear formation (see Fig.~\ref{fig:opc_nems_eq}). As a result, $G_v$ remains negative in all directions, and the ELN--XLN crossing disappears. The emissivity of $\bar{\nu}_e$ exceeds that of $\nu_e$ for $x\gtrsim150\,{\rm km}$, consistent with the fact that the unstable region extends to a similar cylindrical radius (see Fig.~\ref{fig:prof}).

Finally, we focus on the distribution functions in the funnel region above the torus, at $(x,z)=(43\,{\rm km},68\,{\rm km})$. Both $\nu_e$ and $\bar{\nu}_e$ exhibit strongly forward-peaked angular distributions directed away from the center. Since the high-emissivity region of $\nu_e$ has a larger emissivity and occupies a larger projected area than that of $\bar{\nu}_e$ as viewed from the funnel region, the forward-peaked component is dominated by $\nu_e$. On the other hand, the local emissivity of $\bar{\nu}_e$ exceeds that of $\nu_e$ at large radii. As in the equatorial region discussed above, the local emissivity contributes mainly to the isotropic component of the distribution. As a result, the isotropic component is dominated by $\bar{\nu}_e$, creating a shallow ELN--XLN crossing. This may also be attributed to the enhanced backward scattering of $\bar{\nu}_e$ due to the larger nucleon-scattering cross section resulting from their higher average energy compared to $\nu_e$ (Fig.~\ref{fig:nu}; see also~\citep[e.g.,][]{2019ApJ...886..139N}).
 
Since the ELN--XLN crossings are generally shallow, their detailed properties may be sensitive to finite MC packet statistics and angular resolution, and the instability in these regions could be underestimated in the present simulations (see Sec.~\ref{sec:dis} and Appendix~\ref{app:naga}). Nevertheless, we verified that the presence of the crossing and the overall angular distributions as well as the extent of the unstable region do not change significantly when larger numbers of MC packets or higher values of $l_{\rm max,0}$ are adopted.

\subsection{The Model with FFC feedback}

\begin{figure*}
 	 \includegraphics[width=0.3\linewidth]{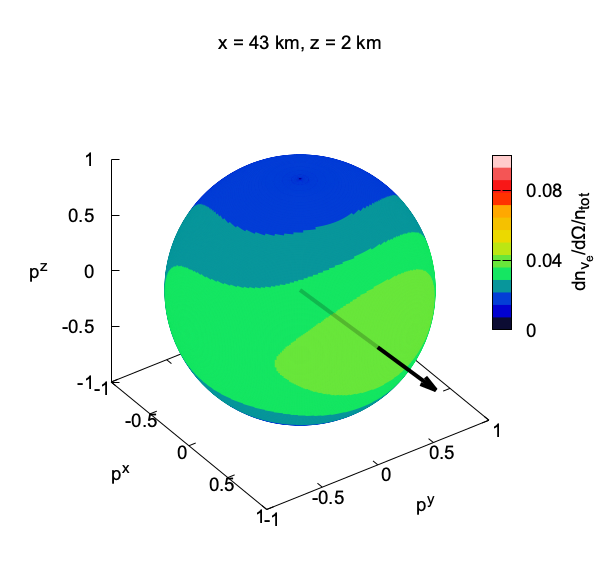}
 	 \includegraphics[width=0.3\linewidth]{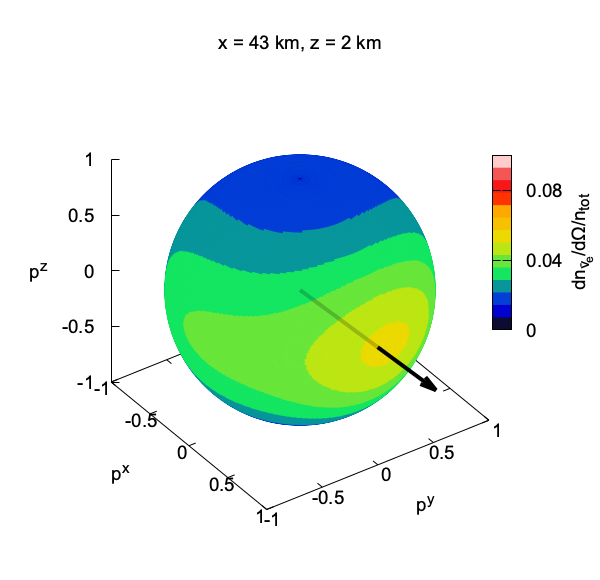}
 	 \includegraphics[width=0.3\linewidth]{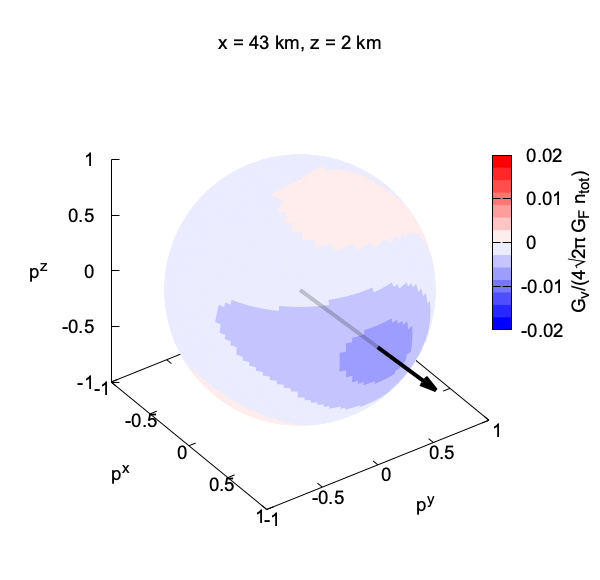}
 	 \caption{The same as the top panels in Fig.~\ref{fig:dist_c} but for the simulation with FFC. The distributions measured at $(x,z)=$ (43\,km, 2\,km) which correspond to the blue plus symbol in Fig.~\ref{fig:prof}.}
	 \label{fig:dist_ffc_c}
\end{figure*}

We now turn our attention to the $\tau_{\rm a}$ and crossing-ratio profiles for the model with FFC. The right panels of Fig.~\ref{fig:prof} show that, at every epoch, the $\tau_{\rm a}$ values are larger by several orders of magnitude, and the regions with short $\tau_{\rm a}$ are less extended than those at the same epoch in the model without FFC. The crossing-ratio profiles also show significantly smaller values and indicate that the ELN--XLN crossing disappears almost everywhere in the system compared to the model without FFC. This is a natural consequence of the fact that FFC acts in a direction to eliminate the ELN--XLN crossing~\citep{2025PhRvD.112d3015A,Lund:2025jjo}. Fig.~\ref{fig:dist_ffc_c} shows the angular distributions of $\nu_e$ and $\bar{\nu}_e$, as well as the $G_v$ distribution, measured at $(x,z)=(43\,{\rm km},2\,{\rm km})$ in the simulation with FFC feedback. As expected, the isotropic component of the $\nu_e$ distribution and the forward-peaked component of the $\bar{\nu}_e$ distribution are reduced, making the two angular distributions more similar and thereby weakening the ELN--XLN crossing. Note that this comparison is intended to be qualitative, rather than to quantify the direct changes in the neutrino distributions induced by FFC, because the feedback also modifies the global structure and evolution of the system, as well as the properties of the neutrino radiation propagating into this region.

\begin{figure}
 	 \includegraphics[width=\linewidth]{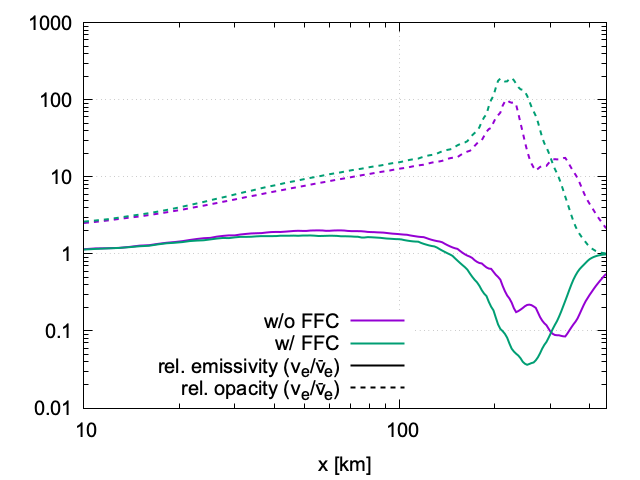}
 	 \caption{Ratios of the $\nu_e$ to ${\bar \nu}_e$ number emissivities (solid curves) and opacities (dashed curves) in the equatorial plane at $t=100\,{\rm ms}$ for the models with and without FFC.} 
	 \label{fig:rel_ems}
\end{figure}

An important point is that, while large crossing ratios are found in the funnel region in the simulation without FFC for $t\leq 100\,{\rm ms}$, where the number densities of $\nu_e$ and $\bar{\nu}_e$ are nearly identical, such features disappear in the simulation with FFC. In the latter model, $\bar{\nu}_e$ dominates over $\nu_e$ throughout the funnel region (see Fig.~\ref{fig:nu_ratio_prof}). This reflects the reduction in $Y_e$ in the torus due to FFC, which leads to a higher neutron-to-proton ratio and thereby suppresses the $\nu_e$ emissivity and enhances its opacity relative to those of $\bar{\nu}_e$ (see Fig.~\ref{fig:rel_ems}). Although the changes in emissivity and opacity are relatively modest, they can have a noticeable overall impact because $\bar{\nu}_e$ dominates in most regions, while even in regions where $\nu_e$ dominates, its number density exceeds that of $\bar{\nu}_e$ by at most $\sim10\%$ (Fig.~\ref{fig:nu_ratio_prof}). As a result, the region where the $\bar{\nu}_e$ number density exceeds that of $\nu_e$ becomes more extended. This demonstrates that FFC can modify the neutrino number density profiles and thereby alter the conditions for subsequent FFC, highlighting the importance of a self-consistent treatment that includes dynamical feedback when quantifying the effects of FFC.

FFC tends to amplify the hierarchy between the number densities of $\nu_e$ and $\bar{\nu}_e$. In the framework of the BGK model and the simulation setup employed in this study, the total ELN--XLN is approximately conserved. Consequently, the local electron neutrino lepton number is approximately conserved across FFC (see Sec.~\ref{app:mthd-ELN-XLNconsv}). Suppose that $n_{\nu_e}$ is reduced by $\Delta n_{\rm FFC}$ as a result of FFC. Conservation of the local electron neutrino lepton number then requires that $n_{\bar{\nu}_e}$ also decrease by the same amount. The ratio of the post-conversion $n_{\bar{\nu}_e}$ to $n_{\nu_e}$ is therefore given by
\begin{align}
\frac{n_{\bar{\nu}_e}}{n_{\nu_e}}
\rightarrow
\frac{n_{\bar{\nu}_e}-\Delta n_{\rm FFC}}{n_{\nu_e}-\Delta n_{\rm FFC}}
=1+\frac{n_{\bar{\nu}_e}-n_{\nu_e}}{n_{\nu_e}-\Delta n_{\rm FFC}}.
\end{align}
Thus, although FFC does not change the hierarchy between $n_{\bar{\nu}_e}$ and $n_{\nu_e}$, the dominance of $\bar{\nu}_e$ becomes more pronounced if it is initially dominant $(n_{\bar{\nu}_e}>n_{\nu_e})$, whereas its subdominance becomes more pronounced if it is initially subdominant $(n_{\bar{\nu}_e}<n_{\nu_e})$. Note that the net effect of FFC on the relative abundance of $\nu_e$ and $\bar{\nu}_e$ in the system depends on where FFC occurs most strongly. Nevertheless, given the overall tendency of $\bar{\nu}_e$ to dominate in the system (Fig.~\ref{fig:nu_ratio_prof}), FFC is likely to reinforce the $\bar{\nu}_e$ dominance established by the changes in the emissivities and opacities discussed above.

We still find regions with moderate values of $\tau_{\rm a}$ and the crossing ratio in the profiles even with FFC. This is because, although FFC eliminates the ELN--XLN crossing for a given instantaneous neutrino distribution, neutrino advection continuously changes the neutrino profiles and angular distributions, thereby creating new ELN--XLN crossings during the evolution. However, the extent of the remaining ELN--XLN crossing may depend strongly on the time stepping of the evolution, since the time interval between successive FFC treatments is much longer than the FFC timescale. MC shot noise may also partly contribute to the remaining features. Thus, the residual ELN--XLN crossings may have both physical and numerical origins, and their local properties are subject to uncertainties associated with the numerical treatment. Nevertheless, since the residual ELN--XLN crossing is much weaker than that present before FFC, it is not expected to affect our results significantly. This is consistent with our finding that the main results are robust against changes in the temporal and spatial resolutions as well as the MC packet number (see Appendices~\ref{app:syserr} and~\ref{app:elnxlnconsv}). Accordingly, the local values of $\tau_{\rm a}$ and the crossing ratio after FFC should not be regarded as quantitatively reliable.

\begin{figure*}
 	 \includegraphics[width=\linewidth]{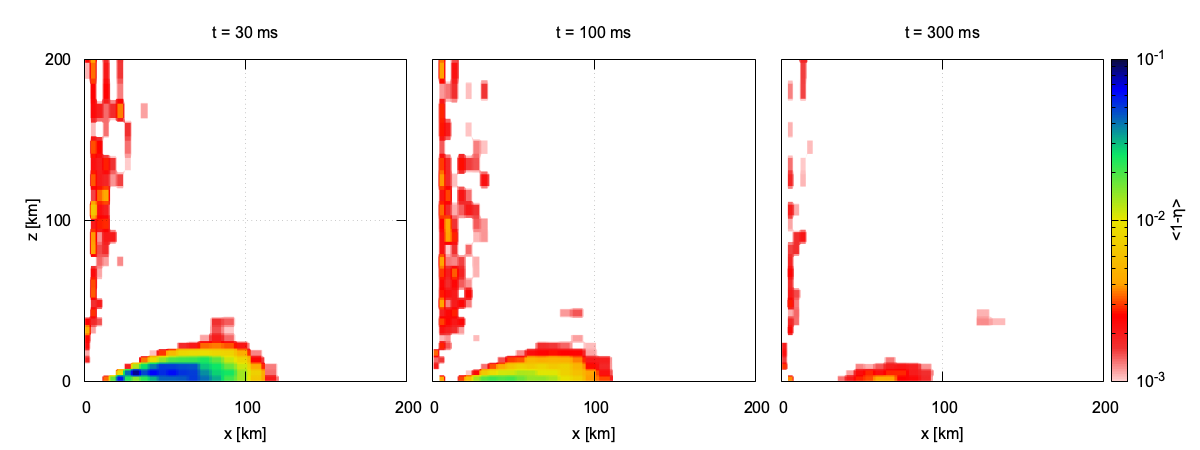}
 	 \caption{Spatial distributions of the $\nu_e$ conversion ratio via FFC at $t = 30$ (Left), $100$ (Middle), and $300\,{\rm ms}$ (Right) for the simulation with FFC. The conversion ratio in each supercell is defined as the ratio of the number of $\nu_e$ converted by FFC to the total number of $\nu_e$, with both quantities averaged over 500 time steps ($\approx 0.7\,{\rm ms}$).}
	 \label{fig:etaprof}
\end{figure*}

The actual locations where FFC occurs cannot be inferred solely from the growth-timescale profile obtained from simulations without FFC, because FFC occurring upstream along the radiation flow can modify the neutrino distribution functions downstream. To investigate where FFC actually occurs in the system, we plot the spatial distributions of the $\nu_e$ conversion ratio due to FFC at $t=30$, $100$, and $300\,{\rm ms}$ (see Fig.~\ref{fig:etaprof}). Here, the conversion ratio in each cell is defined as the ratio of the number of $\nu_e$ converted by FFC to the total number of $\nu_e$, with both quantities averaged over 500 time steps ($\approx 0.7\,{\rm ms}$). As with the residual ELN--XLN crossings discussed above, the conversion ratio can depend on the adopted time interval, since local ELN--XLN crossings generated by radiative transport and emission during each time step can grow larger with a larger time interval before FFC is applied at the end of the time step. Therefore, the conversion ratio shown in Fig.~\ref{fig:etaprof} should be regarded as an indicator of the relative importance of FFC at different locations.

The conversion-ratio profiles show that FFC occurs mostly inside the torus, with partial conversion also occurring in the polar region at $\theta\lesssim\pi/12$. Both conversion regions shrink as time evolves. The regions with significant conversion are typically smaller than the regions with short growth timescales found in the simulation without FFC (Fig.~\ref{fig:prof}). The radial extent of the conversion region in the torus ($\approx100\,{\rm km}$) approximately matches that of the region where the crossing ratio exceeds $0.2$. This may reflect the fact that significant flavor conversion is favored in regions with a deep ELN--XLN crossing, as characterized by the crossing ratio, although a small crossing ratio alone does not necessarily indicate that FFC is less significant, since the actual amount of flavor conversion also depends on the angular distributions of individual neutrino species (see the discussion in Sec.~III C of Ref.~\citep{Zaizen:2022cik}).

Several effects further limit the regions in which FFC can occur. As discussed above, the decrease in the torus $Y_e$ suppresses the $\nu_e$ emissivity and enhances its opacity relative to those of $\bar{\nu}_e$ (Fig.~\ref{fig:rel_ems}). This shifts the neutrino distributions toward $\bar{\nu}_e$ dominance, reducing the region where the number densities of $\nu_e$ and $\bar{\nu}_e$ are similar. Furthermore, FFC occurring in the inner region can suppress ELN--XLN crossings before neutrinos propagate to the outer region. Consequently, the regions where ELN--XLN crossings can form and FFC can be activated become more limited. In particular, the lack of conversion in the funnel region of the torus can be attributed to these effects. Although large crossing ratios are found in the funnel region in the simulation without FFC, where the number densities of $\nu_e$ and $\bar{\nu}_e$ are nearly identical, such features disappear in the simulation with FFC because $\bar{\nu}_e$ dominates over $\nu_e$ throughout the funnel region.

Note that weak flavor conversion still occurs within a narrow opening angle around the polar axis ($\theta\lesssim\pi/12$). Although the origin of this conversion remains unclear and may be affected by MC shot noise, additional tests with higher MC packet numbers and angular resolution did not reveal significant changes in the results. Since the total number of neutrinos converted in this region is negligible compared to that in the rest of the system, its impact on the overall results is expected to be minor. A more systematic investigation is left for future work.

\subsection{Global Properties of Neutrino Emission}

\begin{figure*}
 	 \includegraphics[width=0.48\linewidth]{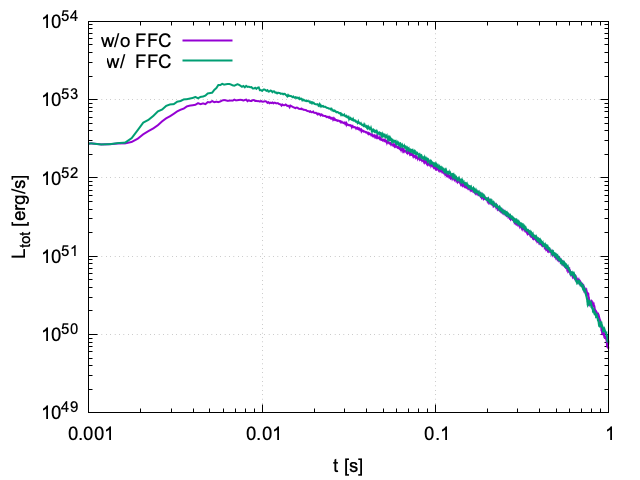}
 	 \includegraphics[width=0.48\linewidth]{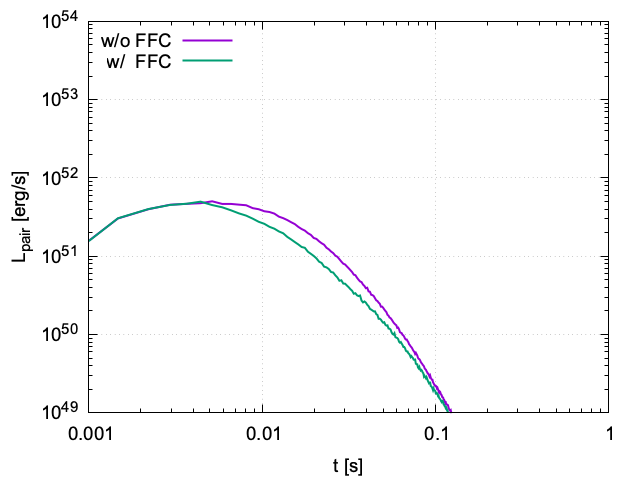}\\
 	 \includegraphics[width=0.48\linewidth]{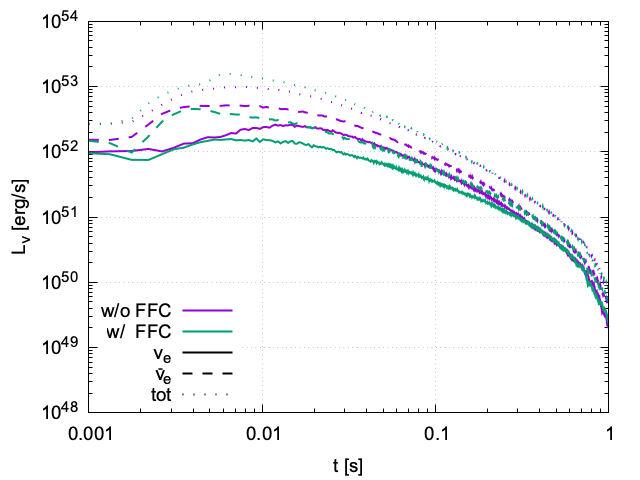}
 	 \includegraphics[width=0.48\linewidth]{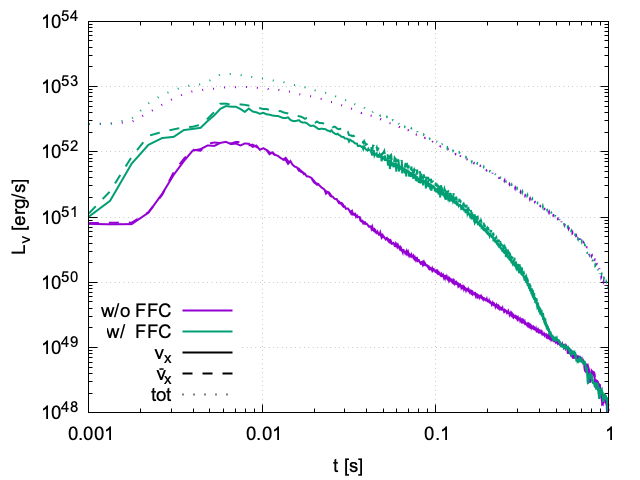}\\
 	 \includegraphics[width=0.48\linewidth]{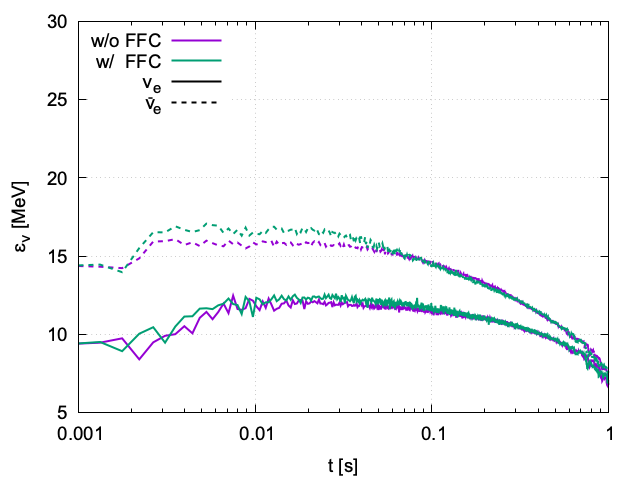}
 	 \includegraphics[width=0.48\linewidth]{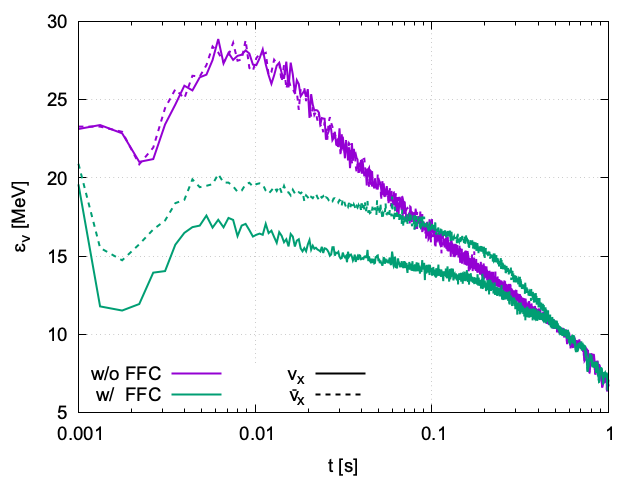}
 	 \caption{Time evolution of various quantities related to neutrino emission: (Top left) total neutrino luminosity; (Top right) total pair annihilation deposition energy; (Middle left) $\nu_e$ (solid curves) and ${\bar \nu}_e$ (dashed curves) luminosities with the total luminosity (dotted curves) as references; (Middle right) the same as the middle left panel but for $\nu_x$ (solid curves) and ${\bar \nu}_x$ (dashed curves); (Bottom left) averaged neutrino energy for $\nu_e$ (solid curves) and ${\bar \nu}_e$ (dashed curves) (Bottom right) the same as the bottom left panel but for $\nu_x$ (solid curves) and ${\bar \nu}_x$ (dashed curves).}
	 \label{fig:nu}
\end{figure*}

We now focus on the global properties of neutrino emission from the system. Figure~\ref{fig:nu} shows the time evolution of various key quantities related to neutrino emission. The total neutrino luminosity is enhanced when the FFC is taken into account~\cite{Just:2022flt,Lund:2025jjo}, as shown in the top-left panel of Fig.~\ref{fig:nu} (see also Refs.~\cite{2023PhRvL.130u1401N,2024PhRvD.109l3008X} in the context of core-collapse supernovae). This enhancement reflects the fact that heavy-lepton neutrinos produced through flavor conversion from electron neutrinos can escape from the torus more efficiently because the diffusion timescale of heavy-lepton neutrinos is shorter than that of electron neutrinos. The same tendency can also be seen in the luminosities of individual neutrino species, shown in the middle panels of Fig.~\ref{fig:nu}, where the luminosity of heavy-lepton neutrinos is significantly increased in the presence of FFC (see also Refs.~\cite{Fernandez:2022yyv,Just:2022flt,Lund:2025jjo}).

The average energy of emitted heavy-lepton neutrinos becomes significantly lower when FFC is taken into account~\cite{Just:2022flt}, as shown in the bottom-right panel of Fig.~\ref{fig:nu}. This indicates that the heavy-lepton neutrino luminosity is dominated by neutrinos converted from electron neutrinos, whose energies at the time of emission are relatively low. In contrast, the average energy of electron neutrinos in the model with FFC is slightly increased at early times ($t\lesssim 0.1\,{\rm s}$), as shown in the bottom-left panel of Fig.~\ref{fig:nu}. At later times, the average energy of electron neutrinos gradually approaches values similar to those in the model without FFC. This behavior may reflect the presence of a fraction of electron neutrinos converted from heavy-lepton neutrinos during the early phase, whereas such a contribution becomes negligible after $t=0.1\,{\rm s}$.

As time evolves, the discrepancy in neutrino luminosities between the models with and without FFC feedback becomes smaller and nearly disappears after $t=0.5\,{\rm s}$. Thereafter, the neutrino luminosities follow nearly identical curves. The same tendency is seen in the evolution of the average neutrino energy. This reflects the shrinking of the region where FFC is activated, as shown in Fig.~\ref{fig:etaprof}.

Despite the enhancement of the total neutrino luminosity, the total neutrino pair-annihilation rate is suppressed by up to a factor of $\approx 2$ in the model with FFC, as shown in the top-right panel of Fig.~\ref{fig:nu}. This is because the pair-annihilation cross section for heavy-lepton neutrinos is smaller than that for electron neutrinos due to the lack of charged-current reactions. As a result, the effective efficiency of neutrino pair annihilation is reduced by the conversion of electron neutrinos into heavy-lepton neutrinos.

\subsection{Matter Properties}\label{sec:mat}

\begin{figure*}[t]
 	 \includegraphics[width=0.47\linewidth]{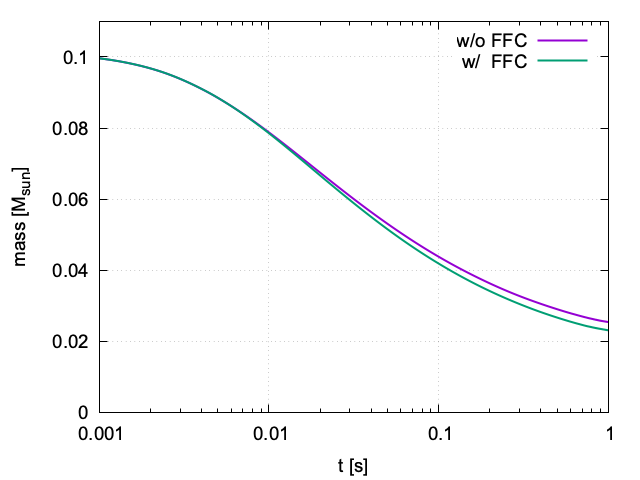}
 	 \includegraphics[width=0.47\linewidth]{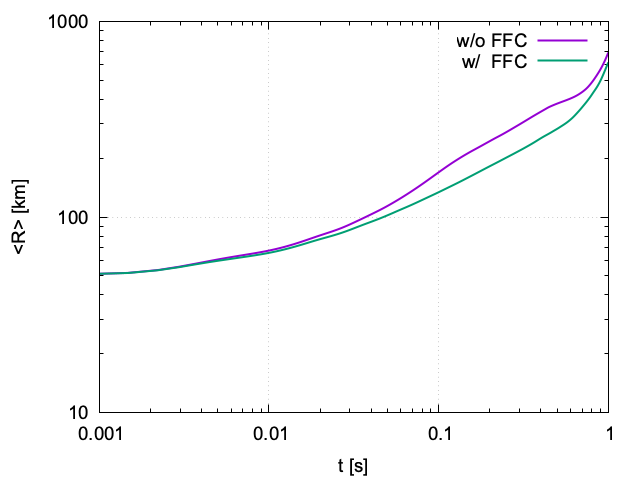}\\
 	 \includegraphics[width=0.47\linewidth]{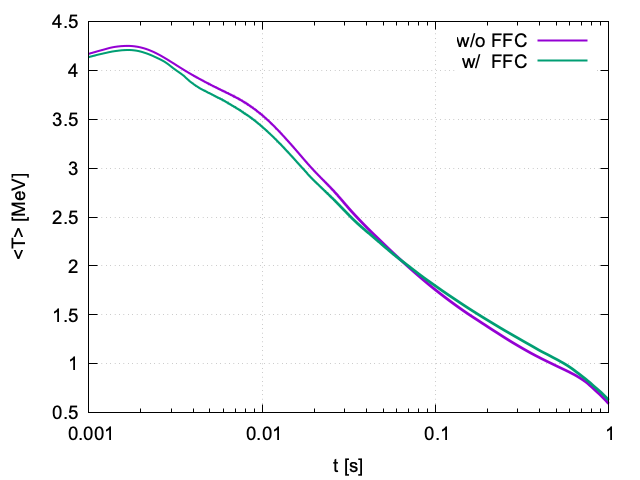}
 	 \includegraphics[width=0.47\linewidth]{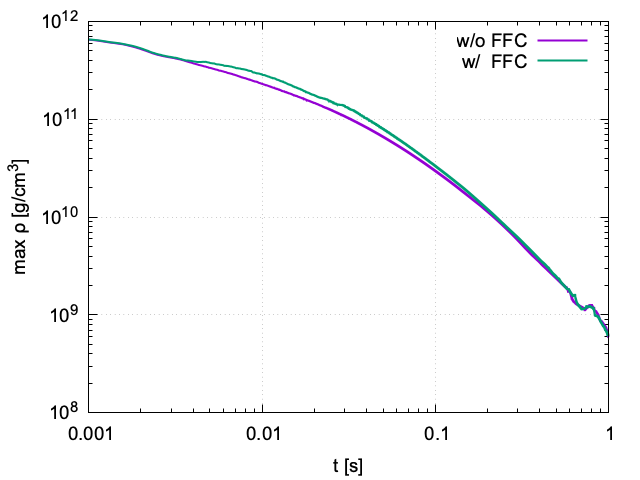}\\
 	 \includegraphics[width=0.47\linewidth]{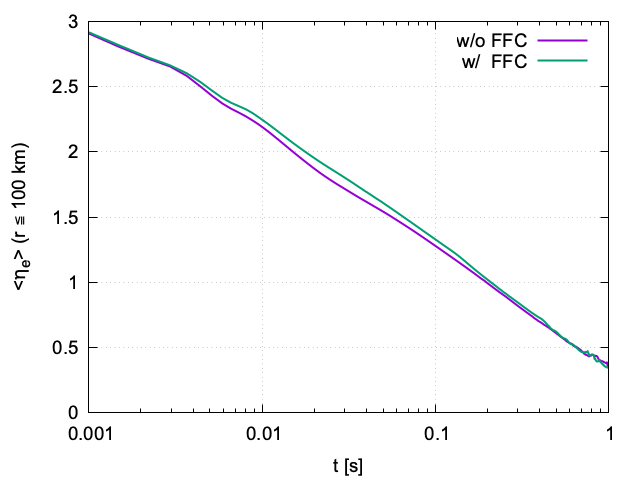}
 	 \includegraphics[width=0.47\linewidth]{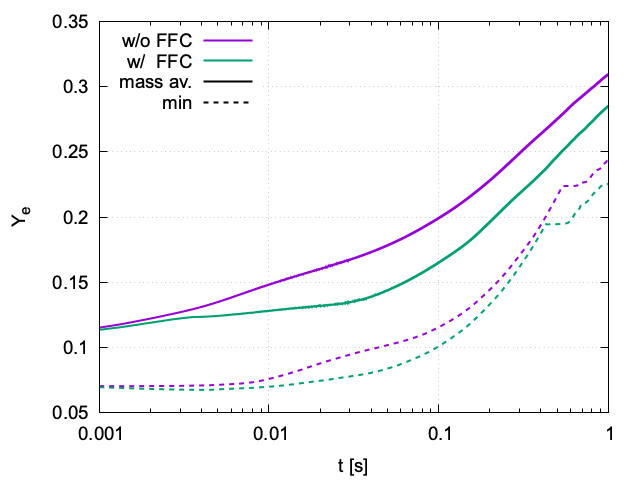}
 	 \caption{Time evolution of various quantities defined for the matter outside the event horizon: (Top left) total mass; (Top right) mass-averaged cylindrical radius; (Middle left) mass-averaged temperature; (Middle right) maximum baryon mass density; (Bottom left) mass-averaged electron degeneracy parameter for $r\leq 100\,{\rm km}$; (Bottom right) mass-averaged (solid curves) and minimum value (dashed curves) of electron fraction.}
	 \label{fig:torus}
\end{figure*}

To examine the evolution of the matter properties more quantitatively, Fig.~\ref{fig:torus} shows several key quantities defined for the matter outside the event horizon. The overall evolution is consistent with the models with similar setups in previous studies~\citep{Fujibayashi:2020qda,Fujibayashi:2020jfr,Just:2022flt,Kawaguchi:2024naa}. In the following, we focus on the differences in these key quantities between the models with and without FFC. Overall, the enhanced cooling and suppressed absorption effects caused by FFC are the keys to the modification of the matter profile.

The mass accretion rate onto the BH is slightly higher in the model with FFC, as shown in the top-left panel of Fig.~\ref{fig:torus}. This trend, which is also seen in the results of Ref.~\cite{Just:2022flt}, stems from the more compact torus of the model with FFC: the torus expands more slowly in the model with FFC than in the model without FFC (the top-right panel of Fig.~\ref{fig:torus}). This slower expansion is consistent with the reduced thermal pressure resulting from enhanced cooling, which suppresses viscous angular momentum transport by reducing the sound speed. At the same time, the more compact torus leads to a shorter accretion timescale, $\tau_{\rm vis}\sim R^2/(h\nu_{\rm vis})$, given its strong dependence on the torus radial extent ($R$), thereby enhancing mass accretion onto the BH.

\begin{figure*}
 	 \includegraphics[width=0.32\linewidth]{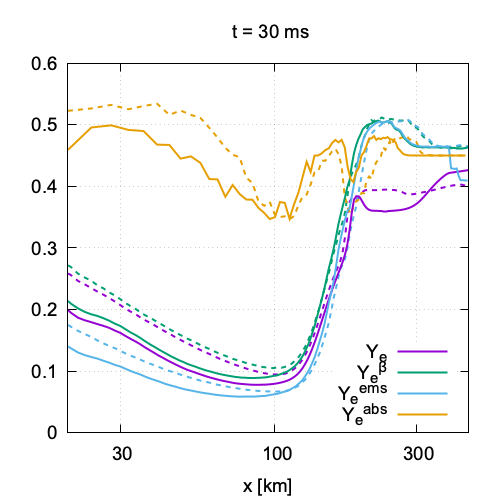}
 	 \includegraphics[width=0.32\linewidth]{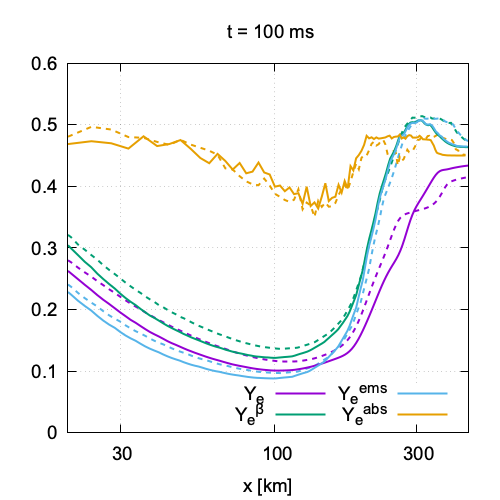}
 	 \includegraphics[width=0.32\linewidth]{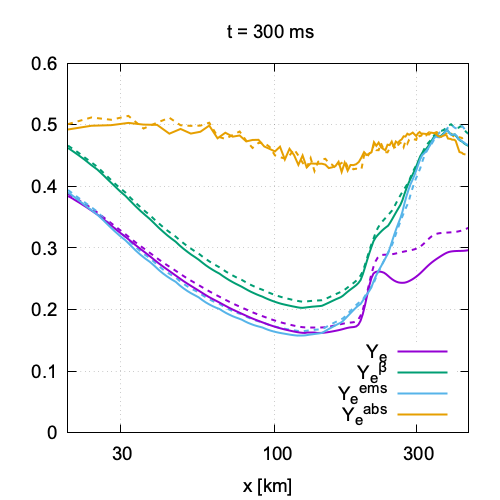}
 	 \caption{$Y_e$ profile along the equatorial plane at $t=30$ (Left), $100$ (Middle), and $300\,{\rm ms}$ (Right) as well as the various equilibrium values defined in Ref.~\cite{Just:2021cls}. The profiles are shown together with the equilibrium values defined in Ref.~\cite{Just:2021cls}: $Y_e^{\beta}$, corresponding to $\beta$ equilibrium at fixed baryon mass density, temperature, and total lepton number fraction; $Y_e^{\rm ems}$, corresponding to emission equilibrium in the optically thin limit at fixed baryon mass density and temperature; and $Y_e^{\rm abs}$, corresponding to absorption equilibrium with fixed neutrino fields. The solid and dashed curves denote the results for the models with and without FFC, respectively.}
	 \label{fig:yecomp}
\end{figure*}

The mass-averaged temperature is lower in the model with FFC than in the model without FFC during the early phase ($t\lesssim 0.1\,{\rm s}$), as seen in the middle-left panel of Fig.~\ref{fig:torus}. This is likely due to the more efficient neutrino cooling in the FFC case. At later times, this trend reverses, with the model with FFC showing higher temperatures. This inversion stems from the slower expansion of the torus, which retains the thermal energy for a longer period. A similar behavior has been found in the results of Ref.~\cite{Just:2022flt}. The maximum density is slightly higher in the model with FFC (the middle-right panel of Fig.~\ref{fig:torus}), owing to the reduced pressure induced by enhanced neutrino cooling and the slower expansion of the torus. Together with the lower temperature, this leads to a slight increase in the mass-averaged electron degeneracy ($\eta_e$) in the region where weak equilibrium is approximately achieved ($r\lesssim 100\,{\rm km}$; see also Fig.~\ref{fig:yecomp}) in the model with FFC (the bottom-left panel of Fig.~\ref{fig:torus}).

The difference between the models with and without FFC is clearly seen in the evolution of the mass-averaged electron fraction. The mass-averaged electron fraction, $Y_e$, is lower by $0.025$--$0.035$ in the model with FFC than in the model without FFC (bottom-right panel of Fig.~\ref{fig:torus})~\cite{Li:2021vqj,Just:2022flt}. The difference reaches its maximum value of $0.035$ at $t\approx 50\,{\rm ms}$, which approximately coincides with the period during which the difference in the total neutrino luminosity remains significant, suggesting that the effect of FFC on the dynamics is strongest during this phase. Thereafter, the difference gradually decreases, reaching $0.025$ at $t=1\,{\rm s}$. This reduction in the $Y_e$ discrepancy at later times stems from the weakening effect of FFC, as the two models gradually approach similar evolutionary states (see Fig.~\ref{fig:yecomp}).

The reduction in the mass-averaged $Y_e$ values likely reflects the differences in the equilibrium values of $Y_e$ between the models with and without FFC, as discussed in Refs.~\cite{Just:2022flt,Lund:2025jjo}. Figure~\ref{fig:yecomp} shows the $Y_e$ profiles along the equatorial plane at $t=30$, $100$, and $300\,{\rm ms}$, together with various equilibrium values defined in Ref.~\cite{Just:2021cls} (see also Ref.~\cite{Just:2021cls} for their definitions). 
$Y_e^{\beta}$ corresponds to the equilibrium value of $Y_e$ in the optically thick limit, at fixed baryon mass density, temperature, and total lepton number. It is determined by the condition
\begin{align}
    \left.
    \left(\eta_e+\eta_p-\eta_n-\eta_{\nu_e}\right)
    \right|_{\rho,T,Y_l}=0,
\end{align}
where $\eta_p$, $\eta_n$, and $\eta_{\nu_e}$ denote the degeneracy parameters of protons, neutrons, and electron neutrinos, respectively, and $Y_l=Y_e^{\beta}+Y_{\nu_e}-Y_{{\bar \nu}_e}$ is the fixed total lepton number fraction, with $Y_{\nu_e}$ and $Y_{{\bar \nu}_e}$ being the number fractions of $\nu_e$ and ${\bar \nu}_e$, respectively. $Y_e^{\rm ems}$ corresponds to the value at emission equilibrium in the optically thin limit, at fixed baryon mass density and temperature. It is determined by
\begin{align}
    \left.
    \left(\Lambda_{\nu_e}-\Lambda_{{\bar \nu}_e}\right)
    \right|_{\rho,T,Y_e^{\rm ems}}=0,
\end{align}
where $\Lambda_{\nu_e}$ and $\Lambda_{{\bar \nu}_e}$ denote the number emissivities of $\nu_e$ and ${\bar \nu}_e$, respectively. $Y_e^{\rm abs}$ corresponds to the value at absorption equilibrium, with the baryon mass density, temperature, and neutrino fields held fixed, and is determined by
\begin{align}
    \left.
    \int \omega^2 d\omega d\Omega  \left(\alpha_\omega^{ \nu_e}f_{\nu_e}-\alpha_\omega^{{\bar \nu}_e}f_{{\bar \nu}_e}\right)
    \right|_{\rho,T,Y_e^{\rm abs}}=0,
\end{align}
where $\alpha_\omega^{\nu_e}$ and $\alpha_\omega^{{\bar \nu}_e}$ denote the charged-current absorption rates of $\nu_e$ and ${\bar \nu}_e$, respectively.

For $x<100\,{\rm km}$, the matter is sufficiently dense and hot to reach weak-interaction equilibrium. As the matter expands outward due to angular momentum transport, its baryon mass density and temperature decrease. As a result, the $Y_e$ value of matter expanding beyond a radius of approximately $200\,{\rm km}$ freezes out. Hence, the $Y_e$ values are primarily determined by the conditions in the inner part of the torus ($x<100\,{\rm km}$).\footnote{Note that, at $t\leq 100\,{\rm ms}$, the $Y_e$ profiles at $x\geq 200\,{\rm km}$ still reflect the initial conditions. Nevertheless, as shown by the radial profiles of the torus matter in the top-left panel of Fig.~\ref{fig:torus}, most of the torus matter has not yet expanded into this region, and the amount of matter there is therefore small.} Focusing on this inner part of the torus, the $Y_e$ values at early times are close to the values at $\beta$-equilibrium ($Y_e^{\beta}$) owing to the moderately large optical depth ($\gtrsim 1$). As time progresses, the optical depth decreases, and the $Y_e$ values approach those at emission equilibrium ($Y_e^{\rm ems}$), approximately reaching these values by $t=300\,{\rm ms}$. 

Both equilibrium values, $Y_e^{\beta}$ and $Y_e^{\rm ems}$, are lower in the model with FFC than in the model without FFC, reflecting the higher electron degeneracy in the former (see the bottom-left panel of Fig.~\ref{fig:torus}). The reduction in the electron neutrino population by FFC also prevents $Y_e$ from increasing toward the absorption-equilibrium value, $Y_e^{\rm abs}$, which is typically high ($\approx$ 0.4--0.5). As a result, the actual $Y_e$ values are lower in the model with FFC. These results are broadly consistent with those reported in Ref.~\cite{Just:2022flt}.

The discrepancy in the equilibrium $Y_e$ values between the two models becomes smaller as time progresses and nearly disappears by $t=300\,{\rm ms}$. This reflects the fact that the discrepancy in the electron degeneracy parameter between the two models also nearly vanishes by this time. Thereafter, $Y_e$ in the inner part of the torus tends to evolve toward the same thermal equilibrium in both models. This explains the decrease in the $Y_e$ discrepancy at later times, as seen in the bottom-right panel of Fig.~\ref{fig:torus}.

\subsection{Ejecta Properties}

\begin{figure*}
 	 \includegraphics[width=0.48\linewidth]{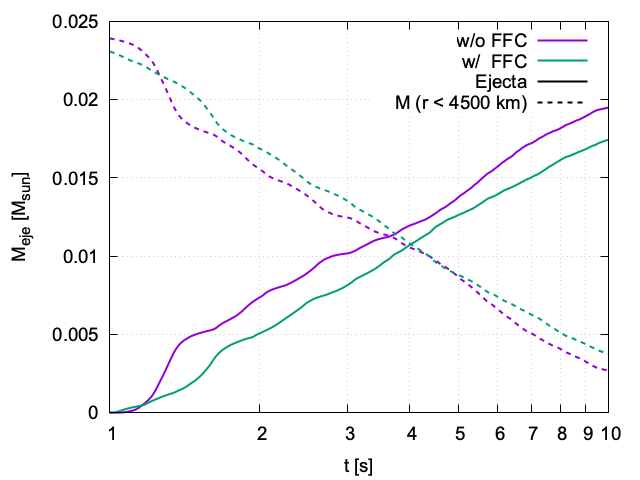}
 	 \includegraphics[width=0.48\linewidth]{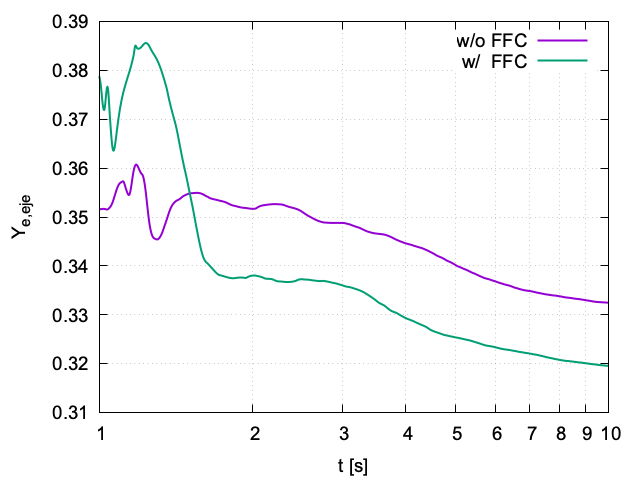}\\
 	 \includegraphics[width=0.48\linewidth]{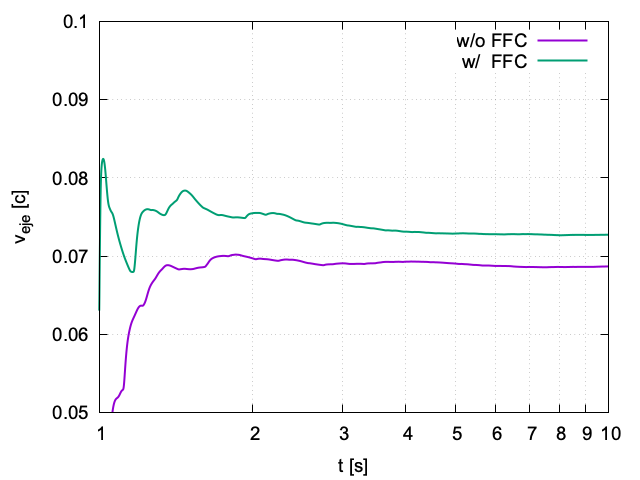}
      \includegraphics[width=0.48\linewidth]{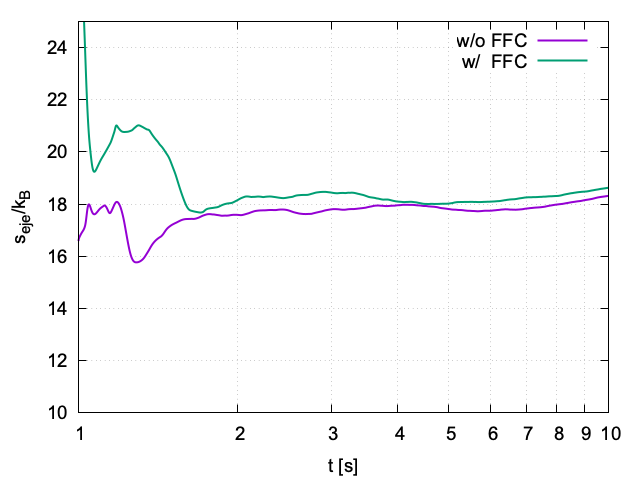}
 	 \caption{Ejecta key quantities as functions of time: (Top left) ejecta mass, $M_{\rm eje}$, as well as the mass remaining in $r<4500\,{\rm km}$ (Top right) mass-averaged ejecta electron fraction, $Y_{e,{\rm eje}}$, (Bottom left) mass-averaged ejecta asymptotic velocity, $v_{\rm eje}$, (Bottom right) mass-averaged ejecta entropy per baryon $s_{\rm eje}$. Note that the values are evaluated at the time at which the matter reaches $r=r_{\rm ext}=4500\,{\rm km}$.}
	 \label{fig:ejecta}
\end{figure*}
The top-left panel in Fig.~\ref{fig:ejecta} shows the time evolution of the ejecta mass. The ejecta masses reach approximately $20\%$ of the initial torus mass in both models, which is consistent with previous studies. They have not yet saturated even at $t=10\,{\rm s}$, but the masses remaining inside the ejecta extraction radius ($=4500\,{\rm km}$) are less than $4\times 10^{-3}\,M_\odot$, indicating that the final ejecta masses will not exceed $0.023\,M_\odot$, suggesting that further ejecta formation is unlikely to significantly affect the following discussion. The onset of ejecta formation is slightly delayed, and the ejecta mass is smaller by approximately $10\%$ in the model with FFC. This trend was also found in Ref.~\cite{Just:2022flt}. It may be due to the fact that ejecta launching is activated after viscous heating overcomes neutrino cooling, which is more efficient in the model with FFC.

The top-right panel in Fig.~\ref{fig:ejecta} shows the mass-averaged ejecta $Y_e$. Both models, with and without FFC, produce ejecta with a mass-averaged $Y_e$ of approximately $0.3$\footnote{The slightly higher $Y_e$ in the model with FFC at $t\sim1$--$2\,{\rm s}$ is likely associated with transient effects related to the initial atmospheric and matter profiles. Since the ejecta mass is still very small at this stage, this temporary difference has only a minor impact on the overall results.}, which is again broadly consistent with previous studies~\citep{Fujibayashi:2020qda,Fujibayashi:2020jfr,Just:2022flt,Kawaguchi:2024naa}. A closer comparison shows that the model with FFC has a lower ejecta $Y_e$ by approximately $0.013$ at $t=10\,{\rm s}$. This primarily reflects the fact that the mass-averaged $Y_e$ of the torus is lower in the model with FFC. The difference in the ejecta $Y_e$ between the models with and without FFC is somewhat smaller than the difference in the mass-averaged $Y_e$ of the entire matter at $t=1\,{\rm s}$ ($\approx 0.025$), shown in Fig.~\ref{fig:torus}. This trend, which was also found in the literature~\citep{Just:2022flt}, stems from the fact that weak interactions continue to operate after FFC becomes inactive, allowing the matter to evolve toward similar thermodynamic states (see Sec.~\ref{sec:mat}).

\begin{figure*}
 	 \includegraphics[width=0.32\linewidth]{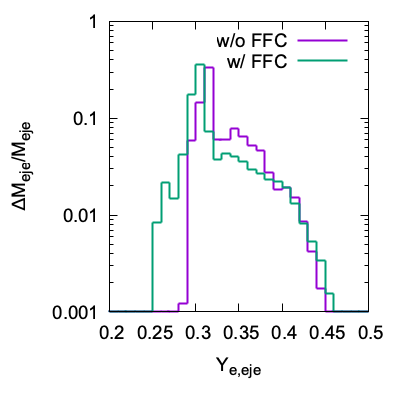}
 	 \includegraphics[width=0.32\linewidth]{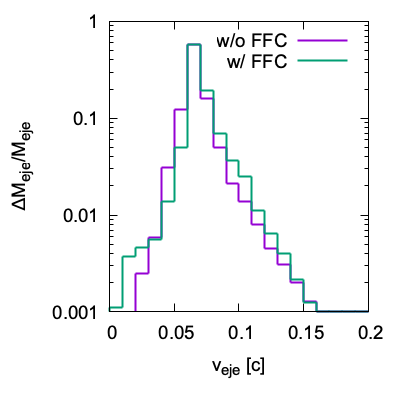}
 	 \includegraphics[width=0.32\linewidth]{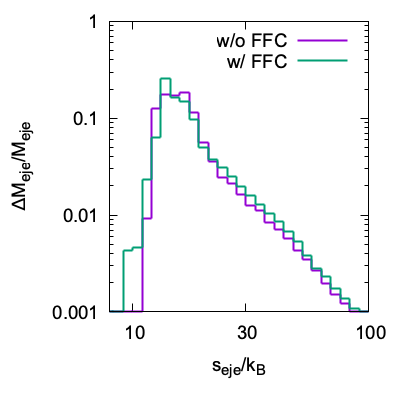}
 	 \caption{Fractional ejecta mass histograms as functions of ejecta electron fraction (Left), ejecta asymptotic velocity (Middle), and entropy per baryon (Right) at $t=10\,{\rm s}$. Note that the values are evaluated at the time at which the matter reaches $r=r_{\rm ext}=4500\,{\rm km}$.}
	 \label{fig:ejedist}
\end{figure*}

The bottom-left panel in Fig.~\ref{fig:ejecta} shows the mass-averaged asymptotic velocity of the ejecta. The values in both models become approximately constant after the ejecta mass reaches $0.015\,M_\odot$. The model with FFC shows a slightly larger value (by $\approx0.004\,c$) than the model without FFC at the end of the simulations. This may be partly due to the fact that FFC enhances neutrino cooling and reduces neutrino absorption, which suppresses the ejection of low-velocity material and consequently increases the average ejecta velocity~\citep{Fernandez:2022yyv} (see also Fig.~\ref{fig:ejedist}). However, this difference is also consistent with the difference in the nuclear binding energy of the ejecta matter: the ejecta matter in the FFC case has a lower mass-averaged $Y_e$ and hence a slightly smaller nuclear binding energy, which leads to a larger asymptotic kinetic energy estimated using Eq.~\eqref{eq:def-ejeke}. Therefore, we consider the ejecta asymptotic velocities to be consistent between the models with and without FFC within the uncertainty of the asymptotic velocity estimates (see also Sec.~\ref{sec:diag}).

The bottom-right panel in Fig.~\ref{fig:ejecta} shows the mass-averaged ejecta entropy per baryon. Both models show approximately the same value, $\approx 18$--$19\,k_{\rm B}$, which is broadly consistent with those obtained in similar models in previous studies~\citep{Fujibayashi:2020jfr,Just:2014fka}. The difference between the models with and without FFC is not physically significant, while the model with FFC shows a slightly but systematically larger value.

Figure~\ref{fig:ejedist} shows the fractional ejecta mass distributions as functions of the ejecta electron fraction, $Y_{e,{\rm eje}}$, the ejecta asymptotic velocity, $v_{\rm eje}$, and the entropy per baryon, $s_{\rm eje}$, at $t=10\,{\rm s}$. The overall properties and shapes of the $Y_{e,{\rm eje}}$, $v_{\rm eje}$, and $s_{\rm eje}$ distributions are broadly consistent with those obtained in similar models in previous studies~\citep{Just:2014fka,Fujibayashi:2020qda,Fujibayashi:2020jfr}. Note that, in the present work, these quantities are evaluated when the ejecta matter reaches $r=r_{\rm ext}=4500\,{\rm km}$, whereas the previous studies show distributions evaluated when the temperature reaches $5\,{\rm GK}$. Therefore, comparisons with previous studies should be regarded as semi-quantitative.

Both models, with and without FFC, show $Y_{e,{\rm eje}}$ distributions that peak at approximately $0.3$ and span the range from $0.25$ to $0.45$. With FFC feedback, the peak of the $Y_{e,{\rm eje}}$ distribution is shifted toward a lower value by approximately $0.01$. The ejecta mass with $Y_{e,{\rm eje}}\leq 0.3$ increases from $0.1\%$ in the model without FFC feedback to $9\%$ in the model with FFC feedback, while the ejecta mass with $Y_{e,{\rm eje}}=0.32$--$0.38$ decreases by a factor of approximately $2$. The $v_{\rm eje}$ and $s_{\rm eje}$ distributions are nearly identical between the models with and without FFC, indicating that the effects of FFC on the ejecta properties are predominantly reflected in the difference in the ejecta electron fraction. In neither model is an appreciable amount of ejecta with $Y_{e,{\rm eje}}<0.25$ found. This suggests that neither model produces significant amounts of heavy $r$-process elements in the ejecta~\citep{Lippuner:2015gwa}.

\section{Discussion}\label{sec:dis}
\subsection{Comparison to previous studies}

In our simulations, FFC primarily affects the early evolution of the BH-torus system, leading to enhanced neutrino cooling and a reduction in the electron fraction of the torus. However, as the regions susceptible to FFC shrink with time, the differences in the thermodynamic states of the models with and without FFC gradually diminish. Consequently, the impact on the final ejecta properties is relatively modest. The resulting change in the ejecta $Y_e$ is broadly consistent with that reported by Ref.~\cite{Lund:2025jjo}, who investigated the dynamical evolution of similar systems incorporating the effects of FFC using a combination of the MC method and a BGK model, as in the present work. It is also consistent with previous studies that incorporated FFC into M1 or leakage schemes using various prescriptions~\citep{Li:2021vqj,Just:2022flt,Fernandez:2022yyv}. These agreements may suggest that the effects of FFC in BH-torus systems with setups similar to ours are reasonably estimated, at least at the level of the BGK model or other approximate prescriptions based on order-of-magnitude estimates.

The final properties of the ejecta can depend on the BH-torus setup and the assumed physics. For example, BH-torus MHD simulations with similar setups~\citep{Li:2021vqj}, as well as recent numerical-relativity simulations that consistently follow the long-term evolution of MHD systems~\citep{Kiuchi:2026thl}, suggest that the peak of the post-merger ejecta $Y_e$ can be lower by approximately $0.05$--$0.1$ than that obtained with a viscous-fluid approximation. This suggests that ejecta acceleration by the Lorentz force, which is not included in the viscous-fluid approximation, can play an important role in determining the ejecta properties. Compared with these effects and their associated uncertainties, the impact of FFC on the ejecta $Y_e$ is likely to be relatively minor in the present setup. However, the nature and magnitude of FFC itself can also depend on the BH-torus setup and the assumed physics. Indeed, the MHD simulations by Ref.~\cite{Just:2022flt} show a more pronounced difference between the models with and without FFC, although the authors note that their results are not conclusive because the evolution was followed only up to $0.5\,{\rm s}$. Furthermore, the production of heavy $r$-process elements is sensitive to $Y_e$ around $0.25$~\citep{Lippuner:2015gwa}. Therefore, if MHD effects bring the typical ejecta $Y_e$ close to this value, the impact of FFC on $Y_e$ may become important for nucleosynthesis. In this regard, incorporating such MHD effects will ultimately be essential for assessing the importance of FFC, particularly from the perspective of nucleosynthesis.

Reference~\cite{Just:2022flt} reports that the effects of FFC depend only weakly on the torus mass. They attribute this to the fact that, in a higher-mass torus, flavor instabilities develop farther away from the high-density region than in a lower-mass torus, resulting in a smaller overall amount of neutrino flavor conversion. A similar trend is partly reflected in our results: the impact of FFC on $Y_e$ does not necessarily peak at the earliest stage ($t<10\,{\rm ms}$), but instead becomes largest at around $t\sim30\,{\rm ms}$, when the torus mass has been substantially reduced by accretion. However, in Ref.~\cite{Just:2022flt}, the regions where FFC is activated in the dynamical simulations are identified using a simplified criterion based on the neutrino flux factor, motivated by a separate analysis of the angular moments of the neutrino distributions. A systematic investigation of the dependence of FFC on the BH-torus setup, in which regions susceptible to FFC are directly identified from the angular distributions in neutrino momentum space throughout the evolution, is therefore important for further testing this interpretation.

Interestingly, Reference~\cite{Fernandez:2022yyv} showed that, for a sufficiently long-lived remnant massive NS ($t\geq0.1\,{\rm s}$), FFC can lead to an increase in $Y_e$, rather than a decrease. This contrasting behavior highlights the importance of the central remnant and its neutrino radiation field in determining the impact of FFC. However, their study also employs a simplified parametric prescription for FFC, and further investigations based on the neutrino distribution functions will be necessary to clarify its effects.

Reference~\citep{Lund:2025jjo} presented a study closely related to ours, incorporating angle-dependent FFC into three-dimensional GRMHD simulations with MC neutrino transport using a BGK model. The main differences between their simulations and ours are as follows. First, Reference~\cite{Lund:2025jjo} performed three-dimensional GRMHD simulations, whereas our simulations are based on two-dimensional GR viscous HD. Second, their simulations followed the evolution only up to $\sim0.1\,{\rm s}$, when ejecta formation had not yet saturated. In contrast, our simulations were evolved up to $t=10\,{\rm s}$, including the subsequent evolution with a simplified cooling scheme, allowing us to follow most of the ejecta formation. Third, Reference~\cite{Lund:2025jjo} identified ELN--XLN crossings using one-dimensional angular distributions obtained by integrating the two-dimensional angular distributions in momentum space along one of the two angular directions. In our simulations, in contrast, we reconstruct the full two-dimensional angular distributions in momentum space and use them to identify ELN--XLN crossings. Finally, we introduce a prescription that approximately conserves the total ELN--XLN and explicitly demonstrate that violations of this conservation are kept small.

As mentioned above, the difference between MHD and viscous-fluid simulations highlighted in the first point can lead to differences in the final ejecta $Y_e$. Indeed, the ejecta $Y_e$ reported by Ref.~\cite{Lund:2025jjo} is mostly distributed between $0.15$ and $0.25$, which is approximately $0.1$ lower than that in our simulations. However, as noted in the second point, their simulations follow only the early stage of ejecta formation, when the ejecta mass reaches approximately $10^{-3}\,M_\odot$. We also note that they impose an initially strong poloidal magnetic field in the torus, which can drive transient mass ejection that is largely determined by the assumed initial field configuration~\cite{Christie:2019lim,Lund:2023aqf}. Therefore, the impact of FFC on the final ejecta $Y_e$ is not yet conclusive. These differences make it difficult to provide a fair quantitative assessment of the effects of the different treatments of angular distributions used to identify ELN--XLN crossings and the prescription for conserving the total ELN--XLN (see Appendix~\ref{app:elnxlnconsv} for the impact of the ELN--XLN conservation prescription). On the other hand, the change in $Y_e$ caused by FFC itself is approximately $0.02$ in their simulations, which is consistent with our results. Similar results have also been reported in longer-term simulations that approximately incorporate FFC based on the M1 scheme~\citep{Li:2021vqj,Just:2022flt}. These results may suggest that FFC modifies the ejecta $Y_e$ by a few times $10^{-2}$ in BH-torus systems with similar setups, although long-term MHD simulations that consistently account for FFC based on the angular distributions in neutrino momentum space are ultimately needed to establish this quantitatively.

\subsection{Limitations of the Present Simulations}
In this work, we adopt a conservative threshold for identifying ELN--XLN crossings in order to avoid triggering FFC by artificial crossings caused by MC shot noise. In addition, the angular resolution of the momentum distributions is limited by the maximum spherical-harmonic mode ($l_{\rm max,0}$) and by the requirement to maintain a sufficiently high signal-to-noise ratio against MC shot noise. Both of these limitations tend to underestimate the occurrence of ELN--XLN crossings (see Appendix~\ref{app:naga}), suggesting that the effects of FFC may be underestimated in our simulations. Indeed, simulations with a larger number of MC packets show slightly larger differences in $Y_e$ and neutrino luminosities between the models with and without FFC (see Appendices~\ref{app:syserr} and~\ref{app:elnxlnconsv}), although the effects of the MC packet number and angular resolution on the results appear to be minor, with differences of $\lesssim 3\times 10^{-3}$ in $Y_e$ and $\lesssim 5\%$ in neutrino luminosities, within the range of numerical resolutions investigated in this study. Hence, the possibility of systematic errors associated with these resolution limitations should be kept in mind.

In our simulations, FFC is incorporated using operator splitting. Thus, neutrinos produced during each time step undergo the usual time evolution, and FFC is then applied at the end of that time step. In reality, however, FFC can also occur within a time step. This means that electron neutrinos produced during a time step can be converted into heavy-lepton neutrinos, which have lower opacities, before being absorbed within the same time step. Such neutrinos can therefore escape from the torus without being absorbed. This effect is not captured by the operator-splitting approach, and thus the enhancement of cooling due to FFC may be underestimated. However, at $t=30\,{\rm ms}$, when the effects of FFC are most pronounced, we estimate that the fraction of neutrinos produced within a time step that are absorbed during the same time step is approximately $10\%$ when averaged with emissivity weighting. This fraction becomes even smaller at later times. Therefore, for the model considered in this work, the effect of not resolving FFC within each time step is expected to be limited. Nevertheless, this effect may become more important in systems with more massive tori, where the emissivity and absorption timescales are shorter. Furthermore, Ref.~\cite{2025PhRvD.112d3015A} showed that using a time interval longer than the FFC growth timescale can lead to an incorrect asymptotic state of FFC. The authors nevertheless suggested that this stringent time-resolution requirement may be necessary primarily for capturing the initial onset of FFC, while the quasi-steady-state properties may be less sensitive to the time resolution. A consistent treatment of these effects requires sufficiently short time steps to resolve the relevant timescales, which remains a challenging subject for future work.

An important point to note in the present work is the approximate nature of the BGK model itself. The BGK model approximates the nonlinear flavor evolution described by the QKE as a relaxation toward an assumed asymptotic state over a characteristic timescale, rather than explicitly solving the underlying flavor dynamics. Reference~\cite{Nagakura:2023jfi} compared the BGK model with full QKE simulations in idealized one-dimensional test problems and demonstrated that the BGK model can reproduce the overall features of flavor conversion reasonably well, with the angularly averaged survival probabilities agreeing within approximately $20\%$. This provides a useful validation of the model, although non-negligible quantitative differences remain. Furthermore, the uncertainties and possible systematic errors associated with the BGK approximation have been explored only for a limited range of conditions, and their impact in multidimensional, inhomogeneous systems such as the BH-torus system considered here remains insufficiently quantified. In fact, the degree of flavor conversion estimated using the prescription of Ref.~\cite{Zaizen:2022cik} could be substantially underestimated. This possibility is supported by global quantum kinetic neutrino transport simulations, which indicate that flavor swaps may occur ubiquitously throughout the merger remnant (see Refs.~\cite{2023PhRvD.108j3014N,2024PhRvD.109h3031Z}).
However, the BGK prescription adopted in Ref.~\cite{Nagakura:2023jfi} is not applicable to such flavor swaps and therefore needs to be revised to account for them (Nagakura et al., in prep.). Therefore, the quantitative effects of FFC reported in this work should be interpreted with the uncertainties associated with the BGK approximation in mind.

\section{Summary}\label{sec:sum}

In this work, we have investigated the effects of FFC on the long-term evolution of a BH-torus system by performing axisymmetric GR neutrino-radiation viscous-HD simulations. We employ a four-species MC neutrino transport scheme and incorporate FFC using a BGK model. The full two-dimensional angular distributions of the neutrinos are reconstructed from the MC packets to identify ELN--XLN crossings. We also introduce a prescription to approximately conserve the total ELN--XLN during flavor conversion. With this prescription, the relative conservation error remains below $0.1\%$ up to $t=1\,{\rm s}$. After $t=1$\,s, we switch to a simplified cooling scheme and continue the simulations to $t=10\,{\rm s}$ to follow the late-time evolution of the ejecta.

We find that FFC occurs predominantly inside the torus during the early evolution ($t\lesssim300\,{\rm ms}$). Its feedback enhances the total neutrino luminosity, mainly through the more efficient escape of converted heavy-lepton neutrinos, while reducing the energy deposition by neutrino pair annihilation by up to a factor of 2. The enhanced cooling and reduced absorption of electron neutrinos lower the mass-averaged $Y_e$ in the torus by up to approximately $0.035$ compared with the model without FFC. As the evolution proceeds, the regions where FFC is activated become smaller, and the differences between the two models gradually diminish.

The impact of FFC on the ejecta is modest in the present setup. FFC slightly delays ejecta formation and reduces the total ejecta mass. At $t=10\,{\rm s}$, the mass-averaged ejecta $Y_e$ is lower by approximately $0.013$, and the peak of the ejecta $Y_e$ distribution is shifted downward by approximately $0.01$. By contrast, the distributions of the asymptotic velocity and entropy are nearly unchanged. Neither model produces a significant amount of ejecta with $Y_e\lesssim0.25$. Thus, for the BH-torus system considered here, the main long-term effect of FFC on the ejecta is a modest change in composition, with little impact on their bulk kinematic and thermodynamic properties.

Further studies are needed to assess the robustness of these results under different physical and numerical conditions. In particular, extending the present simulations to three-dimensional GRMHD would allow us to investigate how magnetic fields and the associated outflows affect the interplay between FFC and the long-term evolution of the system, although to carry out such a simulation, it is necessary to achieve very high spatial resolution in order to resolve various MHD instabilities whilst increasing the number of spatial dimensions. Improving the treatment of flavor conversion, including a better assessment of the uncertainties associated with the BGK approximation and the numerical resolution of the neutrino angular distributions, is also an important direction for future work.

\acknowledgments  KK thanks Ryuichiro Akaho, Francois Foucart, Oliver Just,  Kelsey Lund, and Daniel Siegel for the valuable discussions. This work benefited from discussions during the Yukawa Institute for Theoretical Physics (YITP) workshop YITP-T-25-02, “Multi-Messenger Astrophysics in the Dynamic Universe”. The authors thank the YITP at Kyoto University for hospitality during the workshop. Numerical computation was performed on the Sakura and Momiji clusters at Max Planck Computing and Data Facility. We are supported by Grant-in-Aid for Scientific Research (23K03468, 23H04900), the NINS International Research Exchange Support Program, and the HPCI System Research Project (Project ID: 250006,260058). 

\bibliographystyle{apsrev4-2}
\appendix

\section{Finite electron mass correction to pair-process rates}\label{app:masscrr-pair}

In this work, we employ an approximate kernel function derived in Ref.~\cite{Kawaguchi:2024naa} for neutrino pair processes. The original approximate kernel function in Ref.~\cite{Kawaguchi:2024naa} was calibrated under the assumption of large neutrino energies, neglecting the effect of the finite electron mass ($m_e$). This approximation is reasonable for estimating the energy deposition by neutrino pair annihilation because, during the early phase, the typical neutrino energy is much higher than the electron mass. At later times, when the typical neutrino energy becomes comparable to the electron mass, the energy deposition is nevertheless negligible compared with that due to proton and neutron captures. On the other hand, neglecting the finite electron mass in the neutrino pair creation rates due to electron-positron pair annihilation leads to an overestimate of the neutrino and antineutrino emission rates, particularly for heavy-lepton neutrinos, after the typical matter temperature drops to around $\sim 1\,{\rm MeV}$.

To approximately account for the finite electron mass effect in neutrino pair processes, we modify the effective emission ($j^0_{\rm pair}(\omega,T_{\rm gas})$) and absorption ($\alpha^{0,{\rm eff}}_{\rm pair}(\omega)$) rates for pair processes, in which the electron mass is neglected, using a correction factor ($f_{\rm crr}$) as
\begin{align}
    j^0_{\rm pair}(\omega,T_{\rm gas})&\rightarrow f_{\rm crr}(\omega,T_{\rm gas})j^0_{\rm pair}(\omega,T_{\rm gas}),\\
    \alpha^{0,{\rm eff}}_{\rm pair}(\omega)&\rightarrow f_{\rm crr}(\omega,T_{\rm rad,trg})\alpha^{0,{\rm eff}}_{\rm pair}(\omega),
\end{align}
where
\begin{align}
f_{\rm crr}(\omega,T)=
\left\{
\begin{tabular}{cc}
     $1-{\rm exp}\left[-\left(\displaystyle\frac{m_e^2 c^4}{2.5\omega T}\right)^{3/2}\right]$&${\rm for}~\nu_e,{\bar \nu}_e$\\
     $1-{\rm exp}\left[-\left(\displaystyle\frac{m_e^2 c^4}{1.25\omega T}\right)\right]$&${\rm for}~\nu_x,{\bar \nu}_x$
\end{tabular}
\right..
\label{eq:prcc}
\end{align}
Here, $\omega$ is the neutrino energy, $T_{\rm gas}$ is the matter temperature, and $T_{\rm rad,trg}$ is the radiation temperature of the target (anti-pair) neutrino species in thermal equilibrium, estimated from the averaged neutrino energy ($\left<\epsilon_{\nu,{\rm trg}}\right>$) and neutrino degeneracy parameter ($\eta_{\nu,{\rm trg}}$) in the hydrodynamics cell, namely,
\begin{align}
    T_{\rm rad,trg}=\left<\epsilon_{\nu,{\rm trg}}\right>\frac{F_2(\eta_{\nu,{\rm trg}})}{F_3(\eta_{\nu,{\rm trg}})}.
\end{align}
This treatment of the temperature dependence is motivated by the fact that neutrino pair annihilation should be determined solely by the properties of neutrinos and antineutrinos. Note that this prescription preserves the correct detailed balance, since $T_{\rm gas}=T_{\rm rad,trg}$ in thermal equilibrium. We have indeed confirmed this behavior by performing one-zone thermalization test problems (see Ref.~\cite{Kawaguchi:2024naa}).

\begin{figure}
 	 \includegraphics[width=\linewidth]{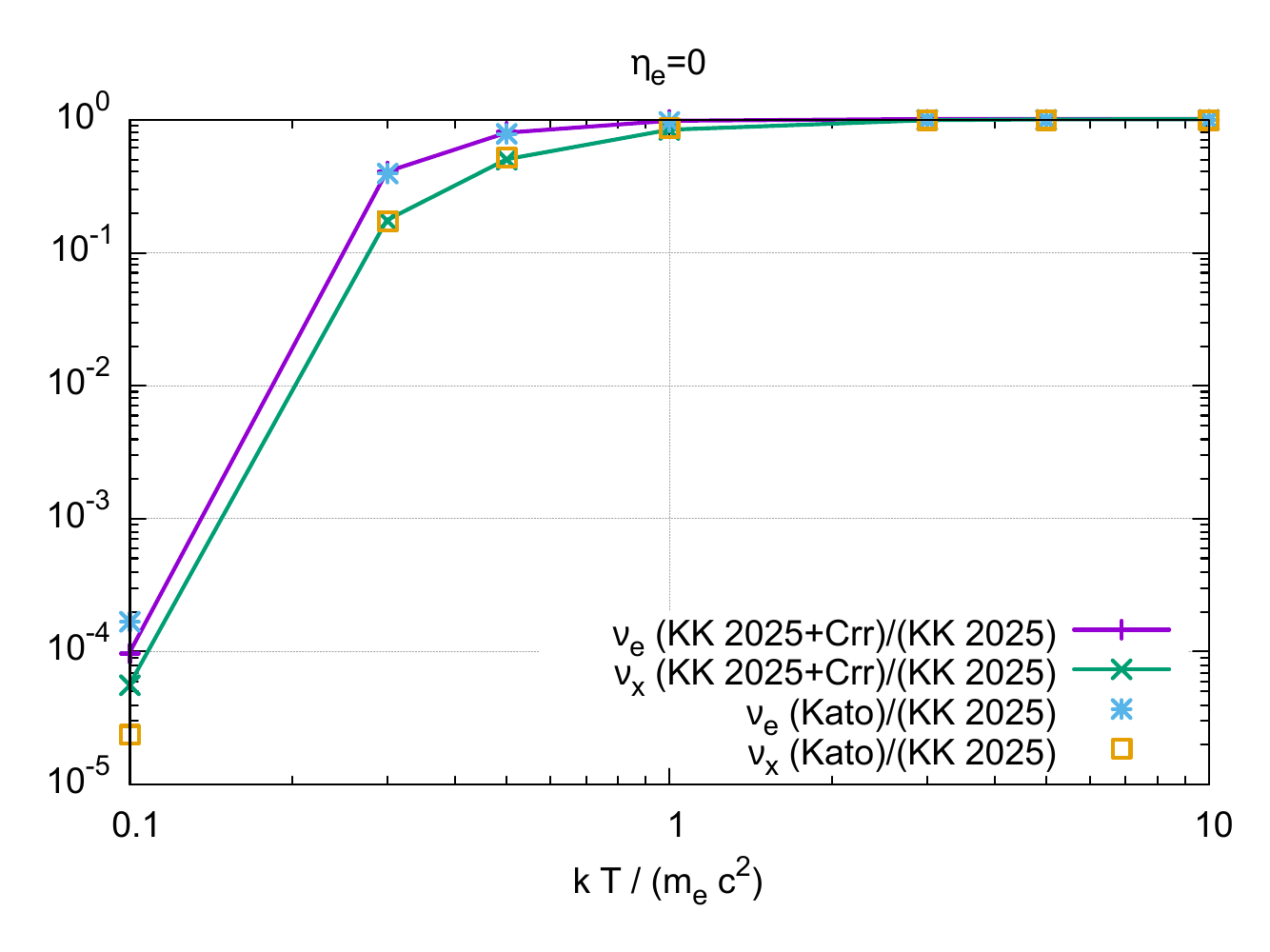}\\
 	 \includegraphics[width=\linewidth]{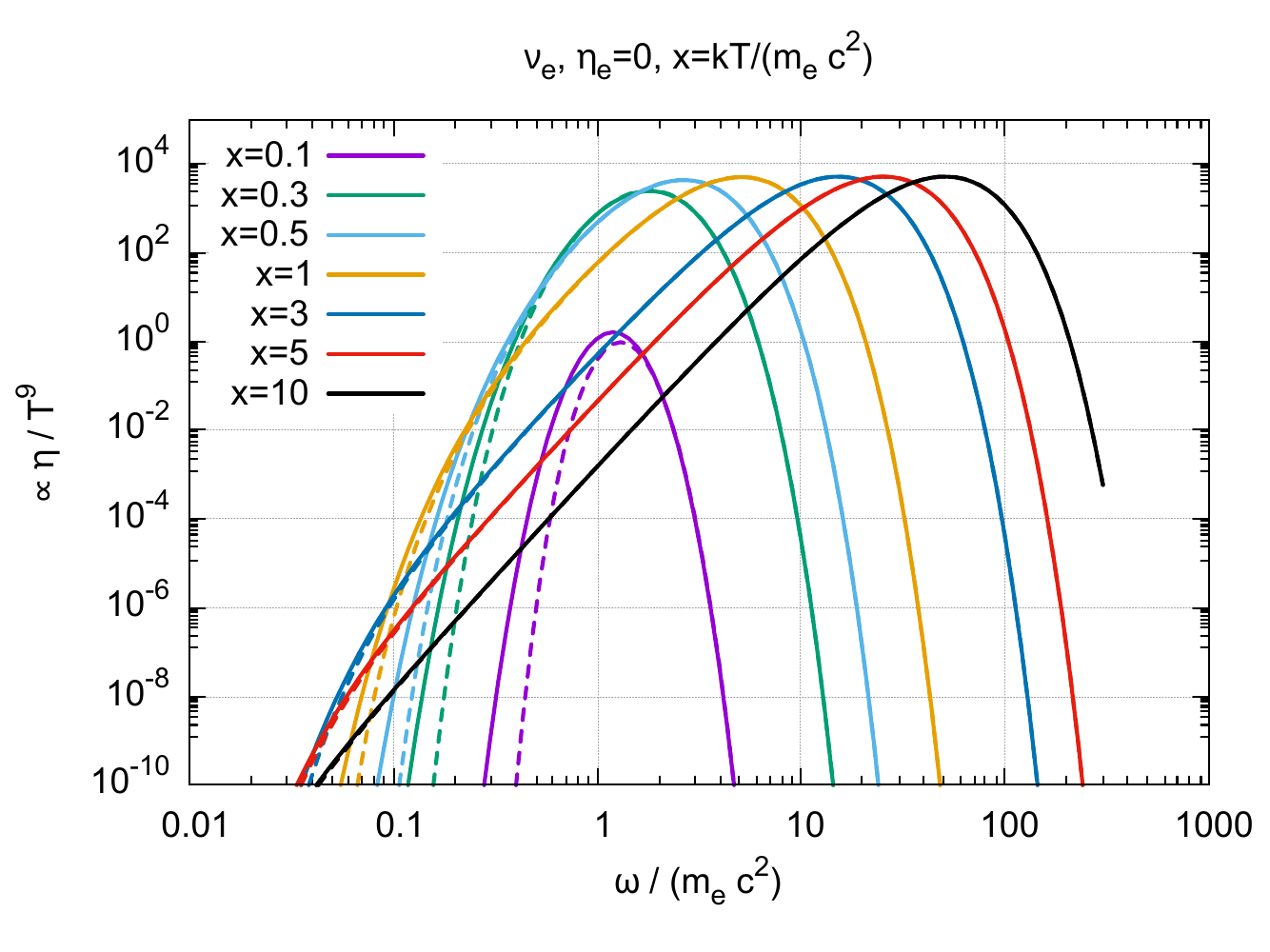}\\
 	 \includegraphics[width=\linewidth]{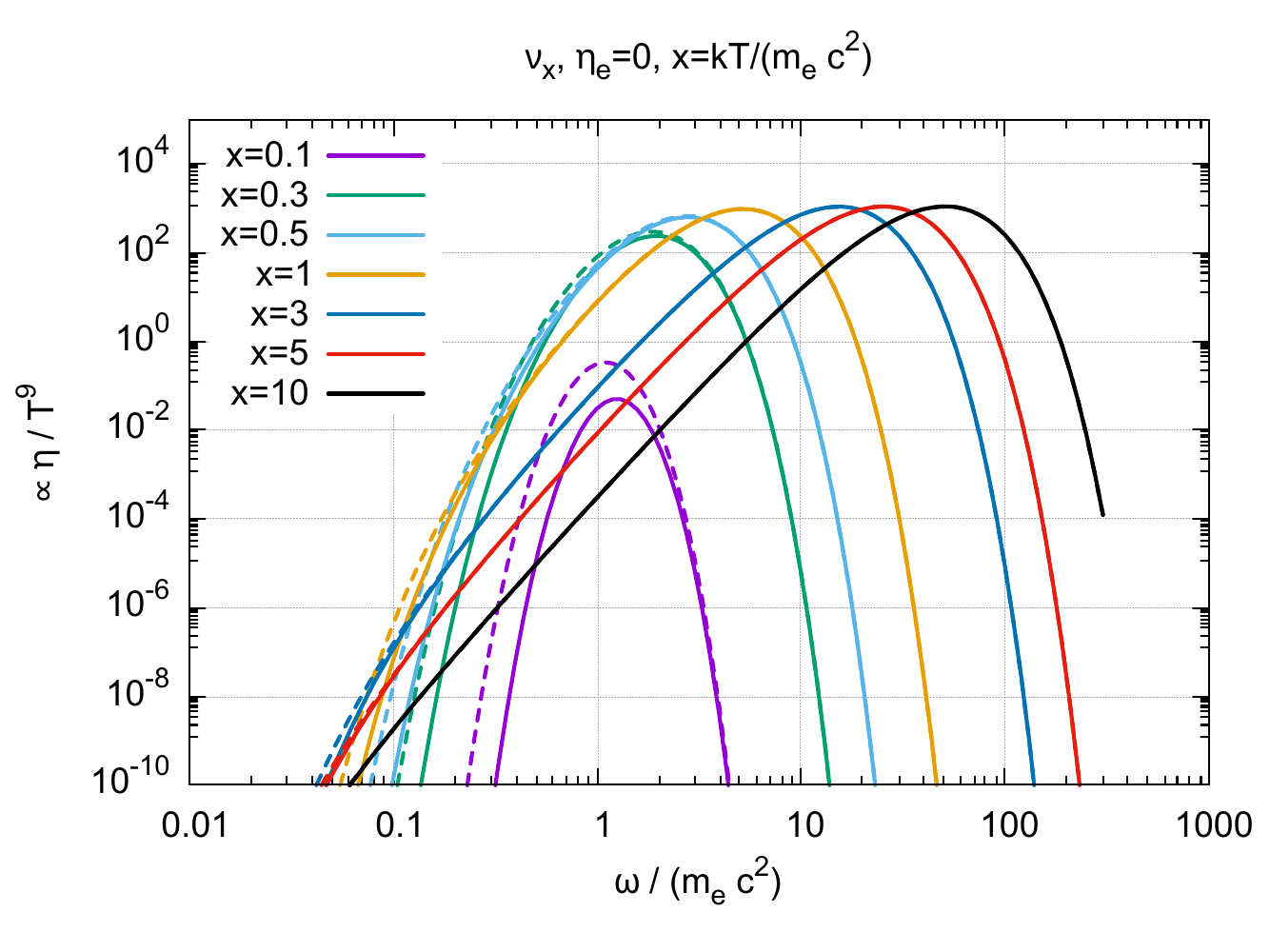}
 	 \caption{(Top) Comparison of the energy-integrated $\nu_e$ and $\nu_x$ emissivities for a vanishing electron degeneracy parameter, with and without the correction for the finite electron mass (Eq.~\eqref{eq:prcc}). The results obtained using the exact formula of Ref.~\cite{Kato:2015faa} are also shown for reference. (Middle) Comparison of the energy-dependent $\nu_e$ emissivity for a vanishing electron degeneracy parameter, normalized by $T^9$, with the correction for the finite electron mass (Eq.~\eqref{eq:prcc}). The results obtained using the exact formula of Ref.~\cite{Kato:2015faa} are also shown for reference (dashed curves). (Bottom) Same as the middle panel, but for $\nu_x$.}
	 \label{fig:pcrr}
\end{figure}

The correction factor is calibrated to approximately reproduce the emission rates for the case of $\eta_e=0$ and $\eta_\nu=0$. Figure~\ref{fig:pcrr} shows comparisons of the total and monochromatic emission rates for $\nu_e$ and $\nu_x$ between the exact expressions given in Ref.~\cite{Kato:2015faa} and our corrected model for various matter temperatures. Note that the emission rates for neutrinos and antineutrinos agree for $\eta_e=0$ and $\eta_\nu=0$. We find reasonable agreement between our corrected model and the exact expressions of Ref.~\cite{Kato:2015faa}, except when the temperature is much lower than the electron mass, in which case the emission rates are nevertheless strongly suppressed.

We note that, even with the present prescription, our model is not guaranteed to be accurate for nonzero values of $\eta_e$ and $\eta_\nu$, although our approximate kernel function was also calibrated to account for these dependencies in the limit where the finite electron mass is neglected~\citep{Kawaguchi:2024naa}. The mass-averaged temperature of the system remains above $0.5\,{\rm MeV}$ until $t=1\,{\rm s}$ (see Fig.~\ref{fig:torus}), and thereafter neutrino cooling becomes unimportant. Hence, we expect the finite electron mass effect on the pair processes to be minor in our simulations. Nevertheless, the rates may need to be updated to more realistic expressions in future work.

\section{Method details}\label{app:meth-detail}

In the MC method, the neutrino distribution functions are represented by a set of Dirac delta functions. Therefore, to evaluate $G_v$, we need to reconstruct a smooth function for $\displaystyle\frac{\partial n_{\nu_i}}{\partial \Omega}$. In this work, at the end of each evolution step, we reconstruct $\displaystyle\frac{\partial n_{\nu_i}}{\partial \Omega}$ by employing a spherical-harmonic expansion of the neutrino angular distribution function:
\begin{align}
    \frac{\partial n_{\nu_i}}{\partial \Omega}(\Omega)&= \sum_{l=0}^{\infty}\sum_{m=-l}^l a^{\nu_i}_{lm} Y_{lm}(\Omega)\nonumber\\
    &\approx \sum_{l=0}^{l_{\rm max}}\sum_{m=-l}^l f_l^{l_{\rm max}} g_m A^{\nu_i}_{lm} \Phi_{lm}(\Omega).
\end{align}
Here, $A^{\nu_i}_{lm}$, $\Phi_{lm}$, and $g_m$ are defined as
\begin{align}
    A^{\nu_i}_{lm}=\left\{
    \begin{tabular}{cc}
         ${\rm Re}(a^{\nu_i}_{l|m|})$&  $(m\geq0)$\\
         ${\rm Im}(a^{\nu_i}_{l|m|})$&  $(m<0)$
    \end{tabular}
    \right.,
\end{align}
\begin{align}
    \Phi_{lm}=\left\{
    \begin{tabular}{cc}
         ${\rm Re}(Y_{l|m|})$&  $(m\geq 0)$\\
         $-{\rm Im}(Y_{l|m|})$&  $(m<0)$
    \end{tabular}
    \right.,
\end{align}
and
\begin{align}
    g_{m}=\left\{
    \begin{tabular}{cc}
         $1$&  $(m=0)$\\
         $2$&  $(m\neq0)$
    \end{tabular}
    \right..
\end{align}

Here, $l_{\rm max}$ specifies the maximum value of $l$ included in the reconstruction. The factors $f_l^{l_{\rm max}}$ are filter weights introduced to ensure the positivity and approximate monotonicity of the reconstructed distribution function. We employ an $l_{\rm max}$-th order Jackson-type filter, defined by the pointwise product of the Féjer kernels~\citep{DaiXu2013} of orders $[l_{\rm max}/2]$ and $[(l_{\rm max}+1)/2]$:
\begin{align}
    f_l^{l_{\rm max}}&=\nonumber\\&c_{l_{\rm max}}\sum_{l_1=0}^{[l_{\rm max}/2]}\sum_{l_2=0}^{[(l_{\rm max}+1)/2]}(2l_1+1)(2l_2+1)
    \left(\begin{tabular}{ccc}
    $l_1$ & $l_2$ & $l$\\
    0 & 0 &0 
    \end{tabular}\right)^2\nonumber\\
    &\times\frac{\left([l_{\rm max}/2]-l_1+1\right)\left([l_{\rm max}/2]-l_1+2\right)}{\left([l_{\rm max}/2]+1\right)\left([l_{\rm max}/2]+2\right)}\nonumber\\
    &\times\frac{\left([(l_{\rm max}+1)/2]-l_2+1\right)\left([(l_{\rm max}+1)/2]-l_2+2\right)}{\left([(l_{\rm max}+1)/2]+1\right)\left([(l_{\rm max}+1)/2]+2\right)}.
\end{align}
Here, $[\cdot]$ denotes the Gauss (floor) symbol, and the symbol in parentheses denotes the Wigner 3$j$ symbol. The normalization factor $c_{l_{\rm max}}$ is chosen so that $f_0^{l_{\rm max}}=1$, thereby preserving the angular integral of the distribution function after filtering.

The angular distribution of $G_v$ is then reconstructed using the same spherical-harmonic expansion and filter:
\begin{align}
    G_v(\Omega)&=\sum_{l=0}^{\infty}\sum_{m=-l}^l g_m G_{lm} \Phi_{lm}(\Omega)\nonumber\\
    &\approx \sum_{l=0}^{l_{\rm max}}\sum_{m=-l}^l f_l^{l_{\rm max}} g_m G_{lm} \Phi_{lm}(\Omega),
\end{align}
where
\begin{align}
G_{lm}&=4\sqrt{2}\pi G_{\rm F}\left[A^{\nu_e}_{lm}-A^{{\bar \nu}_e}_{lm}-\frac{1}{2}(A^{\nu_x}_{lm}-A^{{\bar \nu}_x}_{lm})\right].
\end{align}

To improve the statistical accuracy and suppress MC shot noise, we define spatial supercells by combining neighboring hydrodynamics cells and sum over the MC packets within each supercell to estimate $A_{lm}$:
\begin{align}
    {\hat A}^{\nu_i}_{lm}=\frac{1}{\alpha \sqrt{\gamma} \Delta^3 x_{\rm bin}}\sum_{{\bf x}_k\in \Delta^3 x_{\rm bin}} w^{\nu_i}_k \Phi_{lm}(\Omega_k).
\end{align}
Here, $\Delta^3 x_{\rm bin}$ is the coordinate volume of a spatial supercell, $k$ (as well as $j$ below) denotes the index of an MC packet, and ${\bf x}_k$ denotes the spatial coordinate of the $k$-th MC packet. Note that $\mathbb{E}\left[{\hat A}^{{\nu_i}}_{lm}\right]=A^{{\nu_i}}_{lm}$, where $\mathbb{E}\left[\cdot\right]$ denotes the expected value. The corresponding estimator for $G_v$ is given by
\begin{align}
    {\hat G}_v(\Omega)&=\sum_{l=0}^{l_{\rm max}}\sum_{m=-l}^l f_l^{l_{\rm max}} g_m {\hat G}_{lm} \Phi_{lm}(\Omega),
\end{align}
where
\begin{align}
{\hat G}_{lm}&=4\sqrt{2}\pi G_{\rm F}\left[{\hat A}^{\nu_e}_{lm}-{\hat A}^{{\bar \nu}_e}_{lm}-\frac{1}{2}({\hat A}^{\nu_x}_{lm}-{\hat A}^{{\bar \nu}_x}_{lm})\right].
\end{align}

A naive application of the above procedure does not work because of MC shot noise. In the presence of MC shot noise, ELN--XLN crossings tend to be overestimated, leading to artificial flavor conversion. Therefore, to avoid artificial flavor conversion in the simulations, we need to carefully distinguish artifacts caused by MC shot noise from physical features and consider only statistically significant ELN--XLN crossings.

For this purpose, it is crucial to estimate the statistical errors in the reconstructed $G_v$ due to MC shot noise. We model the statistical error in the estimated value of $\displaystyle\frac{\partial n_{\nu_i}}{\partial \Omega}$ due to MC shot noise as
\begin{align}
&\left(\Delta \frac{\partial n_{\nu_i}}{\partial \Omega}(\Omega)\right)^2\nonumber\\
&=\sum_{l=0}^{\infty}\sum_{l'=0}^{\infty}\sum_{m=-l}^l\sum_{m'=-{l'}}^{l'}\Sigma^{\nu_i}_{lml'm'} g_m g_{m'}\Phi_{lm}(\Omega)\Phi_{l'm'}(\Omega)\nonumber\\
&\approx \sum_{l=0}^{l_{\rm max}}\sum_{l'=0}^{l_{\rm max}}\sum_{m=-l}^l\sum_{m'=-{l'}}^{l'}\Sigma^{\nu_i}_{lml'm'}f_l^{l_{\rm max}}f_{l'}^{l_{\rm max}}g_m g_{m'}\nonumber\\
&\times \Phi_{lm}(\Omega)\Phi_{l'm'}(\Omega),
\label{eq:deltan2}
\end{align}
where 
\begin{align}
\Sigma^{\nu_i}_{lml'm'}&=\mathbb{E}\left[\left({\hat A}^{\nu_i}_{lm}-A^{\nu_i}_{lm}\right)\left({\hat A}^{\nu_i}_{l'm'}-A^{\nu_i}_{l'm'}\right)\right]\nonumber\\
&={\rm Cov}\left({\hat A}^{\nu_i}_{lm},{\hat A}^{\nu_i}_{l'm'}\right)
\end{align}
denotes the covariance matrix of ${\hat A}_{lm}$. Introducing $\hat N_{\rm s}$ as the number of MC packets in the supercell, the law of total covariance gives
\begin{align}
&\Sigma^{\nu_i}_{lml'm'}=\mathbb{E}\left[{\rm Cov}\left(\left.{\hat A}^{\nu_i}_{lm},{\hat A}^{\nu_i}_{l'm'}\right|{\hat N}_{\rm s}\right)\right]\nonumber\\
&+{\rm Cov}\left[\mathbb{E}\left(\left.{\hat A}^{\nu_i}_{lm}\right|{\hat N}_{\rm s}\right),\mathbb{E}\left(\left.{\hat A}^{\nu_i}_{l'm'}\right|{\hat N}_{\rm s}\right)\right]
\end{align}
Under the assumption that the number of MC packets follows Poisson statistics and that the MC packets are statistically independent, this leads to the following estimator for $\Sigma^{\nu_i}_{lml'm'}$ (see also Appendix A of Ref.~\cite{Lund:2025jjo} for a similar result):
\begin{align}
&{\hat \Sigma}^{\nu_i}_{lml'm'}\nonumber\\
&=\left(\frac{1}{\alpha \sqrt{\gamma} \Delta^3 x_{\rm bin}}\right)^2\sum_{{\bf x}_k\in \Delta^3 x_{\rm bin}} \left(w^{\nu_i}_k\right)^2\Phi_{lm}(\Omega_k)\Phi_{l'm'}(\Omega_k).
\label{eq:siglmlm}
\end{align}
Here, $\mathbb{E}(\cdot|{\hat N_{\rm s}})$ and ${\rm Cov}(\cdot,\cdot,|{\hat N_{\rm s}})$ denote the conditional expected value and conditional covariance, respectively.

Employing this estimator for $\Sigma^{\nu_i}_{lml'm'}$, we can further simplify Eq.~\eqref{eq:deltan2} by re-expanding the angular dependence of $\displaystyle\left(\Delta \frac{\partial n_{\nu_i}}{\partial \Omega}\right)^2$ in terms of spherical-harmonic modes up to $l=2l_{\rm max}$:
\begin{align}
&\left(\Delta \frac{\partial n_{\nu_i}}{\partial \Omega}(\Omega)\right)^2\nonumber\\
&\approx\sum_{l=0}^{2l_{\rm max}}\sum_{m=-l}^lS^{\nu_i}_{lm}F_l^{l_{\rm max}}g_m \Phi_{lm}(\Omega),
\end{align}
where the estimator of $S^{\nu_i}_{lm}$ is given by
\begin{align}
&{\hat S}^{\nu_i}_{lm}=\left(\frac{1}{\alpha \sqrt{\gamma} \Delta^3 x_{\rm bin}}\right)^2\sum_{{\bf x}_k\in \Delta^3 x_{\rm bin}} \left(w^{\nu_i}_k\right)^2\Phi_{lm}(\Omega_k),
\label{eq:slmlm}
\end{align}
and
\begin{align}
    F_l^{l_{\rm max}}&=\nonumber\\&\sum_{l_1=0}^{l_{\rm max}}\sum_{l_2=0}^{l_{\rm max}}f_{l_1}^{l_{\rm max}}f_{l_2}^{l_{\rm max}}\frac{(2l_1+1)(2l_2+1)}{4\pi}
    \left(\begin{tabular}{ccc}
    $l_1$ & $l_2$ & $l$\\
    0 & 0 &0 
    \end{tabular}\right)^2.
\end{align}
Here, $F_l^{l_{\rm max}}$ represents the effective filter weights for the angular expansion of the statistical variance, incorporating both the original filter weights and the coefficients arising from the spherical harmonic re-expansion.

Using the above estimate of $\displaystyle\Delta \frac{\partial n_{\nu_i}}{\partial \Omega}$, we estimate the MC shot noise in $G_v$, denoted by $\Delta G_v$, as
\begin{align}
    \Delta G_v^2=&32\pi^2 G_{\rm F}^2\left[\left(\Delta \frac{\partial n_{\nu_e}}{\partial \Omega}\right)^2+\left(\Delta \frac{\partial n_{{\bar\nu}_e}}{\partial \Omega}\right)^2\nonumber\right.\\
    &\left.+\frac{1}{4}\left(\Delta \frac{\partial n_{\nu_x}}{\partial \Omega}\right)^2+\frac{1}{4}\left(\Delta \frac{\partial n_{{\bar\nu}_x}}{\partial \Omega}\right)^2\right].
\end{align}
To prevent MC shot noise from inducing artificial ELN--XLN crossings and spurious flavor conversion, we suppress contributions from phase-space regions where $|G_v|<\rho_{\rm thr}^{G}\Delta G_v$, using a threshold signal-to-noise ratio $\rho_{\rm thr}^{G}$. Specifically, when calculating $A$ and $B$ (see Eq.~\eqref{eq:AB}), we apply the following filter to $G_v$:
\begin{align}\label{eq:thrG}
    G_v\rightarrow {\rm sgn}\left(G_v\right){\rm max}\left[\left|G_v\right|-\rho_{\rm thr}^{G} \Delta G_v,0\right].
\end{align}
Similarly, we introduce the continuous threshold factor $\displaystyle {\rm max}\left[1-\rho^G_{\rm thr}\frac{\Delta G_v}{|G_v|},0\right]$ into the flavor conversion probability of each MC packet to suppress flavor conversion in regions where $G_v$ is statistically indistinguishable from zero, i.e., where its sign cannot be determined with statistical significance (see Eq.~\eqref{eq:probFFC}).

\subsection{Adaptive filtering for higher $l$ modes}\label{app:adplmax}

The angular dependence of the distribution function in momentum space is better resolved for larger values of $l_{\rm max}$, owing to the increased angular resolution. However, for a fixed number of MC packets, the signal-to-noise ratio of the reconstructed distribution function becomes worse as $l_{\rm max}$ increases, because the effective number of packets per angular resolution element decreases. This indicates that there is an optimal value of $l_{\rm max}$ that balances the angular resolution and the signal-to-noise ratio.

To determine the optimal value of $l_{\rm max}$ within the range $0\leq l_{\rm max}\leq l_{\rm max,0}$, we define the total squared error (TSE) of the estimated $G_v$ as
\begin{align}\label{eq:TES}
    &TSE(l_{\rm max})=\mathbb{E}\left[\int (G_v-{\hat G}_v)^2d\Omega\right] \nonumber\\
    &=32\pi^2 G_{\rm F}^2\sum_{l=0}^{l_{\rm max,0}}\sum_{m=-l}^lg_m \mathbb{E}\left[\left(G_{lm}- f_l^{l_{\rm max}} {\hat G}_{lm}\right)^2\right]+{\rm const.} \nonumber\\
    &=32\pi^2 G_{\rm F}^2\nonumber\\
    &\times \sum_{l=0}^{l_{\rm max,0}}\sum_{m=-l}^lg_m \left[\left(1- f_l^{l_{\rm max}}\right)^2 G_{lm}^2+\left(f_l^{l_{\rm max}}\right)^2\Sigma^G_{lmlm}\right]\nonumber\\
    &+{\rm const.}
\end{align}
Here, $\Sigma^G_{lmlm}$ denotes the diagonal elements of the covariance matrix of ${\hat G}_{lm}$, and
\begin{align}
    {\rm const.}=\sum_{l=l_{\rm max,0}+1}^\infty\sum_{m=-l}^l g_m G_{lm}^2.
\end{align}
The first term in the square bracket in the last expression of Eq.~\eqref{eq:TES} represents the error due to the loss of mode power through filtering, while the second term represents the error due to MC shot noise. Hence, the optimal filter can be determined by selecting the value of $l_{\rm max}$ that minimizes $TSE(l_{\rm max})$.

$TSE(l_{\rm max})$ can be estimated using the estimator for $G_{lm}^2$ given by
\begin{align}
     \widehat{G_{lm}^2}={\hat G}_{lm}^2-{\hat \Sigma}^G_{lmlm}.
\end{align}
Furthermore, since
\begin{align}
    \sum_{m=-l}^l g_m {\hat \Sigma^{\nu_i}_{lmlm}}
    &=\frac{2l+1}{4\pi}\left(\frac{1}{\alpha \sqrt{\gamma} \Delta^3 x_{\rm bin}}\right)^2
    \sum_{{\bf x}_k\in \Delta^3 x_{\rm bin}} \left(w^{\nu_i}_k\right)^2\nonumber\\
    &=\frac{2l+1}{\sqrt{4\pi}}{\hat S}^{\nu_i}_{00},
\end{align}
the estimator for $\sum_{m=-l}^l g_m \Sigma^G_{lmlm}$ is given by
\begin{align}
    \sum_{m=-l}^l g_m {\hat \Sigma^G_{lmlm}}
    &=\frac{2l+1}{\sqrt{4\pi}}\left[{\hat S}^{\nu_e}_{00}+{\hat S}^{{\bar \nu}_e}_{00}+\frac{1}{4}({\hat S}^{\nu_x}_{00}+{\hat S}^{{\bar \nu}_x}_{00})\right].
\end{align}
Then, $l_{\rm max}$ is determined by minimizing the estimated $TSE(l_{\rm max})$ over the range $0\leq l_{\rm max}\leq l_{\rm max,0}$.
\subsection{Prescription for ELN and XLN conservation in BGK subgrid model}\label{app:mthd-ELN-XLNconsv}

The total lepton number of the system,
\begin{align}
    N_l=\int n_l \alpha u^t \sqrt{\gamma} d^3 x,
\end{align}
where $n_l$ is defined as
$n_l=n_{e^-}-n_{e^+}+n_{\nu_e}-n_{{\bar\nu}_e}+n_{\nu_x}-n_{{\bar\nu}_x}$ with $n_{e^-}$ and $n_{e^+}$ being the electron and positron number densities, is conserved during the time evolution of the system. In addition to the total lepton number, the total ELN--XLN,
\begin{align}
    N_G=\int n_G \alpha u^t \sqrt{\gamma} d^3 x,
\end{align}
where $n_G$ is defined as
$n_G=n_{e^-}-n_{e^+}+n_{\nu_e}-n_{{\bar\nu}_e}-\frac{1}{2}(n_{\nu_x}-n_{{\bar\nu}_x})$, is also a conserved quantity during flavor conversion in the framework of the BGK model~\citep{Zaizen:2022cik}. Since charged-current interactions are absent for heavy-lepton neutrinos, this implies the conservation of the lepton number associated with each neutrino flavor: namely, the conservation of $\int n_{l,e}\alpha u^t \sqrt{\gamma} d^3 x$ and $\int n_{l,x}\alpha u^t \sqrt{\gamma} d^3 x$, where $n_{l,e}=n_{e^-}-n_{e^+}+n_{\nu_e}-n_{{\bar\nu}_e}$ and $n_{l,x}=n_{\nu_x}-n_{{\bar\nu}_x}$.

In our MC code, the total lepton number is conserved to machine precision, except for a small correction introduced during the primitive recovery procedure. This also holds for the flavor conversion procedure. However, the flavor conversion procedure described above does not guarantee the conservation of the total ELN--XLN, or equivalently, the conservation of the lepton number associated with each neutrino flavor. This is because the values of $G_v$ used to determine the survival probabilities are subject to statistical errors arising from MC shot noise. In addition, the flavor of each MC packet is converted probabilistically according to Eq.~\eqref{eq:probFFC}. With a finite number of MC packets, the actual fraction of converted neutrinos agrees with the survival probability only in expectation. Consequently, the numbers of converted neutrinos are not necessarily balanced between different neutrino species.

To minimize violations of the total ELN--XLN conservation, we adjust the number of MC packets undergoing flavor conversion. After determining whether each MC packet undergoes flavor conversion, we calculate the changes in the neutrino numbers for each species due to flavor conversion, denoted by $\Delta n_{\nu_i}^{\rm FFC}$ ($\nu_i=\nu_e,{\bar \nu}_e,\nu_x,{\bar \nu}_x$). From these quantities, we can calculate the violation of lepton number conservation in the electron-neutrino sector as
\begin{align}
    \delta n_{l,e}=\Delta n_{\nu_e}^{\rm FFC}-\Delta n_{{\bar \nu}_e}^{\rm FFC}-\Delta n_{\nu_x}^{\rm FFC}+\Delta n_{{\bar \nu}_x}^{\rm FFC}.
\end{align}
If $\delta n_{l,e}>0$, we cancel the flavor conversion of some randomly selected $\nu_e$ and ${\bar \nu}_x$ MC packets that were scheduled for conversion, so that the resulting $\delta n_{l,e}$ approaches zero. More specifically, the target neutrino numbers for which conversion is canceled are set to
$|\delta n_{l,e}|\Delta n_{\nu_e}^{\rm FFC}/(\Delta n_{\nu_e}^{\rm FFC}+\Delta n_{{\bar\nu}_x}^{\rm FFC})$
for $\nu_e$ and
$|\delta n_{l,e}|\Delta n_{{\bar \nu}_x}^{\rm FFC}/(\Delta n_{\nu_e}^{\rm FFC}+\Delta n_{{\bar\nu}_x}^{\rm FFC})$
for ${\bar \nu}_x$, respectively. We randomly select MC packets scheduled for conversion and cancel their conversion to achieve neutrino numbers close to these targets. For $\delta n_{l,e}<0$, we apply the same procedure to ${\bar \nu}_e$ and $\nu_x$ MC packets instead.

We note that the flavor conversion procedure adopted in Ref.~\cite{Lund:2025jjo} does not explicitly impose the conservation of the total ELN--XLN. Consequently, the violation of total ELN--XLN conservation is not guaranteed to remain small during the evolution. Since the BGK model is constructed under the assumption of total ELN--XLN conservation, maintaining this conservation in its numerical implementation is important for consistency with the model. The impact of this prescription on the simulation results is quantitatively assessed in Appendix~\ref{app:elnxlnconsv} by comparing models with and without the prescription.

\section{1D test problems of Nagakura et al. 2023}\label{app:naga}

To examine our implementation of FFC in the MC radiation HD code, we solve the test problems presented in Ref.~\cite{Nagakura:2023jfi}. In these test problems, we consider neutrino radiation fields in vacuum, with their spatial dependence restricted to one dimension, $x$, over the interval $0 \le x \le 10\,{\rm m}$ in Minkowski spacetime. We do not consider neutrino pair annihilation, and hence, neutrinos propagate freely without interactions except for FFC. We note that, although the system is one-dimensional in space, the neutrino distribution functions are allowed to have angular dependence relative to the $x$-axis. The initial neutrino distribution functions for $\nu_i=\nu_e$ and ${\bar \nu}_e$ are given by
\begin{align}
    f_{\nu_i}=\left\{
    \begin{tabular}{cc}
         $\left<f_{\nu_i}\right>\left[1+\beta_{\nu_i}\left({\rm cos \,\theta_p}-0.5\right)\right]$&  ${\rm cos \,\theta_p}\ge 0$\\
         0 & ${\rm cos \,\theta_p} < 0$
    \end{tabular}
    \right.
\end{align}
with a monochromatic neutrino energy of $12\,{\rm MeV}$. Here, $\theta_p$ denotes the angle in the momentum space measured from the x-axis. We set $\left<f_{\nu_e}\right>=6\times 10^{32} {\rm cm}^{-3}$ and $\left<f_{{\bar \nu}_e}\right>=\alpha \left<f_{\nu_e}\right>$. The $\nu_x$ and ${\bar \nu}_x$ species are initially absent. Dirichlet and free boundary conditions are imposed at $x=0$ and $x=10\,{\rm m}$, respectively, throughout the evolution.

\begin{table}
    \begin{tabular}{c|c|c|c}\hline
        Model   &   $\alpha$ &   $\beta_{\nu_e}$    &   $\beta_{{\bar \nu}_e}$\\\hline
        Fiducial    &  1    &   1   &   1\\
        a11         &  1.1  &   1   &   1\\
        a09         &  0.9  &   1   &   1\\
        b01         &  1    &   1   &   0.1\\
        Null        &  1    &   0   &   0 \\\hline
    \end{tabular}
    \caption{Model parameters for the 1D test problems of Ref.~\cite{Nagakura:2023jfi}.}
    \label{tb:Nmodel}
\end{table}

Table~\ref{tb:Nmodel} summarizes the models considered and their parameters. Following the setup in Ref.~\cite{Nagakura:2023jfi}, we employ 192 hydrodynamics cells\footnote{In Ref.~\cite{Nagakura:2023jfi}, the computational domain extends along the radial direction in spherical coordinates from $10\,{\rm km}$ to $10\,{\rm km}+10\,{\rm m}$. Since the effects of curvature are negligible, we approximate the system using planar geometry.}. To determine the local distribution functions, we employ supercells that combine four neighboring cells to improve the statistics. We investigate cases in which the typical number of packets per supercell per species ($N_{\rm p,bin}$) ranges from $10^3$ to $10^6$. We use $l_{\rm max,0}=15$ by default to approximate the angular resolution of the momentum space employed in Ref.~\cite{Nagakura:2023jfi}, which uses 16 angular grid points in the $\theta_p$ direction.

\begin{figure*}
 	 \includegraphics[width=0.48\linewidth]{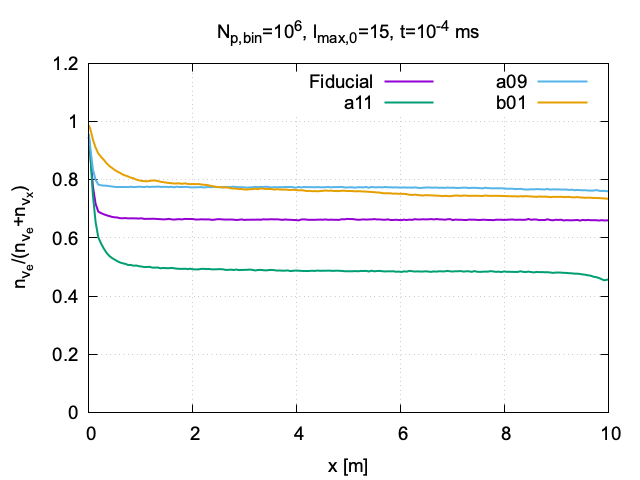}
 	 \includegraphics[width=0.48\linewidth]{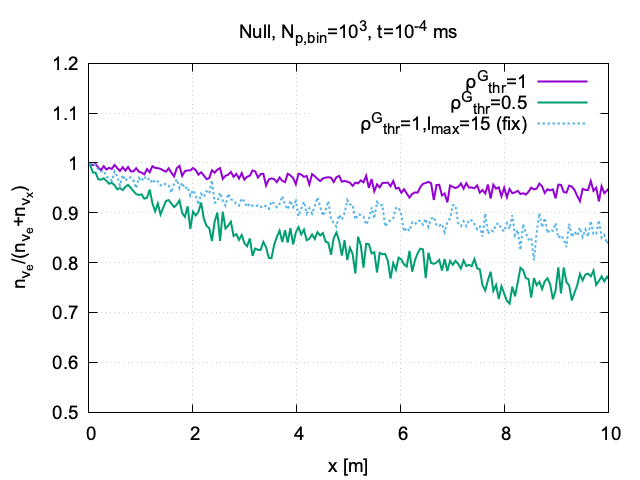}
 	 \caption{(Left) $\nu_e$ survival probability profiles for the various models in Table~\ref{tb:Nmodel} at $t=10^{-4}\,{\rm ms}$. (Right) $\nu_e$ survival probability profiles for the null test (Null in Table~\ref{tb:Nmodel}) at $t=10^{-4}\,{\rm ms}$.}
	 \label{fig:naga1}
\end{figure*}

To compare the results of our 1D test problems with those in Ref.~\cite{Nagakura:2023jfi}, we calculate the $\nu_e$ survival probability, defined as $n_{\nu_e}/(n_{\nu_e}+n_{\nu_x})$, where $n_{\nu_e}$ and $n_{\nu_x}$ are the number densities of $\nu_e$ and $\nu_x$, respectively. Figure~\ref{fig:naga1} shows the resulting $\nu_e$ survival probability profiles for various models and setups.

The left panel of Fig.~\ref{fig:naga1} shows the $\nu_e$ survival probability profiles for the models listed in Table~\ref{tb:Nmodel} at $t=10^{-4}\,{\rm ms}$, obtained with $N_{\rm p,bin}\approx 10^6$. Overall, our results agree approximately with those shown in Fig.~7 of Ref.~\cite{Nagakura:2023jfi}. A more quantitative comparison reveals that our calculations tend to yield higher survival probabilities. The differences are approximately $10\%$ for the Fiducial, a11, and a09 models, while the discrepancy is largest for the b01 model, exceeding $20\%$. Nevertheless, these differences are within the range of systematic errors associated with the BGK model, as estimated from comparisons with the QKE solutions reported in Ref.~\cite{Nagakura:2023jfi}.

This systematic overestimation can be attributed to our treatment of ELN--XLN crossings. In our calculations, we impose a relatively stringent threshold for identifying crossings in order to avoid artificial FFC induced by MC shot noise. As a consequence, FFI is likely underestimated, leading to an overestimation of the survival probability. Indeed, as discussed below, increasing the number of MC packets brings our results closer to those of Ref.~\cite{Nagakura:2023jfi}. We also note that, as pointed out in Ref.~\cite{Nagakura:2023jfi}, the deviations between the BGK and QKE models are comparable to, or even larger than, the differences discussed here. Nevertheless, it is important to keep in mind that our method may tend to underestimate FFC.

Next, we examine the ``Null'' model listed in Table~\ref{tb:Nmodel}. As shown in the table, this setup assumes identical distribution functions for $\nu_e$ and ${\bar \nu}_e$, and therefore no FFC is expected to occur in the physical system. However, artificial FFC may still arise due to MC shot noise. This test problem is designed to verify whether such artificial FFC induced by MC shot noise is sufficiently suppressed in our calculations. We note that artificial FFC becomes more likely to occur as the number of MC packets decreases. In the present BH-torus simulations, we limit the application of FFC to regions where the average number of MC packets per neutrino species is greater than $10^3$. Hence, in this test, we examine the case with $N_{\rm p,bin} \approx 10^3$ to assess the impact of such a low MC packet number.

The right panel of Fig.~\ref{fig:naga1} shows the $\nu_e$ survival probability profiles for the Null test (``Null'' in Table~\ref{tb:Nmodel}) at $t=10^{-4}\,{\rm ms}$. With the fiducial threshold $\rho^G_{\rm thr}=1$, artificial FFC affects the survival probability by only a few percent. On the other hand, the setup with $\rho^G_{\rm thr}=0.5$ exhibits significant artificial FFC, causing the survival probability to decrease by more than $20\%$. Based on these findings, we adopt $\rho^G_{\rm thr}=1$ in our calculations, while keeping in mind that this choice may lead to an underestimation of FFC. We also note that fixing $l_{\rm max}$ to 15 throughout the evolution leads to stronger artificial FFC, demonstrating that the adaptive $l_{\rm max}$ prescription introduced in Appendix~\ref{app:adplmax} helps suppress artificial FFC by effectively mitigating MC shot noise from higher-$l$ modes.

\begin{figure*}
 	 \includegraphics[width=0.48\linewidth]{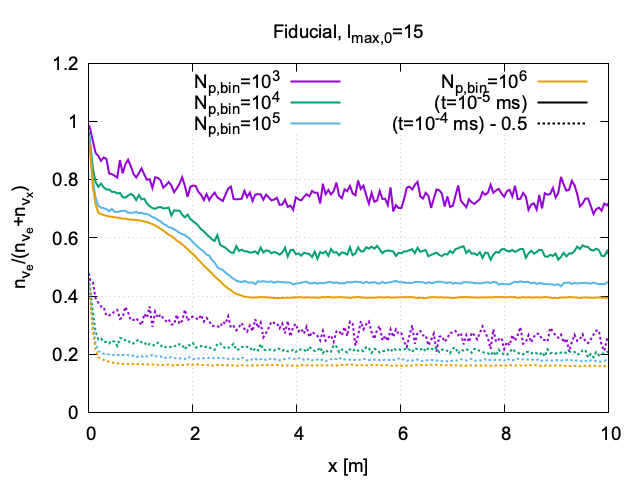}
 	 \includegraphics[width=0.48\linewidth]{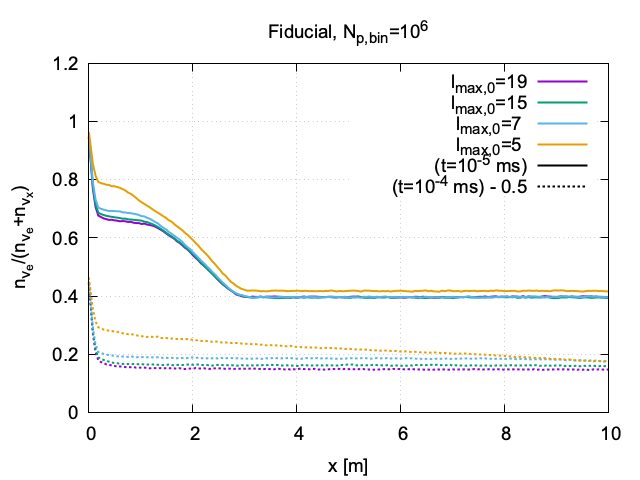}
 	 \caption{(Left) $\nu_e$ survival probability profiles for the fiducial model with various MC packet number setups. The solid and dashed curves denote the results at $t=10^{-5}\,{\rm ms}$ and those at $t=10^{-4}\,{\rm ms}$ vertically shifted by $-0.5$, respectively. (Right) The same as in the top panel but with various $l_{\rm max,0}$ setups for a fixed value of $N_{\rm p,bin} \approx 10^6$.}
	 \label{fig:naga2}
\end{figure*}

In order to clarify how the systematic errors in simulations including FFC depend on the number of MC packets and the setup of the spherical-harmonic expansion, we perform a more detailed analysis focusing on the fiducial model of the test problem. The left panel of Fig.~\ref{fig:naga2} shows the $\nu_e$ survival probability profiles for the fiducial model with different numbers of MC packets. As the number of MC packets increases, the resulting $\nu_e$ survival probability profiles converge toward those reported in Ref.~\cite{Nagakura:2023jfi} (see Fig.~2 therein). The dependence on the MC packet number is particularly pronounced during the transient phase of FFC (at $t=10^{-5}\,{\rm ms}$). In particular, the case with $N_{\rm p,bin} \approx 10^3$ fails to reproduce the step-like feature in the survival probability profile, whereas the cases with $N_{\rm p,bin} \gtrsim 10^4$ reproduce it qualitatively. After the system reaches equilibrium (at $t=10^{-4}\,{\rm ms}$), however, the error remains at the level of $\sim 30\%$ even for $N_{\rm p,bin} \approx 10^3$.

In the BH-torus simulations performed in this study, supercells in regions with baryon mass densities higher than $10^9\,{\rm g\,cm^{-3}}$ typically contain more than $10^4$ MC packets per neutrino species. In lower-density regions, however, some supercells may contain only around a few times $10^3$ packets per neutrino species. The results above suggest that FFC may be underestimated in such regions. However, the actual impact of the finite MC packet number on FFC in the BH-torus simulations can only be assessed by directly varying the packet number in these simulations. We perform such an analysis in Appendices~\ref{app:syserr} and~\ref{app:elnxlnconsv}, where we find that the effects of the finite MC packet number are relatively minor within the range of resolutions investigated.

The right panel of Fig.~\ref{fig:naga2} shows the same quantity as the top panel, but for different values of $l_{\rm max,0}$ at a fixed value of $N_{\rm p,bin} \approx 10^6$. We find that the $\nu_e$ survival probability profiles remain essentially unchanged even when $l_{\rm max,0}$ is reduced to 7. On the other hand, the case with $l_{\rm max,0}=5$ shows a slight tendency toward a higher $\nu_e$ survival probability than the other setups. This behavior is likely attributable to the limited number of spherical harmonic modes, which prevents an accurate representation of the partial disappearance of ELN--XLN crossings. Since increasing $l_{\rm max,0}$ leads to higher computational costs due to the reconstruction of the distribution function, we adopt $l_{\rm max,0}=7$ as the default setup in this study.

\section{One-zone test problem of Lund et al. 2025}\label{app:lund}

As the second test to examine our implementation of FFC, we solve the one-zone test problem presented in Ref.~\cite{Lund:2025jjo}, which focuses more on the evolution of the local distribution functions. In this test problem, neutrinos are initialized in Minkowski spacetime with the same energy ($12\,{\rm MeV}$), and their angular distribution functions are given by the following expressions as functions of $\mu=\cos\theta_p$, where $\theta_p$ is the angle measured from the $x$-axis:
\begin{align}
    f_{\nu_i}=f_0\left\{
    \begin{tabular}{cc}
         $\displaystyle\frac{1}{5}\left(\frac{2}{3}-\frac{1}{2}\,\mu^2\right)$&     $\nu_e$ \\
         $\displaystyle\frac{2}{5}\left(\frac{1}{4}+\frac{3}{4}\,\mu^2\right)$&     ${\bar \nu}_e$ \\
         $\displaystyle\frac{1}{10}$  &   $\nu_x$, ${\bar \nu}_x$ 
    \end{tabular}
    \right.
\end{align}
Here, $f_0$ is the normalization of the distribution functions, which we set such that the total neutrino number density is $10^{32}\,{\rm cm}^{-3}$. Note that the results are independent of the neutrino energy and the total neutrino number density.

We employ a spatial grid consisting of a single cell and set the number of MC packets for each species to $1.2\times 10^6$. To reduce the computational cost for this test problem, we set $A_{lm}=0$ and $\Sigma_{lml'm'}=\Sigma_{lm'l'm}=0$ for $m\neq 0$ by choosing the $x$-axis as the polar axis for the spherical harmonics. We follow the evolution of the system until it relaxes to the equilibrium state of flavor conversion ($t=t_{\rm fin}=80\,{\rm ns}\gg\tau_a\sim 10\,{\rm ns}$). To examine the effect of angular resolution, we perform simulations with fixed values of $l_{\rm max}=31$ and 63.

\begin{figure}
 	 \includegraphics[width=\linewidth]{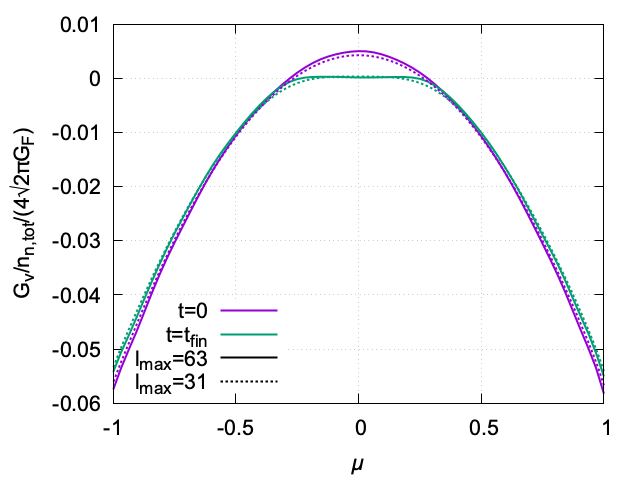}\\
 	 \includegraphics[width=\linewidth]{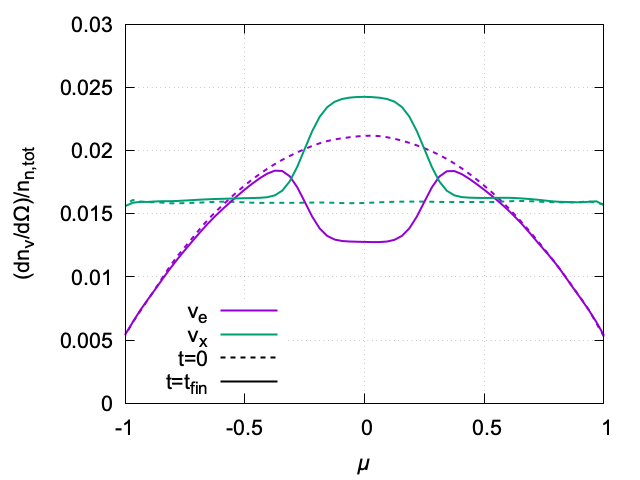}
 	 \caption{(Top) $G_v$ as a function of $\mu$ at the initial and final time steps ($t=t_{\rm fin}=80\,{\rm ns}\gg\tau_a\sim 10\,{\rm ns}$), normalized by the total neutrino number density. The solid and dashed curves show the results for fixed values of $l_{\rm max}=63$ and 31, respectively. (Bottom) Angular distribution functions of $\nu_e$ and $\nu_x$ as functions of $\mu$ for a fixed value of $l_{\rm max}=63$ at the initial and final time steps, normalized by the total neutrino number density.}
	 \label{fig:lund}
\end{figure}

Figure~\ref{fig:lund} shows $G_v$ and the angular distribution functions of $\nu_e$ and $\nu_x$ as functions of $\mu$ at the initial and final time steps. Focusing on the top panel of Fig.~\ref{fig:lund}, we see that the positive part of $G_v$ is significantly depleted by FFC. In contrast, although the magnitude of the negative part also decreases, the change is relatively small. This behavior reflects the fact that FFC proceeds while approximately conserving the total ELN--XLN; therefore, the reduction in the negative part is limited by the initial amount of the positive part. These features are also reflected in the angular distribution functions of $\nu_e$ and $\nu_x$, whose evolution is primarily confined to the region with positive $\mu$ (bottom panel of Fig.~\ref{fig:lund}). These results are consistent with the findings of Ref.~\cite{Lund:2025jjo}. With the lower angular resolution ($l_{\rm max}=31$), the angular distribution is slightly smoothed near the boundary of the transition, but its overall behavior remains consistent with that obtained at the higher resolution ($l_{\rm max}=63$).

\section{Systematic errors}\label{app:syserr}

In this work, the simulations are carried out with finite MC packet numbers and grid resolutions. We also employ several approximations and prescriptions to avoid unphysical ELN--XLN crossings and reduce the computational cost of the simulations. Moreover, the prescription for the growth timescale, $\tau_a$, in the BGK model is based on dimensional analysis and therefore carries some uncertainty. In this section, we examine how the numerical resolution, as well as these approximations and prescriptions, affect our results and assess the associated systematic uncertainties.

\begin{figure*}[t]
 	 \includegraphics[width=0.44\linewidth]{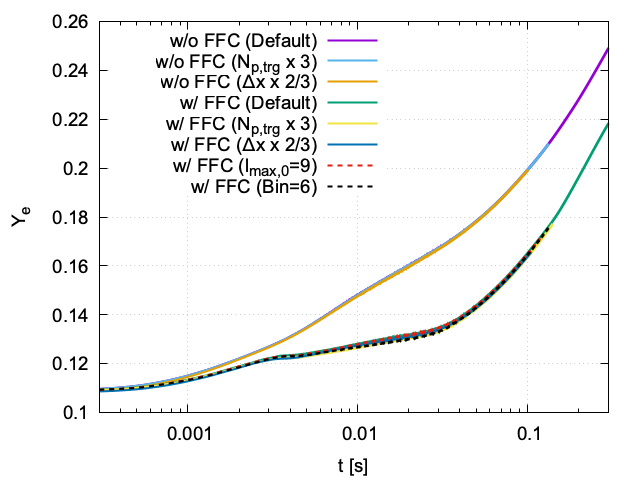}
 	 \includegraphics[width=0.44\linewidth]{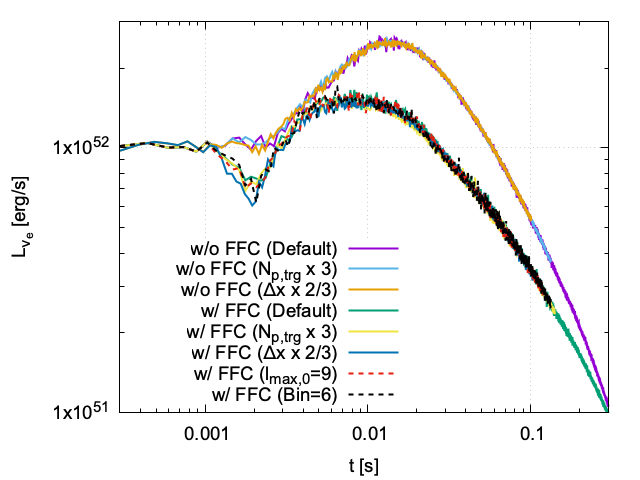}\\
 	 \includegraphics[width=0.44\linewidth]{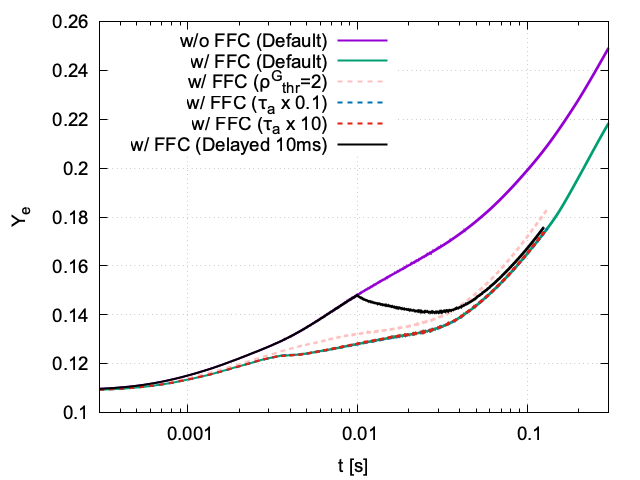}
 	 \includegraphics[width=0.44\linewidth]{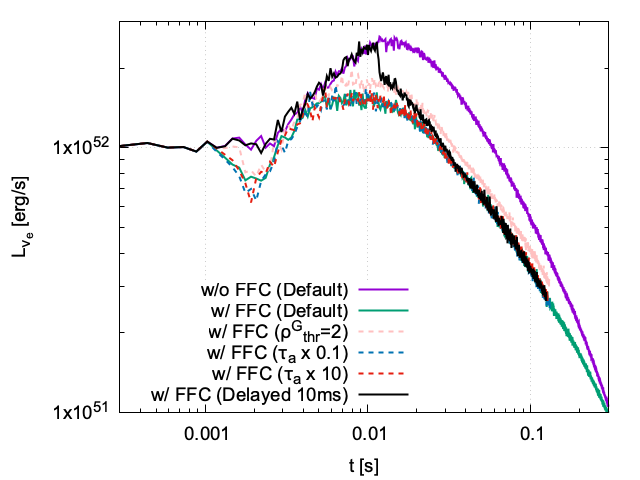}
 	 \caption{(Top left) Evolution of the mass-averaged $Y_e$ for different numerical setups. ``Defaults'': fiducial BH-torus simulations with and without FFC; ``$N_{\rm p,trg} \times 3$'': $N_{\rm p,trg}=360$; ``$\Delta x \times 2/3$'': higher hydrodynamics grid resolution (480 grid cells in each coordinate direction with $\eta=1.0083$); ``$l_{\rm max,0}=9$'': increased angular resolution; ``Bin=6'': supercells combining $6^2$ neighboring hydrodynamics cells. (Top right) Same as the top-left panel, but for the $\nu_e$ luminosity. (Bottom panels) Same as the top panels, but for different setups of the FFC implementation. ``$\rho^G_{\rm thr}=2$'': higher threshold, $\rho^G_{\rm thr}=2$; ``$\tau_a \times 0.1 / 10$'': growth timescale scaled by a factor of 0.1 or 10 (see Eq.~\ref{eq:tau_a}); ``Delayed 10 ms'': FFC activated at $t=10\,{\rm ms}$.}
	 \label{fig:syschk}
\end{figure*}

Figure~\ref{fig:syschk} shows the impact of different numerical setups and physical prescriptions on the evolution of $Y_e$ (left) and the $\nu_e$ luminosity (right). Focusing on the numerical resolution setups (top panels), both the models with and without FFC show only minor differences across the different setups. Specifically, variations in the hydrodynamics grid resolution (``$\Delta x \times 2/3$'': 480 grid cells in each coordinate direction with $\eta=1.0083$), the angular resolution of the distribution function (``$l_{\rm max,0}=9$''), the number of MC packets (``$N_{\rm p,trg} \times 3$''), and the binning of the supercells (``Bin=6'') result in only minor differences in both the mass-averaged electron fraction and the $\nu_e$ luminosity for $t \lesssim 0.1\,{\rm s}$.

Turning to the FFC implementation setups (bottom panels), all models incorporating FFC follow similar evolutionary tracks, clearly distinct from that of the model without FFC. Increasing the MC shot-noise threshold to $\rho^G_{\rm thr}=2$ results in only minor differences in both $Y_e$ ($\lesssim 3\%$) and the $\nu_e$ luminosity ($\lesssim 15\%$) for $t \lesssim 0.1\,{\rm s}$. Furthermore, despite the order-of-magnitude variations in the BGK growth timescale (``$\tau_a \times 0.1$'' and ``$\tau_a \times 10$''), the results remain essentially identical to those of the fiducial FFC model within the MC shot noise. This insensitivity suggests that FFC primarily affects regions where significant ELN--XLN crossings are present and the growth timescale is much shorter than the dynamical timescale. Even in the case where FFC is artificially switched off during the first $t=10\,{\rm ms}$, both the mass-averaged $Y_e$ and the $\nu_e$ luminosity quickly converge to the results of the other FFC models. This indicates that the impact of FFC on the BH-torus evolution is robust against changes in the initial setup. Overall, these results support the robustness of our main conclusions regarding the impact of FFC on the torus evolution, within the range of numerical setups and prescriptions examined here.

\section{Violation of the total ELN--XLN conservation}\label{app:elnxlnconsv}

\begin{figure*}
 	 \includegraphics[width=0.48\linewidth]{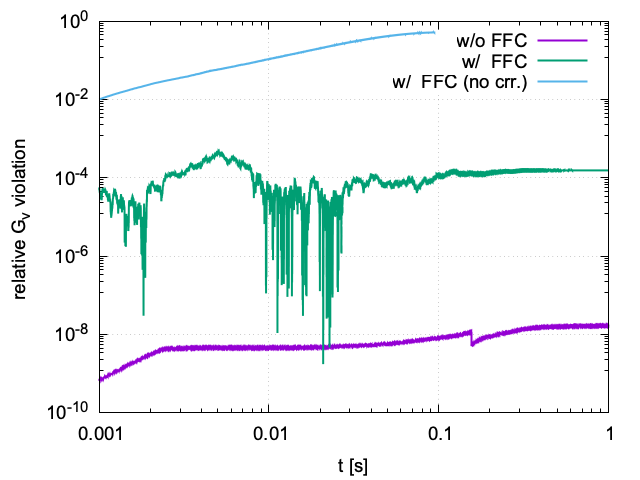}
 	 \includegraphics[width=0.48\linewidth]{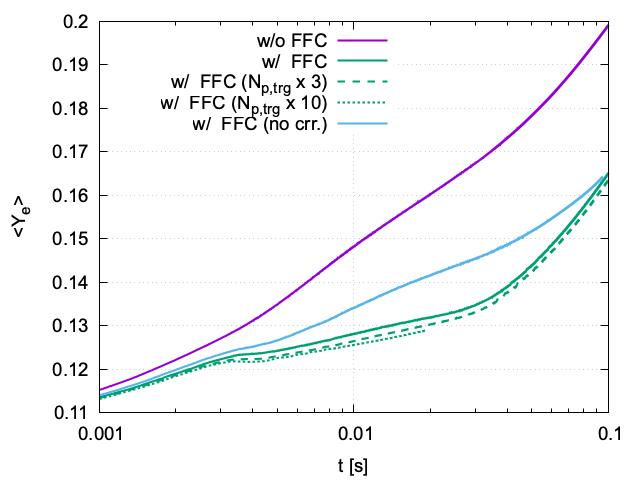}
 	 \caption{(Left) Relative error in the conservation of the total ELN--XLN for the model without FFC and the models with FFC, with and without the conservation prescription. (Right) Comparison of the mass-averaged $Y_e$ evolution between the models with and without the prescription. The results for models with the prescription and increased packet numbers (``$N_{\rm p,trg} \times 3$'': $N_{\rm p,trg}=360$ and ``$N_{\rm p,trg} \times 10$'': $N_{\rm p,trg}=1200$), as well as those for the model without FFC, are also shown for reference.}
	 \label{fig:gnuerror}
\end{figure*}

The left panel of Fig.~\ref{fig:gnuerror} shows the relative errors in the conservation of the total ELN--XLN. We note that this calculation also accounts for the ELN--XLN accreted onto the BH and lost through the outer boundary. In the model without FFC, this error is identical to that in total lepton number conservation and remains below $10^{-7}$ up to $t=1\,{\rm s}$. In the model with FFC, the prescription described in Appendix~\ref{app:meth-detail} keeps the relative error below $0.1\%$ over the same period, although exact conservation is not achieved at finite MC packet numbers with our scheme. Without the prescription, however, the relative error exceeds $50\%$ by $t=0.1\,{\rm s}$, with the time-averaged violation rate amounting to approximately $10\%$ of the typical number luminosity.

The simulation without the prescription yields a mass-averaged $Y_e$ approximately $0.01$ higher than that obtained with the prescription at $t\approx 30\,{\rm ms}$ (the right panel of Fig.~\ref{fig:gnuerror}). This difference is associated with a larger conversion of $\bar{\nu}_e$ than of $\nu_e$, leading to a greater relative abundance of $\nu_e$ in the neutrino number density. This, in turn, stabilizes the high-density region against FFC and suppresses the enhancement of neutrino cooling compared with the simulation employing the prescription. Although the discrepancy in the mass-averaged $Y_e$ values becomes small at later times as the effects of FFC weaken, the large violations of total ELN--XLN conservation raise concerns about the reliability of the long-term evolution without the prescription.

We note that the prescription may itself introduce a bias in the flavor-conversion dynamics. Nevertheless, the prescription is designed to become unnecessary in the limit of infinite MC packet numbers. Indeed, we find that the relative magnitude of the correction to the total amount of flavor conversion decreases from approximately $5$--$6\%$ at the standard packet number to $2$--$3\%$ and $\lesssim 1\%$ at three and ten times the standard packet number, respectively, around a few tens of milliseconds, when the effect of FFC is most significant. This trend is consistent with a reduction in the finite-packet correction as the resolution improves with increasing MC packet numbers. As shown in the right panel of Fig.~\ref{fig:gnuerror}, increasing the MC packet number leads to slightly stronger FFC and a correspondingly lower $Y_e$ (see Appendix~\ref{app:naga}), but the changes are minor, with the difference in $Y_e$ being only a few times $10^{-3}$. Moreover, the results show a weak trend toward convergence as the MC packet number increases. Thus, we find no indication of a significant systematic bias in the flavor-conversion dynamics within the range of MC packet numbers explored here.

Overall, the results obtained with the prescription are supported by the conservation properties of the numerical scheme and the available resolution tests. Although a systematic bias introduced by the prescription cannot be completely ruled out, preserving the total ELN--XLN is essential for consistently implementing the underlying BGK assumption and assessing the effects of FFC. Further work is needed to quantify the impact of the prescription on flavor-conversion dynamics and to establish convergence of the physical observables in the large-packet-number limit.
\end{document}